\ifdefined\TwoColumn
 \documentclass[10pt,journal]{IEEEtran}
\else
 \documentclass[11pt,onecolumn,journal]{IEEEtran}
\fi
\usepackage[T1]{fontenc}
\usepackage{amsmath,amssymb,amsthm,mathtools}
\usepackage[noadjust]{cite}
\usepackage{booktabs,colortbl,enumitem,microtype,tabularx,tikz}
\usepackage{hyperref}
\hypersetup{
 hidelinks,
 pdftitle={Covering Radii and Deep Holes of Elliptic Curve Codes},
 pdfauthor={Xuefei Wu, Weijun Fang, Qi Liu, Haiyan Zhou}
}

\newtheorem{theorem}{Theorem}[section]
\newtheorem{lemma}[theorem]{Lemma}
\newtheorem{proposition}[theorem]{Proposition}
\newtheorem{corollary}[theorem]{Corollary}
\newtheorem{conjecture}[theorem]{Conjecture}
\theoremstyle{definition}
\newtheorem{definition}[theorem]{Definition}

\theoremstyle{remark}
\newtheorem{remark}[theorem]{Remark}
\numberwithin{equation}{section}

\setlist[enumerate]{label=\arabic*),leftmargin=*,itemsep=2pt,topsep=3pt}
\allowdisplaybreaks[2]

\newcommand{\F}{\mathbb{F}_q}
\newcommand{\Fb}{\overline{\mathbb{F}}_q}
\newcommand{\PP}{\mathbb{P}}
\newcommand{\PG}{\mathrm{PG}}
\newcommand{\E}{\mathbb{E}}
\newcommand{\Chat}{\widehat{C}}
\newcommand{\J}{\mathcal{J}}
\newcommand{\fz}{\mathfrak{m}}
\newcommand{\Std}{\mathcal{S}}
\newcommand{\Far}{\mathcal{F}_k}
\newcommand{\dd}{\mathrm{d}}
\newcommand{\ceil}[1]{\lceil #1\rceil}
\newcommand{\floor}[1]{\lfloor #1\rfloor}
\newcommand{\step}[1]{\par\smallskip\noindent\textit{#1.}\enspace}
\newcommand{\arxiv}[1]{\href{https://arxiv.org/abs/#1}{arXiv:#1}}

\DeclareMathOperator{\Sh}{Sh}
\DeclareMathOperator{\sg}{\sigma}
\DeclareMathOperator{\dv}{div}
\DeclareMathOperator{\supp}{supp}
\DeclareMathOperator{\res}{res}
\DeclareMathOperator{\ev}{ev}
\DeclareMathOperator{\Var}{Var}
\DeclareMathOperator{\Tr}{Tr}
\DeclareMathOperator{\wt}{wt}
\DeclareMathOperator{\DHole}{DH}
\DeclareMathOperator{\ord}{ord}
\DeclareMathOperator{\Diff}{Diff}
\DeclareMathOperator{\Aut}{Aut}

\begin{document}
\title{Covering Radii and Deep Holes\\of Elliptic Curve Codes}
\author{Xuefei~Wu, Weijun~Fang, Qi~Liu, and~Haiyan~Zhou%
\thanks{Xuefei Wu, Qi Liu, and Haiyan Zhou are with the School of Mathematics, Nanjing Normal University, Nanjing, China (e-mails: 240901020@njnu.edu.cn; QiLiu67@aliyun.com; zhouhy@njnu.edu.cn).}%
\thanks{Weijun Fang is with the School of Cyber Science and Technology, Shandong University, Qingdao 266237, China (e-mail: fwj@sdu.edu.cn).}}
\maketitle

\begin{abstract}
Let $E$ be an elliptic curve over $\F$ with $N$ rational points, and let
$C=C_L(D,G)$ be the elliptic curve code associated with an evaluation set
$D\subsetneq E(\F)$ of size $n$ and an $\F$-rational divisor $G$ of degree
$k$ disjoint from $D$, where $0<k<n$. It is known that the covering radius
$\rho(C)$ is either $n-k-1$ or $n-k$. When $\rho(C)=n-k-1$, each point
$Q\in E(\F)\setminus D$ yields a family $\Std_Q=C_L(D,G+(Q))\setminus C$ of
deep holes. In this paper, we prove that $\rho(C)=n-k-1$ over every finite
field whenever $n\ge q+3$ and $2\le k\le n-3$. For $3\le k\le n-4$, we
also prove this equality at full length $n=N-1$ when $q\ge 1\,500$, and
for $n\ge 7q/8$ when $q\ge 14\,000$. Furthermore, fix
$0<\varepsilon\le 1/2$ and $c>2/\ln((1+\sqrt{5})/2)$. For $q$
sufficiently large in terms of $\varepsilon$ and $c$, if
$n\ge(\frac{1}{2}+\varepsilon)q$ and $\ceil{c\ln q}\le k\le n-11$, then
$\rho(C)=n-k-1$ and these families exhaust all deep holes of $C$. In
particular, we prove the classification predicted by Zhang and Wan in this
dimension range for full-length one-point codes over sufficiently large
finite fields of arbitrary characteristic.
\end{abstract}


\section{Introduction}\label{sec:intro}

\IEEEPARstart{L}{et} $C \subseteq \F^n$ be an $[n, k]_q$ linear code over the
finite field $\F$ of order $q$ and arbitrary characteristic $p \ge 2$. The
Hamming distance from a received word $u \in \F^n$ to $C$ and the
\emph{covering radius} of $C$ are defined by
\[
 d(u, C) = \min_{c \in C} \wt(u - c),\qquad
 \rho(C) = \max_{u \in \F^n} d(u, C),
\]
where $\wt(\cdot)$ denotes Hamming weight. A received word $u \in \F^n$
attaining $d(u, C) = \rho(C)$ is called a \emph{deep hole} of $C$, and we write
$\DHole(C)$ for the set of all deep holes of $C$. Since $d(\cdot,C)$ is
invariant under codeword translation and nonzero scalar multiplication, for
$k<n$ the deep holes partition into \emph{projective classes} modulo $C$ and $\F^\times$, each
of size $(q - 1)q^k$. Moreover, every $[n, k]_q$ linear code satisfies the redundancy bound
$\rho(C) \le n - k$~\cite{Cohen}.

Let $E$ be a smooth projective elliptic curve over $\F$ with identity point $O$,
let $\Fb$ be an algebraic closure of $\F$, let $\Gamma = E(\F)$ be the group
of $\F$-rational points of $E$, and write $N = |\Gamma|$. For an $\F$-rational
divisor $G = \sum_{P \in E(\Fb)} g_P (P)$ on $E$ (so the integers $g_P$ are
constant on Frobenius orbits) of degree $k = \deg G = \sum_P g_P$, its \emph{support} is
$\supp(G) = \{P \in E(\Fb) : g_P \ne 0\}$, and its \emph{Riemann--Roch space}
over $\F$ is
\[
 L(G) = \{f \in \F(E)^\times : \dv(f) + G \ge 0\} \cup \{0\},
\]
where $\dv(f) = \sum_{P \in E(\Fb)} \ord_P(f)(P)$ is the principal divisor of
$f$ and $\ord_P(f)$ denotes the valuation of $f$ at $P$. Let
$D \subsetneq \Gamma$ be a proper evaluation subset of size $n = |D|$ disjoint
from $\supp(G)$. The \emph{elliptic curve code} associated with $(D, G)$ is
\[
 C = C_L(D, G) = \bigl\{(f(P))_{P \in D} : f \in L(G)\bigr\} \subseteq \F^n.
\]
Henceforth assume $0 < k < n$. Riemann--Roch implies $\dim_{\F} C = k$ and injectivity
of evaluation on $L(G)$~\cite{Stich}. The standard one-point case is
$G = k(O)$ with $O \notin D$, while Theorems~\ref{thm:superlong}--\ref{thm:deepholes}
allow arbitrary $\F$-rational divisors $G$ disjoint from $D$.
We identify finite subsets of $\Gamma$ with their reduced effective divisors.

For each omitted rational point $Q \in \Gamma \setminus D$, Riemann--Roch implies
$\dim_{\F} L(G + (Q)) = k + 1$, and every nonzero function in $L(G + (Q))$ has
at most $k + 1$ zeros on $D$. Define the \emph{standard family}
\begin{align*}
 \Std(D, G) &= \bigcup_{Q \in \Gamma \setminus D} \Std_Q,\\
 \Std_Q &= C_L(D, G + (Q)) \setminus C_L(D, G).
\end{align*}
If $u \in \Std_Q$ is represented by $v\in L(G+(Q))$, then for every
$f\in L(G)$ the effective divisor $\dv(v-f)+G+(Q)$ has degree $k+1$
and contains every agreement point in $D$. Thus $d(u,C)\ge n-k-1$
(cf.~\cite[Lemma~3.1]{ZW} for the one-point case).
For $k\le n-2$, evaluation on $L(G+(Q))$ is injective, so $\Std_Q$ is nonempty.
For $k=n-1$, the code has codimension one and $\rho(C)=1$.
Together with the redundancy bound, we have
\[
 n - k - 1 \le \rho(C) \le n - k.
\]
Recall that an $[n, k', d']_q$ code is \emph{maximum distance separable} (MDS)
if $d' = n - k' + 1$; an $[n, k + 1, n - k]_q$ MDS code containing $C$ is an
\emph{MDS supercode} of $C$. Because $d_{\min}(C) \ge n - k$, a word
$u \in \F^n$ attains $d(u, C) = n - k$ if and only if $C + \F u$ is an MDS
supercode of $C$. Thus proving $\rho(C) = n - k - 1$ is equivalent to ruling
out all $(k + 1)$-dimensional MDS supercodes of $C$, whereas classifying
$\DHole(C)$ when $\rho(C) = n - k - 1$ asks whether $\DHole(C) = \Std(D, G)$. We study these questions in the ranges specified below.
Hughes~\cite{Hughes} constructed counterexamples to the original one-point
conjecture~\cite[Conjecture~1.4]{ZW} at $k=2$ and at redundancies three
and four. We propose the following variant for arbitrary rational divisors
and redundancy at least seven.

\begin{conjecture}[A full-length variant of the Zhang--Wan conjecture]\label{conj:zw_corr}
For every sufficiently large prime power $q$, every smooth elliptic curve
$E/\F$, $D = E(\F) \setminus \{O\}$ ($n = N - 1$), and every $\F$-rational
divisor $G$ of degree $k$ disjoint from $D$ with $3 \le k \le n - 7$,
\[
 \rho\bigl(C_L(D, G)\bigr) = n - k - 1
 \quad\text{and}\quad
 \DHole\bigl(C_L(D, G)\bigr) = \Std_O.
\]
\end{conjecture}

\subsection{Related Work}

Determining covering radii and deep holes is a classical problem in coding
theory~\cite{Cohen}. For a Reed--Solomon code of dimension $k < n$ evaluated
at $n$ distinct elements of $\F$, Lagrange interpolation implies
$\rho \le n - k$, while every polynomial of degree $k$ agrees with any
polynomial of degree less than $k$ in at most $k$ positions and thus defines a
deep hole at distance $n - k$. At full length $n = q$, the Cheng--Murray
conjecture~\cite{CM}, in the corrected form of~\cite[Conjecture~1.1]{Fang},
asserts that these degree-$k$ words are the only deep holes for
$3 \le k \le q - 2$, excluding $k = q - 3$ when $q$ is even. Kaipa~\cite{Kaipa}
related deep holes to one-coordinate MDS extensions of the dual code and
established the classification for $3 \le k \le q - 2$ with
$k \ge \floor{(q - 1)/2}$, including the exceptional family at $k = q - 3$ in
even characteristic. Recent work of Chen and Huang~\cite[Theorem~1.1]{CHRS}
for $q > 19\,683$ and $2 \le k \le q - 2$, Fang~\cite[Theorem~1.2]{Fang} for
$3 \le k \le \floor{q/2}$ over every finite field, and
Fan~\cite[Theorem~1.1.1]{Fan} for $n = q$, $n = q - 1$, and shorter evaluation
sets settles the full-length classification. For projective Reed--Solomon
codes, Zhang, Wan, and Kaipa~\cite{ZWK} classified the deep holes up to
redundancy four, and Fan~\cite[Theorems~2.1.1--2.1.3]{Fan} treated redundancies
five through twelve and further ranges of larger redundancy.

Algebraic geometry codes were introduced by Goppa~\cite{Goppa} as a
generalization of Reed--Solomon codes to higher-genus curves, allowing code
lengths beyond $q + 1$. Elliptic curve codes form the genus-$1$ case:
replacing $G$ by $G + (Q)$ at an omitted rational point $Q$ relaxes the local
valuation condition by one, analogous to raising the polynomial degree
by one, yet the covering radius can drop to $n - k - 1$. For general algebraic
geometry codes, Janwa~\cite{Janwa} proved lower bounds on $\rho$ in terms of
the genus and the number of rational points. For elliptic curve codes, Bartoli,
Giulietti, and Platoni~\cite{BGP} constructed infinite families of MDS codes
with $n < q + 1$ and $\rho = n - k - 1$, while Zhu and Zhao~\cite{ZZ} studied
duals and covering radii of extended algebraic geometry codes, obtaining
two-value bounds for extended elliptic codes in odd characteristic under
additional MDS hypotheses. On deep holes of elliptic curve codes, Zhang and
Wan~\cite[Theorem~1.2]{ZW} treated $C_L(D, k(O))$ in odd characteristic for
$n \ge q + 3$ under at least one of the conditions $n \ge q + k$, $q$ prime, or
$k \le \sqrt{q}$. For $2 \le k \le n - 3$ their result implies
$\rho(C) = n - k - 1$ and yields $(N - n)(q - 1)q^k$ distinct deep holes in the
standard families; their radius statement also includes $k = n - 2$, which
requires correction as shown in Section~\ref{sec:prelim}. For odd $q$,
$N \ge q + 4$, and $D = \Gamma \setminus \{O\}$, they further conjectured that
$\Std_O$ exhausts all deep holes of the one-point code for
$2 \le k \le n - 3$~\cite[Conjecture~1.4]{ZW}.

Because $\rho(C) = n - k - 1$ is equivalent to the nonexistence of
$(k + 1)$-dimensional MDS supercodes of $C$, determining $\rho(C)$ is closely
connected to the MDS conjecture and the geometry of elliptic curves. Recent
progress on the MDS conjecture~\cite{CHMDS,CHZ,FanMDS} rules out
$[n, k + 1, n - k]_q$ MDS codes of length $n \ge q + 3$ in characteristic two,
in characteristic at least five, and outside an intermediate dimension range in
characteristic three. For $n \le q + 1$, however, MDS codes with these
parameters exist, so nonexistence results for general MDS codes do not apply,
and geometric properties of the curve are needed; earlier work on secants of
plane cubics and extensions of near-MDS elliptic codes~\cite{HV,Giulietti,AB}
is closely related to the secant estimates in Section~\ref{sec:cubic}. By
contrast, whether $C_L(D, G)$ itself is MDS is governed by restricted subset
sums on $E(\F)$~\cite[Proposition~4.1]{LWZ}, \cite[Lemma~3]{CHM}; Han and
Ren~\cite{HR,HRsums} and Chen and Huang~\cite{CHsums} bounded the maximum
length of nontrivial MDS elliptic curve codes near $q/2$, and Chen, Hu, and
Ma~\cite{CHM} determined these exact maximum lengths over all finite fields,
showing that the longer codes considered here generally have minimum distance
$n - k$.

\subsection{Main Results}

We first determine the covering radius $\rho(C) \in \{n - k - 1, n - k\}$ by
ruling out $(k + 1)$-dimensional MDS supercodes of $C$. For $n \ge q + 3$ and $2\le k\le n-3$,
we combine known bounds on the length of MDS codes with saturating sets in characteristic three.
This removes the auxiliary hypotheses in~\cite[Theorem~1.2]{ZW} throughout
this dimension range and allows arbitrary characteristic and general $G$.

\begin{theorem}\label{thm:superlong}
Let $q$ be any prime power, let $E/\F$ be an elliptic curve, let
$D \subsetneq E(\F)$ have size $n \ge q + 3$, and let $G$ be an $\F$-rational
divisor of degree $k$ disjoint from $D$ with $2 \le k \le n - 3$. Then
$C = C_L(D, G)$ satisfies
\[
 \rho(C) = n - k - 1,\qquad
 d_{\min}(C) = n - k,\qquad
 d_{\min}(C^\perp) = k.
\]
In particular, for every $Q \in E(\F) \setminus D$, each word in $\Std_Q$ is a
deep hole of $C$.
\end{theorem}

The condition $n \ge q + 3$ requires $N \ge q + 4$ and therefore excludes curves
with $N \le q + 3$ even at full length. To cover every elliptic curve and
lengths below $q$, we use shortening and duality to translate the MDS property
into coplanarity in $\PG(3, q)$, combining tangent envelopes in low dimension
with osculating planes and a weighted covering argument in high dimension.

\begin{theorem}\label{thm:cr_main}
Let $E/\F$ be an elliptic curve with $N = |E(\F)|$, let $D \subsetneq E(\F)$
have size $n$, and let $G$ be an $\F$-rational divisor of degree $k$ disjoint
from $D$ with $3 \le k \le n - 4$. Then $\rho(C_L(D, G)) = n - k - 1$ in each
of the following cases:
\begin{enumerate}
\item $n = N - 1$ (full length) and $q \ge 1\,500$;
\item $n \ge \frac{7}{8}q$ and $q \ge 14\,000$.
\end{enumerate}
\end{theorem}

The restriction $k \le n - 4$ is necessary: at redundancy three, $\rho(C)$ can
equal $3$ even at full length (Section~\ref{subsec:redundancy-three}). Sharper
bounds on the field size and code length under additional hypotheses are
obtained in Section~\ref{subsec:refine-b}.

Once $\rho(C) = n - k - 1$, every word in $\Std(D, G)$ is a deep hole. To
classify all deep holes for $n\ge(1/2+\varepsilon)q$ with fixed $0<\varepsilon\le1/2$, we combine character sum estimates
on finite divisor class groups with rational interpolation in high
dimension and Fourier analysis of local syndromes in low and middle dimensions.
Put
\[
 \varphi = \frac{1 + \sqrt{5}}{2},\qquad
 c_* = \frac{2}{\ln\varphi}.
\]

\begin{theorem}\label{thm:deepholes}
Fix $\varepsilon \in (0, 1/2]$ and $c > c_* = 2/\ln\varphi$. There exists an
effective constant $q_0(\varepsilon, c) > 0$ such that for every prime power
$q \ge q_0(\varepsilon, c)$, every smooth elliptic curve $E/\F$, every proper
subset $D \subsetneq E(\F)$ of size
\[
 n \ge \left(\frac{1}{2} + \varepsilon\right)q,
\]
and every $\F$-rational divisor $G$ disjoint from $D$ of degree $k$ satisfying
\[
 \ceil{c\ln q} \le k \le n - 11,
\]
the elliptic curve code $C = C_L(D, G)$ satisfies
\begin{equation}\label{eq:conc}
\begin{aligned}
 \rho(C) &= n - k - 1,\qquad
 \DHole(C) = \Std(D, G),\\
 |\DHole(C)| &= (N - n)(q - 1)q^k.
\end{aligned}
\end{equation}
In particular, $C$ has exactly $N - n$ projective classes of deep holes.
\end{theorem}

For $D=\Gamma\setminus\{O\}$ and $G=k(O)$ this proves the conclusion
of~\cite[Conjecture~1.4]{ZW} in the stated dimension range for sufficiently
large $q$, without the restrictions on the characteristic or on $N$.

\begin{corollary}\label{cor:full}
Fix $c > 2/\ln\varphi$. There exists an effective constant $q_0(c) > 0$ such
that for every prime power $q \ge q_0(c)$, every smooth elliptic curve $E/\F$,
and $D = E(\F) \setminus \{O\}$ ($n = N - 1$), the one-point code
$C_k = C_L(D, k(O))$ satisfies $\rho(C_k) = n - k - 1$,
$\DHole(C_k) = C_L(D, (k + 1)(O)) \setminus C_L(D, k(O))$, and
$|\DHole(C_k)| = (q - 1)q^k$ for all $\ceil{c\ln q} \le k \le n - 11$.
\end{corollary}

Indeed, Hasse's bound implies $n = N - 1 \ge q - 2\sqrt{q} \ge 9q/10$ for
$q \ge 400$, so Theorem~\ref{thm:deepholes} applies with $\varepsilon = 2/5$,
and all deep holes form a single projective class. Table~\ref{tab:overview}
summarizes our main results.

\begin{table*}[t]
\centering
\caption{Covering radii and deep holes of $C = C_L(D, G)$}
\label{tab:overview}
\footnotesize
\setlength{\tabcolsep}{4pt}
\renewcommand{\arraystretch}{1.45}
\arrayrulecolor{black!20}
\begin{tabular*}{\linewidth}{@{\extracolsep{\fill}}lllll@{}}
\textbf{Field size $q$} & \textbf{Conditions on $n, D, G$} & \textbf{Dimension $k$} & \textbf{Conclusion} & \textbf{Reference} \\
\midrule[0.6pt]
Any prime power & $n \ge q + 3$ & $2 \le k \le n - 3$ & $\rho(C) = n - k - 1$ & Theorem~\ref{thm:superlong} \\
\midrule[0.4pt]
$q \ge 1\,500$ & $n = N - 1$ & $3 \le k \le n - 4$ & $\rho(C) = n - k - 1$ & Theorem~\ref{thm:cr_main}(1) \\
\midrule[0.4pt]
$q \ge 14\,000$ & $n \ge 7q/8$ & $3 \le k \le n - 4$ & $\rho(C) = n - k - 1$ & Theorem~\ref{thm:cr_main}(2) \\
\midrule[0.6pt]
Sufficiently large & $n \ge (1/2 + \varepsilon)q$ & $\ceil{c\ln q} \le k \le n - 11$ & $\DHole(C) = \Std(D, G)$ & Theorem~\ref{thm:deepholes} \\
\midrule[0.4pt]
Sufficiently large & $D = \Gamma \setminus \{O\}$, $G = k(O)$ & $\ceil{c\ln q} \le k \le n - 11$ & $\DHole(C_k) = \Std_O$ & Corollary~\ref{cor:full} \\
\midrule[0.4pt]
\end{tabular*}
\arrayrulecolor{black}
\par\vspace{3pt}\noindent\parbox{\linewidth}{\scriptsize\raggedright
Note: In the last two rows, $c > c_*$ is fixed; in Theorem~\ref{thm:deepholes}, $0 < \varepsilon \le 1/2$ is fixed.}
\end{table*}

\subsection{Organization}

Section~\ref{sec:prelim} collects preliminaries on elliptic curve codes, subset
sums, and coplanarity in $\PG(3, q)$, along with the basic reductions for
covering radii and deep holes. Section~\ref{sec:cubic} bounds secants of plane
cubics, proves Theorem~\ref{thm:superlong}, and treats codes of redundancy
three. Sections~\ref{sec:low_cr} and~\ref{sec:cover} prove
Theorem~\ref{thm:cr_main} in low and high dimensions, respectively.
Section~\ref{sec:elim} establishes an elimination criterion for nonstandard
deep holes. Sections~\ref{sec:high} and~\ref{sec:low} apply this criterion via
interpolation and local syndromes, respectively, to prove
Theorem~\ref{thm:deepholes} and Corollary~\ref{cor:full}.
Section~\ref{sec:concl} summarizes the results and discusses the remaining cases.

\section{Preliminaries}\label{sec:prelim}

For any integer $m\ge1$, put $m\Gamma=\{mP:P\in\Gamma\}$ and
$\Gamma[m]=\{P\in\Gamma:mP=O\}$. For an $\F$-rational divisor
$J = \sum_{P \in E(\Fb)} J_P(P)$ on $E$, write
$\sg(J) = \sum_{P \in E(\Fb)} J_P P \in \Gamma$ for its \emph{group sum}, and
let $a_q = q + 1 - N$ be the Frobenius trace of $E$.
We recall three facts from~\cite[III.3.5, III.6.4, V.1.1]{Silverman}
and~\cite[Section~1.5]{Stich}:
\begin{itemize}[leftmargin=*,itemsep=1pt,topsep=2pt]
\item \emph{Riemann--Roch:} $\dim_{\F} L(J) = \deg J$ if $\deg J > 0$;
$\dim_{\F} L(J) = 1$ if $\deg J = 0$ and $J \sim 0$; and $\dim_{\F} L(J) = 0$
otherwise.
\item \emph{Linear equivalence:} two $\F$-rational divisors $J_1, J_2$ are
linearly equivalent over $\F$ ($J_1 \sim J_2$, i.e., $J_1 - J_2 = \dv(f)$ for
some $f \in \F(E)^\times$) if and only if $\deg J_1 = \deg J_2$ and
$\sg(J_1) = \sg(J_2)$.
\item \emph{Hasse and torsion bounds:} $|a_q| = |q + 1 - N| \le 2\sqrt{q}$,
$|\Gamma[2]| \le 4$ ($|\Gamma[2]| \le 2$ when $p = 2$), and $|\Gamma[3]| \le 9$.
\end{itemize}
For the equivalence over $\F$, put $J=J_1-J_2$. If $J$ is principal over
$\Fb$, then $L(J)$ has dimension one after scalar extension, hence also
over $\F$ by base change for global sections. A nonzero $f\in L(J)$
then satisfies $\dv(f)+J=0$ by degree.

\begin{definition}\label{def:codeops}
Let $C_0 \subseteq \F^D$ be a linear code indexed by $D$, and let
$I, X \subseteq D$.
\begin{enumerate}
\item The \emph{dual code} is
$C_0^\perp = \{w \in \F^D : \sum_{P \in D} c_P w_P = 0 \text{ for all } c \in C_0\}$.
\item The \emph{punctured code} on $X$ is
$C_0|_X = \{(c_P)_{P \in X} : c \in C_0\} \subseteq \F^X$.
\item The \emph{shortened code} on $I$ is
$\Sh_I C_0 = \{(c_P)_{P \in D \setminus I} : c \in C_0,\ c_P = 0 \text{ for all } P \in I\} \subseteq \F^{D \setminus I}$.
\end{enumerate}
\end{definition}

For $J\subseteq D$, extending by zeros on $J$ shows that
$\Sh_J(C_0^\perp) = (C_0|_{D \setminus J})^\perp$.
Shortening an $[n, k', n - k' + 1]_q$ MDS code on fewer than $k'$ positions, or
puncturing it to any subset of size at least $k'$, preserves the MDS property.

To evaluate sections of auxiliary divisors $J$ whose supports may meet $D$, fix
once and for all a \emph{local uniformizer} $t_P$ at each point $P \in E(\Fb)$
(a rational function with $\ord_P(t_P) = 1$, chosen in $\F(E)$ when
$P \in \Gamma$). For any $\F$-rational divisor $J$ with coefficient $J_P$ at
$P$ and any $h \in L(J)$, we write
\[
 h[J, P] = \bigl(t_P^{J_P} h\bigr)(P).
\]
Whenever $P \notin \supp J$, this is ordinary evaluation $h(P)$; in general it
respects products: $(h_1 h_2)[J_1 + J_2, P] = h_1[J_1, P]\, h_2[J_2, P]$, and
the kernel of evaluation on a finite subset $T \subseteq \Gamma$ is $L(J - T)$.

For any finite-dimensional vector space $V$ over a field $K$, we write
\begin{itemize}[leftmargin=*,itemsep=1pt,topsep=2pt]
\item $\PP(V)$ for its \emph{projectivization} (the set of $1$-dimensional
$K$-subspaces of $V$), writing $[v] \in \PP(V)$ for the line $K v$ spanned by
$v \in V \setminus \{0\}$;
\item $V^\vee = \operatorname{Hom}_K(V, K)$ for its \emph{dual vector space}
of $K$-linear functionals on $V$;
\item $W^\perp = \{\lambda \in V^\vee : \lambda(f) = 0 \text{ for all } f \in W\} \subseteq V^\vee$
for the \emph{annihilator} of a subspace $W \subseteq V$ (not to be confused
with the dual code $C_0^\perp$ in Definition~\ref{def:codeops}).
\end{itemize}
In particular, $\PG(m, q) = \PP(\F^{m + 1})$ denotes $m$-dimensional
projective space over $\F$, and $\langle \cdot \rangle$ denotes projective span.

\begin{definition}\label{def:proj}
Let $H$ be an $\F$-rational divisor on $E$ of degree $m + 1 \ge 1$, so that
$\dim_{\F} L(H) = m + 1$.
\begin{enumerate}
\item The \emph{evaluation linear form} at $T \in E(\Fb)$ is
$\ell_T = \ev_{H, T}$, defined by $\ell_T(f) = f[H, T]$ (an element of
$L(H)^\vee$ when $T \in \Gamma$, and of $(L(H) \otimes_{\F} \Fb)^\vee$ in
general; we write $\ell_T$ when $H$ is fixed and $\ev_{H, T}$ when $H$ varies).
Changing $t_T$ multiplies $\ell_T$ by a nonzero scalar.
When $\deg H=1$, this form vanishes at the unique base point.
\item Choosing an $\F$-basis $\{s_0, \dots, s_m\}$ of $L(H)$ identifies
$L(H)^\vee \cong \F^{m + 1}$ via
$\lambda \mapsto (\lambda(s_0), \dots, \lambda(s_m))$, and hence identifies
$\PP(L(H)^\vee) \cong \PG(m, q)$. For $\deg H\ge2$, Riemann--Roch implies
$\dim L(H-(T))=\deg H-1$ over $\Fb$ at every geometric point $T$,
so the complete linear series has no base points. It defines a morphism
$\phi_H:E\to\PP^m_{\F}$ by
$T\mapsto[\ell_T]=[s_0[H,T]:\dots:s_m[H,T]]$,
which sends $\Gamma$ into $\PG(m,q)$. For $\deg H\ge3$ this is a
\emph{projective embedding}. Its image $E_H=\phi_H(E)$ is a smooth
\emph{plane cubic} when $\deg H=3$ and a smooth \emph{elliptic normal quartic}
when $\deg H=4$.
\item For $\deg H\ge2$ and an effective $\F$-rational divisor $Z$ on $E$, its \emph{projective
span} under $\phi_H$ is the projective subspace
$\langle Z \rangle_H = \PP(L(H - Z)^\perp) \subseteq \PP(L(H)^\vee) \cong \PG(m, q)$
(omitting the subscript when $H$ is clear). Note that when $Z \subseteq \Gamma$
is a finite set of rational points, $L(H - Z) = \bigcap_{P \in Z} \ker \ell_P$,
so $L(H - Z)^\perp = \operatorname{span}_{\F}\{\ell_P : P \in Z\}$ and
$\langle Z \rangle_H$ is the projective span of $\phi_H(Z)$.
\item In $\PG(3, q)$, the \emph{pencil of planes} through a line $\Lambda$ is
the set of all $q + 1$ planes over $\F$ containing $\Lambda$.
\item When $\deg H = 3$, a \emph{secant} of the plane cubic $E_H$ is a line
$\langle P, Q \rangle$ joining two distinct $\F$-rational points
$P, Q \in E_H(\F)$ (more generally, an \emph{$i$-secant} meets $E_H(\F)$ in
exactly $i$ distinct points). When $\deg H = 4$, a \emph{chord} of the
elliptic normal quartic $E_H$ is a line $\langle P, Q \rangle$ joining two
distinct points $P, Q \in E_H$.
\end{enumerate}
\end{definition}

Fix also a nonzero invariant differential $\omega$ on $E$ defined over $\F$ (so
$\dv(\omega) = 0$), and write $\res_P(\eta)$ for the residue of a differential
$\eta$ at a rational point $P$~\cite[Definition~4.2.10]{Stich}.
For $C=C_L(D,G)$ with $0<k<n$, put $H=D-G$ of degree $n-k$.
At $P\in D$ we have $H_P=1$. Writing $\omega=u_P\,\dd t_P$ locally,
with $u_P(P)\ne0$, yields
\[
 \res_P(h\omega)=u_P(P)\,h[H,P]\qquad(h\in L(H)).
\]
For $f\in L(G)$ and $h\in L(H)$, we have $fh\in L(D)$, so $fh\omega$
has at most simple poles on $D$ and no other poles. The residue
theorem~\cite[Corollary~4.3.3]{Stich} implies
$\sum_{P \in D} f(P)\res_P(h\omega) = 0$. The map
$h \mapsto (\res_P(h\omega))_{P \in D}$ from $L(H)$ to $C^\perp$ is injective
(its kernel is $L(-G) = \{0\}$) and hence an isomorphism since
$\dim_{\F} L(H) = n - k = \dim_{\F} C^\perp$. If $n-k\ge2$, the columns
of a parity-check matrix of $C$ represent the points $\phi_H(P)$,
$P\in D$, in $\PG(n-k-1,q)$, up to a common change of basis.

\step{The endpoint $k=n-2$}
Here $\deg H=2$. Put $s=\sg(H)$. For distinct $P,Q\in\Gamma$, we have
$\phi_H(P)=\phi_H(Q)$ if and only if $\dim L(H-(P)-(Q))=1$, or equivalently
$P+Q=s$. The fibers on $\Gamma$ are therefore the orbits of $P\mapsto s-P$.
For $q>9$, Hasse's bound implies
\begin{align*}
 |\phi_H(D)| &\le |\phi_H(\Gamma)|
  =\frac{N+|\{P\in\Gamma:2P=s\}|}{2}\\
 &\le \frac{q+5+2\sqrt q}{2}<q+1.
\end{align*}
Every syndrome occurs since the parity-check matrix has rank two.
A nonzero syndrome in a missing direction cannot be realized by a word
of weight at most one. Hence $\rho(C)=2$. For example,
$E/\mathbb F_{11}:y^2=x^3+x+2$ has $16$ rational points. Taking
$D=\Gamma\setminus\{O,(5,0)\}$ and $G=12(O)$ yields $n=14=q+3$
with $q$ prime. Thus the radius assertion in~\cite[Theorem~1.2(ii)
and Remark~1.3, p.~4499]{ZW} cannot include this endpoint.
Indeed, at $k=n-2$ the argument in~\cite[proof of Theorem~3.3,
p.~4501]{ZW} would have to rule out an $[n-1,n-2,2]_q$ MDS code,
but the single-parity-check code has exactly these parameters.

\step{Projection}
For $A\subseteq D$ with $|A|<n-k-2$, projection from $\langle A\rangle_H$
is induced by restriction $L(H)^\vee\to L(H-A)^\vee$.
On $E\setminus A$ it sends $\phi_H(T)$ to $\phi_{H-A}(T)$.
The latter morphism extends across $A$ since $\deg(H-A)\ge3$.
For $A=\varnothing$ we take the center to be empty and the projection
to be the identity. The kernel of restriction is $L(H-A)^\perp$.
Thus for a projective point $P\notin\langle A\rangle_H$ with image $P_A$
and any $B\subseteq D\setminus A$,
\begin{equation}\label{eq:proj_lift}
 P_A \in \langle B \rangle_{H - A}
 \iff P \in \langle A \cup B \rangle_H.
\end{equation}

\subsection{Pair Counts, Subset Sums, and Standard Words}

For any subset $W \subseteq \Gamma$ and any $z \in \Gamma$, define the
\emph{pair count}
$b_z(W) = |W \cap (z - W)| = |\{(Q, R) \in W^2 : Q + R = z\}|$.

\begin{lemma}\label{lem:pairs}
For any subset $W \subseteq \Gamma$ and any $z \in \Gamma$, putting
$W^c = \Gamma \setminus W$, the number of unordered pairs $\{Q, R\} \subseteq W$
of distinct points satisfying $Q + R = z$ is at least
\[
 \frac{1}{2}\bigl(2|W| - N - |\Gamma[2]| + b_z(W^c)\bigr)
 \ge |W| - \frac{N + |\Gamma[2]|}{2}.
\]
\end{lemma}
\begin{proof}
Since $W$ and $W^c$ are complements in $\Gamma$, inclusion--exclusion yields
$|W \cap (z - W)| = N - |W^c \cup (z - W^c)| = 2|W| - N + b_z(W^c)$.
Discarding the at most $|\Gamma[2]|$ fixed points of $Q \mapsto z - Q$ and
dividing by two gives the stated bound.
\end{proof}

\begin{lemma}\label{lem:subsum}
Let $A \subseteq \Gamma$ satisfy $a_0 = |A| \ge 6$ and
$2a_0 - N \ge |\Gamma[2]| + 3$. Then for every integer $j$ with
$2 \le j \le a_0 - 2$ and every $z \in \Gamma$, there exists a $j$-element
subset of $A$ whose group sum equals $z$.
\end{lemma}
\begin{proof}
Passing to complements in $A$ (replacing $j$ by $a_0 - j$ and $z$ by
$\sg(A) - z$) if necessary, assume $2 \le j \le a_0/2$. Since the
$\binom{a_0}{2}$ unordered distinct pairs in $A$ have sums in $\Gamma$, some
sum $\gamma \in \Gamma$ is realized by at least $a_0(a_0 - 1)/(2N) > a_0/4$ disjoint
unordered pairs in $A$ (as $2a_0 - N \ge 3$ implies $a_0 - 1 > N/2$); reserve
$\floor{a_0/4} + 1$ such pairs. If $j$ is odd, choose a point $X \in A$ outside
these reserved pairs (possible since $2(\floor{a_0/4} + 1) < a_0$ for
$a_0 \ge 6$) and put $A' = A \setminus \{X\}$; if $j$ is even, put $A' = A$
and $X = O$. Set $i = \floor{(j - 2)/2} \le \floor{a_0/4} - 1$ and
$y = z - X - i \gamma$. Since
$2|A'| - N \ge 2(a_0 - 1) - N \ge |\Gamma[2]| + 1$, Lemma~\ref{lem:pairs}
yields a distinct pair $\{P, y - P\} \subseteq A'$ of sum $y$. This pair meets
at most two of the reserved pairs, leaving at least $\floor{a_0/4} - 1 \ge i$
disjoint reserved pairs of sum $\gamma$. Adjoining $i$ of them (and $X$ if $j$ is
odd) produces $j$ distinct points of $A$ summing to $z$.
\end{proof}

Write $\Far = \{u \in \F^n : d(u, C) \ge n - k - 1\}$ for the set of received
words at distance at least $n - k - 1$ from $C$; equivalently, $u \in \Far$ if
and only if
\begin{equation}\label{eq:far}
 \bigl|\{P \in D : f(P) = u_P\}\bigr| \le k + 1
 \qquad\text{for all } f \in L(G).
\end{equation}
Under the hypotheses of Lemma~\ref{lem:radius} below, Lemma~\ref{lem:subsum}
shows that every standard word lies at exact distance $n-k-1$ from $C$,
reducing Theorem~\ref{thm:deepholes} to the inclusion $\Far\subseteq\Std(D,G)$.

\begin{lemma}\label{lem:radius}
Suppose $n \ge 6$, $2n - N \ge |\Gamma[2]| + 3$, and $2 \le k \le n - 3$. Then
the sets $\Std_Q$ ($Q \in \Gamma \setminus D$) are pairwise disjoint of size
$(q - 1)q^k$, every word in $\Std(D, G)$ has distance $n - k - 1$ from $C$, and
$|\Std(D, G)| = (N - n)(q - 1)q^k$. Consequently, \eqref{eq:conc} holds once
$\Far \subseteq \Std(D, G)$.
\end{lemma}
\begin{proof}
Fix $Q \in \Gamma \setminus D$. Applying Lemma~\ref{lem:subsum} to $A = D$ with
$j = k + 1 \in [3, n - 2]$ and $z = \sg(G) + Q$ produces a $(k + 1)$-subset
$T \subseteq D$ satisfying $T \sim G + (Q)$. Let $h \in L(G + (Q))$ have
$\dv(h) = T - G - (Q)$. Since $Q \notin T$, we have $h \notin L(G)$, and
$\dim_{\F}(L(G+(Q))/L(G))=1$. Thus every $v\in L(G+(Q))\setminus L(G)$
has the form $v=f+ch$ with $f\in L(G)$ and $c\in\F^\times$.
It agrees with $f$ on $T$. For any $f'\in L(G)$, the nonzero section
$v-f'\in L(G+(Q))$ has at most $k+1$ zeros on $D$. Hence every word
in $\Std_Q$ has distance exactly $n-k-1$ from $C$.
Since $k+1<n$, evaluation on $L(G+(Q))$ is injective and
$|\Std_Q|=q^{k+1}-q^k=(q-1)q^k$.
For distinct $Q_1,Q_2\in\Gamma\setminus D$, evaluation is injective on
$L(G+(Q_1)+(Q_2))$ since $k+2<n$. As
$L(G+(Q_1))\cap L(G+(Q_2))=L(G)$, the two standard families are
disjoint. If
$\Far \subseteq \Std(D, G)$, then no word lies at distance $n - k$ from $C$, whence
$\rho(C) = n - k - 1$ and $\DHole(C) = \Far = \Std(D, G)$.
\end{proof}

\subsection{A Common Coplanarity Criterion in \texorpdfstring{$\PG(3, q)$}{PG(3, q)}}

For the coplanarity argument in Sections~\ref{sec:low_cr} and~\ref{sec:cover},
suppose that $3\le k\le n-4$ and that $C=C_L(D,G)$ admits an
$[n,k+1,n-k]_q$ MDS supercode $\Chat=C+\F u$. We analyze both
inclusions
\[
 C \subset \Chat,\qquad \Chat^\perp \subset C^\perp.
\]
Choosing subsets $I, J \subseteq D$ of sizes $|I| = k - 3 \ge 0$ and
$|J| = n - k - 4 \ge 0$, put $Y = D \setminus I$ ($|Y| = n - k + 3$) and
$X = D \setminus J$ ($|X| = k + 4$). Shortening $C \subset \Chat$ on $I$ and
shortening $\Chat^\perp \subset C^\perp$ on $J$ each produce a pair of codes
$U_3 \subset U_4$ with $\dim_{\F} U_i = i$ (Table~\ref{tab:shortening}):
\begin{itemize}[leftmargin=*,itemsep=2pt,topsep=2pt]
\item \emph{Primal row:} $U_3 = \Sh_I C = C_L(Y, G - I)$ of dimension
$\deg(G - I) = 3$ sits inside the $[n - k + 3, 4, n - k]_q$ MDS code
$U_4 = \Sh_I \Chat$.
\item \emph{Dual row:} $U_4 = \Sh_J C^\perp = (C|_X)^\perp$, whose columns
(by residue duality on $X$, up to nonzero scaling) lie on the elliptic normal
quartic $E_{X - G} \subset \PG(3, q)$, contains the $[k + 4, 3, k + 2]_q$ MDS
code $U_3 = \Sh_J \Chat^\perp$.
\end{itemize}

\begin{table}[t]
\centering
\caption{Primal and dual shortenings yielding $U_3 \subset U_4$ in $\PG(3, q)$}
\label{tab:shortening}
\small
\renewcommand{\arraystretch}{1.4}
\arrayrulecolor{black!20}
\begin{tabular}{@{}llll@{}}
\textbf{Set} & \textbf{$U_3$} & \textbf{$U_4$} & \textbf{Embedding} \\
\midrule[0.6pt]
$Y$ & $\Sh_I C$ & $\Sh_I \Chat$ (MDS) & $\phi_{G - I}$ on $U_3$ \\
\midrule[0.4pt]
$X$ & $\Sh_J \Chat^\perp$ (MDS) & $\Sh_J C^\perp$ & $\phi_{X - G}$ on $U_4$ \\
\midrule[0.4pt]
\end{tabular}
\arrayrulecolor{black}
\end{table}

\begin{proposition}\label{prop:pencil}
In either row of Table~\ref{tab:shortening}, fix a generator matrix $M_4$
of $U_4$ and denote its projective columns by $v_P\in\PG(3,q)$.
The inclusion $U_3\subset U_4$ determines a unique center
$b\in\PG(3,q)$ from which projection gives the projective columns of $U_3$.
Moreover, any three columns $v_P$ are linearly independent, and $b$ lies on
no line through two columns. For distinct points $R,P$, define the planes in the
pencil through $\langle v_R,v_P\rangle$ by
\begin{align*}
 \pi_{RP}(Q)&=\langle v_R,v_P,v_Q\rangle\qquad (Q\notin\{R,P\}),\\
 \pi_{RP}(b)&=\langle v_R,v_P,b\rangle.
\end{align*}
Then
\begin{align}
 U_4 \text{ is MDS} &\iff \pi_{RP}(Q)\ne\pi_{RP}(Q')
   \ \text{(distinct }R,P,Q,Q'\text{)},\label{eq:test1}\\
 U_3 \text{ is MDS} &\iff \pi_{RP}(Q)\ne\pi_{RP}(b)
   \ \text{(distinct }R,P,Q\text{)}.\label{eq:test2}
\end{align}
\end{proposition}
\begin{proof}
For a generator matrix $M_3$ of $U_3$, there is a unique rank-three
matrix $B$ with $M_3=BM_4$ since the rows of $M_4$ form a basis of $U_4$.
The center $b=\PP(\ker B)$ is unchanged by a change of row basis of $M_3$.
In the primal row, $U_4$ is MDS of dimension $4$, so any four (hence any three)
columns $v_P$ are independent; $U_3 = C_L(Y, G - I)$ comes from the degree-$3$
embedding $\phi_{G - I}$ (whose image $E_{G - I}$ is a smooth plane cubic), so
any two projected columns are distinct. In the dual row, $U_4$ comes from
$\phi_{X - G}$ of degree $4$ (whose image $E_{X - G}$ is an elliptic normal
quartic, where no three points are collinear since
$\dim L(X - G - (P) - (Q) - (R)) = 1$), so any three columns are independent;
$U_3$ is MDS of dimension $3$, so any two projected columns are independent. In
both rows, independence of pairs of projected columns implies $b \notin \langle v_R, v_P \rangle$,
so $\pi_{RP}(b)$ and $\pi_{RP}(Q)$ are well-defined planes through
$\langle v_R, v_P \rangle$. Then $U_4$ fails to be MDS if and only if four
distinct columns are coplanar ($\pi_{RP}(Q) = \pi_{RP}(Q')$), and $U_3$ fails
to be MDS if and only if three distinct projected columns are collinear
($b \in \langle v_R, v_P, v_Q \rangle$, i.e., $\pi_{RP}(Q) = \pi_{RP}(b)$).
\end{proof}

In Table~\ref{tab:shortening}, the elliptic group law
governs $\pi_{RP}(b)$ in the primal row (collinear triples on $E_{G - I}$) and
repeated planes $\pi_{RP}(Q) = \pi_{RP}(Q')$ in the dual row (coplanar
quadruples on $E_{X - G}$). For Theorems~\ref{thm:cr_main} and~\ref{thm:threeq},
we split between the primal shortening ($3 \le k < k_*$,
Section~\ref{sec:low_cr}) and the dual shortening ($k_* \le k \le n - 4$,
Section~\ref{sec:cover}) at an explicit value $k_*$ listed in
Table~\ref{tab:cutoffs}.

\section{Covering Radius for \texorpdfstring{$n\ge q+3$}{n >= q+3} and Redundancy Three}\label{sec:cubic}

We first estimate the number of secants to a smooth plane cubic.
This estimate provides the saturating sets needed in characteristic three
for Theorem~\ref{thm:superlong}. We then apply it to codes of
redundancy three. Section~\ref{sec:cover} uses the same estimate
after projecting an elliptic quartic onto a plane.

We use the following convention throughout Sections~\ref{sec:cubic}--\ref{sec:cover}.
For a divisor $J$ on $E$, the zero divisor of a nonzero \emph{section}
$h\in L(J)$ is $\dv(h)+J$. At $P$ its multiplicity is $\ord_P(h)+J_P$,
so vanishing means $h[J,P]=0$, even if $P\in\supp J$.
If $J'=J+\dv(r)$, multiplication by $r$ identifies $L(J')$ with $L(J)$, and
\[
 (rh)[J,P]=(t_P^{-\ord_P(r)}r)(P)\,h[J',P]\qquad(h\in L(J')).
\]
The factor is nonzero. Thus linear equivalence over $\F$ induces a common
$\F$-projective change of coordinates on the embedded points, including
points in the supports. We extend scalars to $\Fb$ when working with
geometric points.

\subsection{Secants of a Plane Cubic}

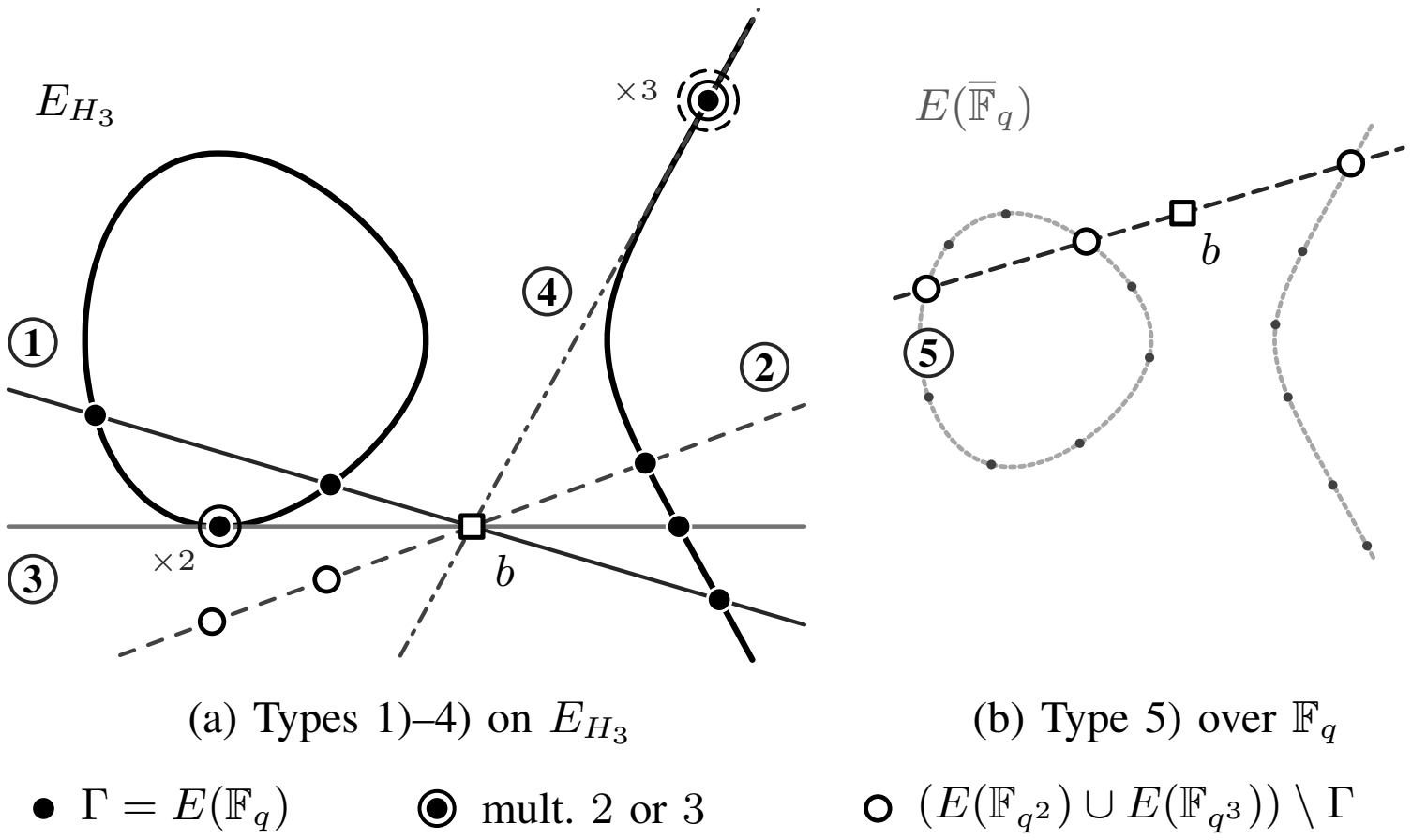
\begin{figure}[t]
\centering
\ifdefined\TwoColumn
 \begin{tikzpicture}[x=0.80cm,y=0.56cm,line cap=round,line join=round,font=\scriptsize]
\else
 \begin{tikzpicture}[x=1.08cm,y=0.76cm,line cap=round,line join=round,font=\footnotesize]
\fi
 \tikzset{
  rpts/.style={circle,fill=black,draw=white,line width=0.55pt,inner sep=1.7pt},
  hpts/.style={circle,fill=white,draw=black,line width=0.9pt,inner sep=1.7pt},
  bpt/.style={rectangle,fill=white,draw=black,line width=0.95pt,minimum size=4.4pt,inner sep=0pt},
  tag/.style={circle,fill=white,draw=black!85,line width=0.7pt,inner sep=0.9pt,font=\scriptsize\bfseries,text=black}
 }

 \begin{scope}
  \clip (-2.46,-3.10) rectangle (2.92,3.10);
  \draw[black,line width=1.2pt] plot[smooth cycle,tension=0.75] coordinates {
   (-1.879,0.000) (-1.858,0.400) (-1.795,0.777) (-1.692,1.111) (-1.553,1.383)
   (-1.385,1.581) (-1.192,1.698) (-0.983,1.732) (-0.766,1.688) (-0.549,1.575)
   (-0.340,1.407) (-0.148,1.200) (0.021,0.968) (0.160,0.725) (0.263,0.480)
   (0.326,0.239) (0.347,0.000) (0.326,-0.239) (0.263,-0.480) (0.160,-0.725)
   (0.021,-0.968) (-0.148,-1.200) (-0.340,-1.407) (-0.549,-1.575) (-0.766,-1.688)
   (-0.983,-1.732) (-1.192,-1.698) (-1.385,-1.581) (-1.553,-1.383) (-1.692,-1.111)
   (-1.795,-0.777) (-1.858,-0.400)
  };
  \draw[black,line width=1.2pt] plot[smooth,tension=0.7] coordinates {
   (2.480,-2.969) (2.343,-2.613) (2.215,-2.285) (2.097,-1.982) (1.989,-1.703)
   (1.891,-1.446) (1.804,-1.209) (1.728,-0.988) (1.663,-0.782) (1.610,-0.587)
   (1.570,-0.399) (1.543,-0.210) (1.532,0.000) (1.543,0.210) (1.570,0.399)
   (1.610,0.587) (1.663,0.782) (1.728,0.988) (1.804,1.209) (1.891,1.446)
   (1.989,1.703) (2.097,1.982) (2.215,2.285) (2.343,2.613) (2.480,2.969)
  };

  \draw[black!85,line width=0.8pt] (-2.38,-0.460) -- (2.82,-2.644);
  \draw[black!75,line width=0.8pt,dashed] (-1.65,-2.927) -- (2.82,-0.603);
  \draw[black!55,line width=0.85pt] (-2.38,-1.732) -- (2.82,-1.732);
  \draw[black!75,line width=0.8pt,dash dot] (0.18,-2.932) -- (2.52,3.067);

  \node[rpts] at (-1.812,-0.699) {};
  \node[rpts] at (-0.276,-1.344) {};
  \node[rpts] at (2.264,-2.411) {};

  \node[rpts] at (1.781,-1.143) {};
  \node[hpts] at (-1.05,-2.615) {};
  \node[hpts] at (-0.30,-2.225) {};

  \draw[black,line width=0.8pt] (-1.000,-1.732) circle[radius=4.0pt];
  \node[rpts] at (-1.000,-1.732) {};
  \node[rpts] at (2.000,-1.732) {};

  \draw[black,line width=0.75pt] (2.191,2.223) circle[radius=3.8pt];
  \draw[black,line width=0.7pt,densely dashed] (2.191,2.223) circle[radius=6.0pt];
  \node[rpts] at (2.191,2.223) {};

  \node[bpt] at (0.648,-1.732) {};
  \node[below right,inner sep=2.2pt] at (0.72,-1.88) {$b$};

  \node[anchor=west] at (-2.34,2.18) {$E_{H_3}$};
  \node[tag] at (-2.22,-0.02) {1};
  \node[tag] at (2.56,-0.25) {2};
  \node[tag] at (-2.22,-2.22) {3};
  \node[tag] at (1.14,0.45) {4};
  \node[black!85,anchor=north east,inner sep=1.5pt] at (-1.10,-1.88) {\tiny $\times 2$};
  \node[black!85,anchor=east,inner sep=2pt] at (1.94,2.30) {\tiny $\times 3$};
 \end{scope}
 \node[anchor=north] at (0.25,-3.18) {(a) Types~1)--4) on $E_{H_3}$};

 \begin{scope}[shift={(4.85,0)}]
  \clip (-1.52,-3.10) rectangle (2.05,3.10);
  \begin{scope}[scale=0.68]
   \draw[black!35,line width=0.9pt,densely dotted] plot[smooth cycle,tension=0.75] coordinates {
    (-1.879,0.000) (-1.858,0.400) (-1.795,0.777) (-1.692,1.111) (-1.553,1.383)
    (-1.385,1.581) (-1.192,1.698) (-0.983,1.732) (-0.766,1.688) (-0.549,1.575)
    (-0.340,1.407) (-0.148,1.200) (0.021,0.968) (0.160,0.725) (0.263,0.480)
    (0.326,0.239) (0.347,0.000) (0.326,-0.239) (0.263,-0.480) (0.160,-0.725)
    (0.021,-0.968) (-0.148,-1.200) (-0.340,-1.407) (-0.549,-1.575) (-0.766,-1.688)
    (-0.983,-1.732) (-1.192,-1.698) (-1.385,-1.581) (-1.553,-1.383) (-1.692,-1.111)
    (-1.795,-0.777) (-1.858,-0.400)
   };
   \draw[black!35,line width=0.9pt,densely dotted] plot[smooth,tension=0.7] coordinates {
    (2.480,-2.969) (2.343,-2.613) (2.215,-2.285) (2.097,-1.982) (1.989,-1.703)
    (1.891,-1.446) (1.804,-1.209) (1.728,-0.988) (1.663,-0.782) (1.610,-0.587)
    (1.570,-0.399) (1.543,-0.210) (1.532,0.000) (1.543,0.210) (1.570,0.399)
    (1.610,0.587) (1.663,0.782) (1.728,0.988) (1.804,1.209) (1.891,1.446)
    (1.989,1.703) (2.097,1.982) (2.215,2.285) (2.343,2.613) (2.480,2.969)
   };
   \foreach \px/\py in {-1.60/1.30, -1.05/1.72, 0.16/0.73, 0.33/-0.24,
                        -1.79/-0.78, -1.19/-1.70, -0.34/-1.41,
                        1.54/0.21, 1.80/1.21, 1.66/-0.78, 2.09/-1.98, 2.42/-2.81}{
    \fill[black!75] (\px,\py) circle[radius=1.4pt];
   }
  \end{scope}

  \draw[black!85,line width=0.85pt,densely dashed] (-1.44,0.388) -- (1.88,1.782);
  \node[bpt] at (0.441,1.178) {};
  \node[below right,inner sep=2.2pt] at (0.48,1.10) {$b$};

  \node[hpts] at (-1.232,0.475) {};
  \node[hpts] at (-0.188,0.914) {};
  \node[hpts] at (1.540,1.639) {};

  \node[anchor=west,text=black!65] at (-1.44,2.18) {$E(\Fb)$};
  \node[tag] at (-1.22,-0.12) {5};
 \end{scope}
 \node[anchor=north] at (5.12,-3.18) {(b) Type~5) over $\F$};

 \begin{scope}[shift={(0,-4.35)}]
  \node[rpts] at (-2.15,0) {};
  \node[anchor=west,inner sep=2pt] at (-1.98,0) {$\Gamma = E(\F)$};

  \draw[black,line width=0.75pt] (0.42,0) circle[radius=3.5pt];
  \node[rpts] at (0.42,0) {};
  \node[anchor=west,inner sep=2pt] at (0.64,0) {mult.\ $2$ or $3$};

  \node[hpts] at (3.30,0) {};
\node[anchor=west,inner sep=2pt] at (3.48,0) {$(E(\mathbb{F}_{q^2})\cup E(\mathbb{F}_{q^3}))\setminus\Gamma$};
 \end{scope}
\end{tikzpicture}
\caption{Schematic illustration of the five intersection types~1)--5) of $\F$-rational lines through
$b \notin E_{H_3}$ with a smooth plane cubic $E_{H_3}$:
1)~$3$-secant ($t$), 2)~unramified $1$-secant ($u$), 3)~simple tangent ($b_1$,
multiplicity~$2$ at $T$ and $1$ at $U$), 4)~inflection tangent ($c_1$,
multiplicity~$3$ at $T$), and 5)~$0$-secant (a cubic fiber irreducible over $\F$).}
\label{fig:cubic_fibers}
\end{figure}

Let $H_3$ be an $\F$-rational divisor of degree $3$ on $E$, with embedded
smooth plane cubic $E_{H_3} \subset \PG(2, q)$, and let
$b \in \PG(2, q) \setminus E_{H_3}$. Projecting $E_{H_3}$ from $b$ onto a line
defines a degree-$3$ morphism $x : E \to \PP^1$ over $\F$, whose $\F$-rational
fibers are the intersections of $E_{H_3}$ with the $q + 1$ rational lines
through $b$. Each such line meets $E_{H_3}$ in an effective $\F$-rational
divisor of degree $3$, leading to five possible types (illustrated in
Fig.~\ref{fig:cubic_fibers}):
\begin{enumerate}[label=\arabic*),leftmargin=*,itemsep=1pt,topsep=2pt]
\item $t$ \emph{$3$-secants} (\emph{split rational fibers}): three distinct
points of $\Gamma$;
\item $u$ \emph{unramified $1$-secants}: one point of $\Gamma$ and two
Frobenius-conjugate points in $E(\mathbb{F}_{q^2}) \setminus \Gamma$;
\item $b_1$ \emph{simple tangents} (\emph{rational double branch fibers}, which
are $2$-secants): $2(T) + (U)$ with $T \ne U$ (Frobenius preserves
multiplicities, so $T, U \in \Gamma$);
\item $c_1$ \emph{inflection tangents} (\emph{rational triple fibers}): $3(T)$
(necessarily $T \in \Gamma$);
\item $0$-secants: three Frobenius-conjugate points in
$E(\mathbb{F}_{q^3}) \setminus \Gamma$.
\end{enumerate}
Thus the secants of $E_{H_3}$ through $b$ are precisely the $t$ $3$-secants and
the $b_1$ simple tangents. Every point of $\Gamma$ lies on a unique rational
line through $b$, so counting $\Gamma$ across all $q + 1$ lines we obtain
\begin{equation}\label{eq:N_fibers}
 N = 3t + u + 2b_1 + c_1.
\end{equation}
Bounding the secant counts $2t + b_1$ and $3t + b_1$ from below therefore reduces to
bounding the number $u$ of unramified $1$-secants (together with $c_1$) from above.

\begin{proposition}\label{prop:cubic_fibers}
Let $E_{H_3} \subset \PG(2, q)$ be a smooth plane cubic, let
$b \in \PG(2, q) \setminus E_{H_3}$, and let $t, u, b_1, c_1$ be the line counts
above for the projection $x : E \to \PP^1$ from $b$. Then $x$ is separable with
$b_1 + 2c_1 \le 6$ (in particular, $c_1 \le 3$). Moreover, suppose at least one
of the following holds:
\begin{enumerate}
\item $j(E) \ne 0$;
\item $q \equiv 1 \pmod{3}$;
\item $N \ne q + 1$;
\item no line over $\Fb$ through $b$ is an inflection tangent (i.e., $x$ has no
triple geometric fiber $3(T)$).
\end{enumerate}
Then
\begin{align}
 u + \frac{b_1}{2} &\le \frac{q + 1}{2} + \frac{\floor{4\sqrt{q}}}{2},\label{eq:u_bound}\\
 2t + b_1 &\ge \frac{2}{3}\Bigl(N - \frac{q + 1}{2} - 2\sqrt{q} - c_1\Bigr),\label{eq:2t_b1}\\
 3t + b_1 &\ge N - \frac{q + 1}{2} - \frac{\floor{4\sqrt{q}}}{2} - 3.\label{eq:3t_b1}
\end{align}
\end{proposition}
\begin{proof}
Choose homogeneous coordinates $[X_0 : X_1 : X_2]$ on $\PG(2, q)$ with
$b = [1 : 0 : 0]$, and put $x = X_1/X_2$, $z = X_0/X_2 \in \F(E)$, and
$K = \Fb$. Since $b \notin E_{H_3}$, the coefficient of $X_0^3$ in the defining
homogeneous cubic of $E_{H_3}$ is nonzero. Scaling this coefficient to $1$ and
dividing by $X_2^3$ yields a monic cubic polynomial
\[
 f(Y) = Y^3 + a_1(x)Y^2 + a_2(x)Y + a_3(x) \in \F[x][Y]
\]
with $f(z) = 0$ and $\deg a_i \le i$. Since $E_{H_3}$ is geometrically irreducible and
$x : E \to \PP^1$ has degree $3$, we have $K(E) = K(x, z)$ and $f$ is
irreducible over $K(x)$.

If $x$ were inseparable, then $K(E)/K(x)$ would be purely inseparable of degree
$3$ in characteristic $3$, so $z^3 \in K(x)$ and
$K(E) = K(x, z) \subseteq K(x^{1/3})$ since $K$ is perfect; both extensions of
$K(x)$ have degree $3$, so equality would imply $g(E) = 0$, a contradiction.
Hence $x$ is separable. By Riemann--Hurwitz~\cite[Theorem~3.4.13]{Stich},
$0 = 2g(E) - 2 = 3(2g(\PP^1) - 2) + \deg\Diff(x)$, so $\deg\Diff(x) = 6$, and
Dedekind's different theorem~\cite[Theorem~3.5.1]{Stich} implies
$b_1 + 2c_1 \le 6$ (hence $c_1 \le 3$).

Notice that~\eqref{eq:u_bound} immediately implies~\eqref{eq:2t_b1}
and~\eqref{eq:3t_b1}: combining~\eqref{eq:u_bound} with~\eqref{eq:N_fibers} and
$\frac{1}{2}b_1 + c_1 \le 3$, we obtain
\begin{align*}
 3t + \frac{3}{2}b_1
 &= N - \Bigl(u + \frac{b_1}{2}\Bigr) - c_1 \\
 &\ge N - \frac{q + 1}{2} - 2\sqrt{q} - c_1,\\
 3t + b_1
 &= N - \Bigl(u + \frac{b_1}{2}\Bigr) - \Bigl(\frac{b_1}{2} + c_1\Bigr) \\
 &\ge N - \frac{q + 1}{2} - \frac{\floor{4\sqrt{q}}}{2} - 3.
\end{align*}
It therefore suffices to prove~\eqref{eq:u_bound}. Let $L$ be the splitting
field of $f$ over $\F(x)$ inside a fixed algebraic closure of $\F(x)$ containing
$K$, with roots $z_1, z_2, z_3 \in L$. Then $KL$ is the splitting field of $f$
over $K(x)$. Since $f$ is irreducible and separable of degree $3$ over $K(x)$,
the geometric Galois group $\mathcal{G} = \operatorname{Gal}(KL/K(x))$ is a
transitive subgroup of $S_3$, so either $\mathcal{G} = S_3$ or
$\mathcal{G} = A_3$.

\step{Case $\mathcal{G} = S_3$}
Let $\mathbb{F}_{q^d} = K \cap L$ be the full constant field of $L$. Then
$[KL : K(x)] = [L : \mathbb{F}_{q^d}(x)] = [L : \F(x)]/d$~\cite[Section~3.6]{Stich}.
Since $6 = |\mathcal{G}| = [KL : K(x)]$ and $[L : \F(x)] \le |S_3| = 6$, we have
$d = 1$ and $[L : \F(x)] = 6$. Thus $\operatorname{Gal}(L/\F(x)) \cong S_3$, and
$\F$ is the full constant field of $L$ and of its unique quadratic subextension
$F_Z = L^{A_3}$ over $\F(x)$.

To bound the genus $g(F_Z)$, put
\[
 u_0 = z_1^2 z_2 + z_2^2 z_3 + z_3^2 z_1,\qquad
 u_1 = z_1 z_2^2 + z_2 z_3^2 + z_3 z_1^2.
\]
Every element of $A_3$ fixes $u_0$ and $u_1$, whereas every transposition swaps
them. By separability,
\[
 u_0 - u_1 = (z_1 - z_2)(z_2 - z_3)(z_1 - z_3) \ne 0
\]
(also in characteristic $2$), so $u_0 \notin \F(x)$ and $F_Z = \F(x, u_0)$.
Moreover, $u_0$ and $u_1$ are the roots of the \emph{quadratic resolvent}
\[
 Y^2 - h_1(x)\,Y + h_2(x) = 0,\qquad h_1 = u_0 + u_1,\quad h_2 = u_0 u_1.
\]
As symmetric homogeneous polynomials of degrees $3$ and $6$ in $z_1, z_2, z_3$,
$h_1$ and $h_2$ are polynomial expressions in the elementary symmetric functions
$-a_1(x), a_2(x), -a_3(x)$ (of degrees at most $1, 2, 3$ in $x$), whence
$h_1, h_2 \in \F[x]$ with $\deg h_1 \le 3$ and $\deg h_2 \le 6$. Let
$A = (x)_\infty$ be the pole divisor of $x$ in $F_Z$ ($\deg A = 2$). At any
place $\mathfrak{q}$ of $F_Z$, the relation $u_0^2 = h_1(x) u_0 - h_2(x)$ forces
$\ord_{\mathfrak{q}}(u_0) \ge 0$ whenever $\ord_{\mathfrak{q}}(x) \ge 0$, and
$\ord_{\mathfrak{q}}(u_0) \ge 3\ord_{\mathfrak{q}}(x)$ whenever
$\ord_{\mathfrak{q}}(x) < 0$. Hence $(u_0)_\infty \le 3A$, i.e.,
$u_0 \in L(3A)$. For every integer $m \ge 3$, the $2m - 1$ functions
\[
 1, x, \dots, x^m,\qquad u_0, x u_0, \dots, x^{m - 3} u_0
\]
in $L(mA)$ are linearly independent over $\F$ since $u_0 \notin \F(x)$.
Riemann--Roch~\cite{Stich} implies $2m + 1 - g(F_Z) \ge 2m - 1$ for all
sufficiently large $m$, so $g(F_Z) \le 2$. By the Hasse--Weil
bound~\cite[Theorem~5.2.3]{Stich}, the number $N(F_Z)$ of degree-$1$ places of
$F_Z$ satisfies $N(F_Z) \ge q + 1 - \floor{4\sqrt{q}}$.

We now bound $N(F_Z)$ from above fiber by fiber over the $q + 1$ degree-$1$ places
$P$ of $\F(x)$. Suppose $P$ corresponds to either an unramified $1$-secant or a
simple tangent. Then $P$ splits in $\F(E)$ into two distinct places
$\mathfrak{p}_1, \mathfrak{p}_2$ with
$e(\mathfrak{p}_1 \mid P) f(\mathfrak{p}_1 \mid P) = 1$ and
$e(\mathfrak{p}_2 \mid P) f(\mathfrak{p}_2 \mid P) = 2$ (specifically,
$(e, f) = (1, 2)$ for an unramified $1$-secant and $(2, 1)$ for a simple
tangent). Pick a
place $\mathfrak{Q}$ of $L$ lying over $\mathfrak{p}_2$, and let
$\mathcal{D} \le \operatorname{Gal}(L/\F(x)) \cong S_3$ be its decomposition
group over $P$. Since $\operatorname{Gal}(L/\F(x))$ acts transitively on the
$[S_3 : \mathcal{D}]$ places of $L$ over $P$, the fundamental identity yields
$|\mathcal{D}| = e(\mathfrak{Q} \mid P) f(\mathfrak{Q} \mid P)$ (valid in every
characteristic, including wild ramification in characteristic $2$;
see~\cite[Sections~3.7 and~3.8]{Stich}). By multiplicativity in
$\F(x) \subset \F(E) \subset L$, we have
$2 = e(\mathfrak{p}_2 \mid P) f(\mathfrak{p}_2 \mid P) \mid |\mathcal{D}|$;
meanwhile, since $P$ has two places above it in $\F(E)$, we have
$[S_3 : \mathcal{D}] \ge 2$, so $|\mathcal{D}| \le 3$. Thus $|\mathcal{D}| = 2$,
yielding two immediate consequences:
\begin{itemize}[leftmargin=*,itemsep=1pt,topsep=2pt]
\item $e(\mathfrak{Q} \mid P) f(\mathfrak{Q} \mid P) = 2 = e(\mathfrak{p}_2 \mid P) f(\mathfrak{p}_2 \mid P)$
forces $e(\mathfrak{Q} \mid \mathfrak{p}_2) = f(\mathfrak{Q} \mid \mathfrak{p}_2) = 1$,
so $e(\mathfrak{Q} \mid P) = e(\mathfrak{p}_2 \mid P)$ and
$f(\mathfrak{Q} \mid P) = f(\mathfrak{p}_2 \mid P)$.
\item Since $|\mathcal{D}| = 2$ in $S_3$, $\mathcal{D}$ is generated by a
transposition, so $\mathcal{D} \cap A_3 = \{1\}$. For the place
$\mathfrak{q} = \mathfrak{Q} \cap F_Z$ of $F_Z = L^{A_3}$, the decomposition
group of $\mathfrak{Q}$ over $\mathfrak{q}$ in $\operatorname{Gal}(L/F_Z) = A_3$
is $\mathcal{D} \cap A_3 = \{1\}$, forcing
$e(\mathfrak{Q} \mid \mathfrak{q}) = f(\mathfrak{Q} \mid \mathfrak{q}) = 1$.
\end{itemize}
Consequently $e(\mathfrak{q} \mid P) = e(\mathfrak{p}_2 \mid P)$ and
$f(\mathfrak{q} \mid P) = f(\mathfrak{p}_2 \mid P)$. Because
$e(\mathfrak{q} \mid P) f(\mathfrak{q} \mid P) = 2 = [F_Z : \F(x)]$,
$\mathfrak{q}$ is the unique place of $F_Z$ over $P$:
\begin{itemize}[leftmargin=*,itemsep=1pt,topsep=2pt]
\item each of the $u$ unramified $1$-secants has $f(\mathfrak{q} \mid P) = 2$,
contributing $0$ degree-$1$ places to $N(F_Z)$;
\item each of the $b_1$ simple tangents has $e(\mathfrak{q} \mid P) = 2$ and
$f(\mathfrak{q} \mid P) = 1$, contributing $1$ degree-$1$ place to $N(F_Z)$;
\item every other degree-$1$ place of $\F(x)$ contributes at most
$[F_Z : \F(x)] = 2$ degree-$1$ places to $N(F_Z)$.
\end{itemize}
Therefore
\begin{multline*}
 q + 1 - \floor{4\sqrt{q}} \le N(F_Z) \\
 \le b_1 + 2(q + 1 - u - b_1) = 2(q + 1) - 2u - b_1,
\end{multline*}
proving~\eqref{eq:u_bound}.

\step{Case $\mathcal{G} = A_3$}
Since $[K(E) : K(x)] = 3 = |\mathcal{G}|$, we have $KL = K(E)$, so $K(E)/K(x)$
is cyclic Galois of degree $3$. A generator of $\operatorname{Gal}(K(E)/K(x))$
defines an order-$3$ automorphism $\alpha \in \Aut_K(E)$ with $x \circ \alpha = x$
and $K(x) = K(E)^{\langle\alpha\rangle}$. Because $K(E)/K(x)$ is Galois of prime
degree $3$, every ramified point $T$ of $x$ is totally ramified ($e = 3$, so the
geometric fiber is $3(T)$) and fixed by $\alpha$. Since
$\deg\Diff(x) = 6 > 0$, there exists at least one such point $P_0 \in E(K)$.
This rules out condition~4), and conjugating by translation defines an order-$3$
automorphism $\psi(P) = \alpha(P + P_0) - P_0$ of $E$ fixing $O$, forcing
$j(E) = 0$~\cite[Theorem~III.10.1]{Silverman} and ruling out condition~1).

Hence condition~2) or~3) holds. Let $\Phi \in \operatorname{Gal}(K/\F)$ be the
$q$-power Frobenius. Since $x$ is defined over $\F$, the conjugate $\alpha^\Phi$
(obtained by applying $\Phi$ to the coefficients of $\alpha$) also has order $3$
and satisfies $x \circ \alpha^\Phi = x$, so $\alpha^\Phi \in \{\alpha, \alpha^2\}$.
Suppose $\alpha^\Phi = \alpha^2$:
\begin{itemize}[leftmargin=*,itemsep=1pt,topsep=2pt]
\item On every unramified $\F$-rational fiber $\{P_1, P_2, P_3\}$ of $x$, $\Phi$
permutes the three points and conjugates the $3$-cycle $\alpha$ to
$\alpha^2 = \alpha^{-1}$, so $\Phi$ acts as a transposition and fixes exactly
one point. On every $\F$-rational branch fiber $3(T)$, $\Phi$ fixes the unique
point $T$. Counting across all $q + 1$ rational lines through $b$ forces
$N=q+1$, ruling out condition~3).
\item If $q \equiv 1 \pmod{3}$, let $\omega$ be a nonzero invariant differential
on $E$ defined over $\F$ and write $\alpha^*\omega = \lambda\omega$ with
$\lambda^3 = 1$. For the local uniformizer $t_{P_0}$ at $P_0$, since $\omega$ has no
zeros, $\alpha^* t_{P_0} = \lambda t_{P_0} + O(t_{P_0}^2)$. If $\lambda = 1$, then
$(t_{P_0} + \alpha^* t_{P_0} + (\alpha^2)^* t_{P_0})/3$ (well-defined as $3 \in \F^\times$) would be
a $\langle\alpha\rangle$-invariant uniformizer at $P_0$, contradicting that
every nonzero function in $K(x)$ has order divisible by $3$ at $P_0$. Thus
$\lambda \ne 1$. Since $q \equiv 1 \pmod{3}$, we have
$\lambda^q = \lambda \ne \lambda^2$, whence
$(\alpha^\Phi)^*\omega = \lambda^q\omega \ne \lambda^2\omega = (\alpha^2)^*\omega$,
contradicting $\alpha^\Phi = \alpha^2$.
\end{itemize}
Therefore $\alpha^\Phi=\alpha$, so $\alpha$ is defined over $\F$.
Since $\alpha^3=1$, its orbits on $\Gamma$ have size $1$ or $3$.
Every ramified point of $x$ is a triple
branch point (so $b_1 = 0$), and every non-fixed point $P \in \Gamma$ of
$\alpha$ lies in the rational $3$-secant $\{P, \alpha(P), \alpha^2(P)\}$ (so
$u = 0$). Hence $u + b_1/2 = 0$, and~\eqref{eq:u_bound} holds trivially.
\end{proof}

\subsection{Characteristic-Three Saturating Sets and Proof of Theorem~\ref{thm:superlong}}

\begin{definition}\label{def:saturating}
For integers $0 \le \ell < m$, a point set $\mathcal{K} \subseteq \PG(m, q)$ is
an \emph{$\ell$-saturating set}~\cite{BGP} if every point of $\PG(m, q)$ lies in
the projective span of at most $\ell + 1$ points of $\mathcal{K}$ and $\ell$ is
minimal with this property. Equivalently, if $M_{\mathcal K}$ is the
matrix with one representative column for each point of $\mathcal K$,
then $\operatorname{rank} M_{\mathcal K}=m+1$ and
$\rho(\ker M_{\mathcal K})=\ell+1$.
\end{definition}

To settle the remaining characteristic-three range in Theorem~\ref{thm:superlong},
we construct a small $(b_0 - 2)$-saturating set on a plane cubic ($b_0 = 3$,
$q \ge 243$) or an elliptic normal quartic ($b_0 = 4$, $q = 81$).

\begin{lemma}\label{lem:char3_sat}
Let $q = 3^m \ge 81$, let $E/\F$ be an elliptic curve with $N \ge q + 4$, and
let $D \subsetneq \Gamma$ have size $n \ge q + 3$. Set
$B = \floor{(q + 8)/3} = q/3 + 2$. Then there exist $b_0 \in \{3, 4\}$, an
$\F$-rational divisor $H_0$ of degree $b_0$ on $E$, and a subset
$S_0 \subseteq D$ of size $s$ satisfying
\begin{equation}\label{eq:smallS}
 s \le B + n - q - 1,\qquad 2(n - s) - N \ge 7,
\end{equation}
such that $\phi_{H_0}(S_0)$ is a $(b_0 - 2)$-saturating set in
$\PG(b_0 - 1, q)$.
\end{lemma}
\begin{proof}
We take $b_0 = 3$ (an arbitrary plane cubic $E_{H_0}$) for $q \ge 243$, and
$b_0 = 4$ (an elliptic normal quartic) for $q = 81$.

\step{Case $q \ge 243$}
Fix $D_0 \subseteq D$ of size $q + 3$ on $E_{H_0} \subset \PG(2, q)$, and set
$\mu = (q - 1)/2$ and $L_0 = \mu - 4\sqrt{q} > 0$. For each
$P \in \PG(2, q)$, let $e_P$ count unordered pairs of distinct points of
$D_0 \setminus \{P\}$ collinear with $P$.
\begin{itemize}[leftmargin=*,itemsep=1pt,topsep=2pt]
\item If $P \in E_{H_0}$, Lemma~\ref{lem:pairs} applied to
$D_0 \setminus \{P\}$ with sum $\sg(H_0) - P$ and $|\Gamma[2]| \le 4$ shows that
$e_P \ge q - N/2 \ge \mu - \sqrt{q} > L_0 + 2$ by Hasse's bound.
\item If $P \notin E_{H_0}$, Proposition~\ref{prop:cubic_fibers} (condition~3,
as $N \ge q + 4$) and~\eqref{eq:3t_b1} provide at least
$N - \frac{q + 1}{2} - 2\sqrt{q} - 3$ collinear pairs in $\Gamma$. Deleting each
of the $N - (q + 3)$ points of $\Gamma \setminus D_0$ destroys at most $2$ pairs,
so Hasse's bound $N \le q + 1 + 2\sqrt{q}$ yields
\begin{align*}
 e_P &\ge N - \frac{q + 1}{2} - 2\sqrt{q} - 3 - 2(N - q - 3) \\
     &= \frac{3q + 5}{2} - N - 2\sqrt{q} \ge \mu + 2 - 4\sqrt{q} = L_0 + 2.
\end{align*}
\end{itemize}
Thus every $P \in \PG(2, q)$ satisfies
\begin{equation}\label{eq:eP_bound}
 e_P \ge L_0 + 2 > 0.
\end{equation}

Form a random subset $S_1 \subseteq D_0$ by including each point of $D_0$
independently with probability $1/3$, so $\E|S_1| = (q + 3)/3$. Fix
$P \in \PG(2, q)$. The $q + 1$ lines through $P$ partition $D_0 \setminus \{P\}$
into disjoint blocks of size at most $3$; let $m_2$ and $m_3$ be the numbers of
blocks of size $2$ and $3$, respectively. Then $e_P = m_2 + 3m_3 > 0$
by~\eqref{eq:eP_bound}, and these blocks contain $2m_2 + 3m_3 \ge e_P$ points in
total. We enlarge $S_1$ at $P$ by choosing a subset $R_P \subseteq D_0 \setminus \{P\}$
of size $X_P \in \{0, 1, 2\}$ as follows:
\begin{itemize}[leftmargin=*,itemsep=1pt,topsep=2pt]
\item if some block contains at least $2$ points of $S_1$, put
$R_P = \varnothing$ ($X_P = 0$);
\item otherwise, if some block of size at least $2$ contains $1$ point of $S_1$,
let $R_P$ consist of $1$ further point from that block ($X_P = 1$);
\item otherwise (no point of $S_1$ lies in any block of size at least $2$), let
$R_P$ consist of $2$ points from any block of size at least $2$ ($X_P = 2$).
\end{itemize}
For independent sampling with probability $1/3$, a block of size $2$ or $3$
contains at most $1$ point of $S_1$ with probability $8/9$ or $20/27$,
respectively. Since the blocks are disjoint and $(8/9)^3 < 20/27$,
\begin{align*}
 \Pr[X_P \ge 1] &= (8/9)^{m_2}(20/27)^{m_3} \le (20/27)^{e_P/3},\\
 \Pr[X_P = 2] &= (2/3)^{2m_2 + 3m_3} \le (2/3)^{e_P}.
\end{align*}
Setting $S_0 = S_1 \cup \bigcup_{P \in \PG(2, q)} R_P$ and
$f(t) = (20/27)^{t/3} + (2/3)^t$, every point of $\PG(2, q)$ lies on a secant
of $\phi_{H_0}(S_0)$. Since $\E[X_P] = \Pr[X_P \ge 1] + \Pr[X_P = 2]$,
linearity of expectation gives
\begin{equation}\label{eq:exp_S0}
 \E|S_0| \le \frac{q + 3}{3} + \sum_{P \in \PG(2, q)} f(e_P).
\end{equation}

Put $v_0=q^2+q+1$. For $q=3^m\ge729$, by~\eqref{eq:eP_bound} and $(2/3)^3<20/27$, we have
$f(e_P) \le f(L_0) < 2(20/27)^{L_0/3}$ for every $P$, so
$\sum_P f(e_P) < 2v_0(20/27)^{L_0/3}$. At $q = 729$, $v_0 = 532\,171$ and
$L_0 = 256$, so $2v_0(20/27)^{256/3} < 10^{-5} < 3$. Moreover, replacing $q$
by $3q$ multiplies $v_0$ by less than $9$ while increasing $L_0$ by
$q - 4(\sqrt{3} - 1)\sqrt{q} > 600$, which shrinks $(20/27)^{L_0/3}$ by a factor
less than $(20/27)^{200} < 10^{-25} < 1/9$. Hence $\sum_P f(e_P) < 3$ for all
$q = 3^m \ge 729$.

At $q=243$, the uniform bound $v_0f(L_0)\approx168$ is too large.
We instead use the first two moments of an auxiliary incidence count. Let
$\mathcal{L}$ be the set of lines in $\PG(2, q)$ meeting $D_0$ in $0$ or $3$
points, put $M = |\mathcal{L}|$, and let $h_P$ count the lines of $\mathcal{L}$
through $P$. For $j \in \{0, 1, 2, 3\}$, we have
$\binom{j}{2} = j - 1 + \mathbf{1}_{\{0, 3\}}(j)$ and (when $j \ge 1$)
$\binom{j - 1}{2} = \mathbf{1}_{\{0, 3\}}(j)$. Summing over the $q + 1$ lines
through $P$ yields $e_P = h_P$ if $P \in D_0$ and $e_P = h_P + 2$ if
$P \notin D_0$; in either case,~\eqref{eq:eP_bound} implies
$L_0 \le h_P \le e_P$.

Summing the first identity over all $v_0$ lines, we obtain
$M = v_0 + \binom{q + 3}{2} - (q + 1)(q + 3) = (q^2 - q + 2)/2$. Since each line
has $q + 1$ points and any two distinct lines meet in one point,
$\sum_P h_P = (q + 1)M$ and $\sum_P h_P^2 = M^2 + qM$, whence
\begin{align*}
 \bar h &= \frac{(q + 1)M}{v_0} = \mu + \frac{q + 3}{2v_0},\\
 \frac{1}{v_0}\sum_P (h_P - \bar h)^2
 &= q\frac{M}{v_0}\Bigl(1 - \frac{M}{v_0}\Bigr) \le \frac{q}{4}.
\end{align*}
By Taylor's formula with integral remainder,
\begin{align*}
 f(t) &= f(\bar h) + f'(\bar h)(t - \bar h)\\
 &\quad + (t - \bar h)^2 \int_0^1 (1 - \theta) f''(\bar h + \theta(t - \bar h))\,\dd\theta.
\end{align*}
Since $f''$ is decreasing, the integral for $t \ge L_0$ is largest at $t = L_0$,
where it equals
\[
 \frac{f(L_0) - f(\bar h) - f'(\bar h)(L_0 - \bar h)}{(\bar h - L_0)^2}
 \le \frac{f(L_0)}{16q}
\]
as $f(\bar h) > 0$, $f'(\bar h) < 0$, and $\bar h - L_0 > 4\sqrt{q}$. Setting
$t = h_P$ and summing over $P$ cancels the linear terms; since $f(\bar h) < f(\mu)$,
\begin{align*}
 \sum_P f(e_P) \le \sum_P f(h_P)
 &\le v_0\Bigl(f(\mu) + \frac{f(L_0)}{64}\Bigr) \\
 &< 0.33 + 2.63 < 3
\end{align*}
at $q = 243$ ($v_0 = 59\,293$, $\mu = 121$, $L_0 > 58.64$).

Substituting these bounds into~\eqref{eq:exp_S0}, for every $q = 3^m \ge 243$ we have
$\E|S_0| < q/3 + 4$. Thus some outcome $S_0 \subseteq D_0 \subseteq D$ has
integer size $s \le q/3 + 3 = B + 1 < B + n - q - 1$ and satisfies
$2(n - s) - N \ge q/3 - 1 - 2\sqrt{q} \ge 48 > 7$, proving~\eqref{eq:smallS}.
Since $s < |\PG(2, q)|$, $\phi_{H_0}(S_0)$ is not $0$-saturating, so it is a
$1$-saturating set in $\PG(2, q)$.

\step{Case $q = 81$}
Here $b_0=4$. We work over $\mathbb F_{81}=\mathbb F_3[t]/(t^4+t+2)$.
Completing the square and translating $x$ produce the models
$y^2=x^3+ax^2+c$ with $ac\ne0$ or $y^2=x^3+bx+c$ with $b\ne0$.
Identifying models under $x=u^2x'+r$, $y=u^3y'$ with $u\ne0$
(with $r=0$ in the first family) leaves $166$ isomorphism classes,
of which $64$ have $N\ge85$. We embed each model by $\phi_{4(O)}$ as
$[1:x:y:x^2]$, with $O\mapsto[0:0:0:1]$.
For each of these $64$ models, the supplementary files
\texttt{sets\_q81.txt} and \texttt{verify\_q81.cpp} provide a $35$-point set
$U\subseteq\Gamma$ and an explicit verification of the following property.
For each $b\in\PG(3,81)$ there are six pairwise disjoint triples in $U$,
each spanning a plane through $b$. Deleting any five points leaves at
least one such triple for each $b$.

Averaging over all translates $U + P$ ($P \in \Gamma$), the mean number of
points outside $D$ is $35(N - n)/N \le 35 \cdot 16/100 = 5.6$ (as $n \ge 84$ and
$N\le100$), so some translate contains at least $30$ points of $D$.
Choose a $30$-subset $S_0\subseteq(U+P)\cap D$ and put $H_0=4(P)$.
Up to a projective change of coordinates, $\phi_{H_0}$ is the composition
of translation by $-P$ with $\phi_{4(O)}$. Since $S_0-P$ omits only five
points of $U$, each point of $\PG(3,81)$ lies in the span of a triple
of $\phi_{H_0}(S_0)$. The $\binom{30}{2}$ lines joining pairs in $\phi_{H_0}(S_0)$ cover at most
$\binom{30}{2} \cdot 82 = 35\,670 < |\PG(3, 81)|$ points, so $\phi_{H_0}(S_0)$ is a
$2$-saturating set. With $B = 29$, we have $s = 30 \le 31 \le B + n - q - 1$ and
$2(n - 30) - N \ge 108 - 100 = 8 \ge 7$, proving~\eqref{eq:smallS}.
\end{proof}

\begin{proof}[Proof of Theorem~\ref{thm:superlong}]
Let $n\ge q+3$ and $2\le k\le n-3$. By Hasse's bound and integrality,
$2n-N\ge\ceil{q+5-2\sqrt q}\ge7\ge|\Gamma[2]|+3$ for all $q\ge7$.
For $q\le5$, $q+4\le N\le q+1+2\sqrt q$ leaves only
$(q, N) \in \{(3, 7), (4, 8), (4, 9), (5, 9), (5, 10)\}$, all having
$|\Gamma[2]| \le 2$, $2n - N \ge 5 \ge |\Gamma[2]| + 3$, and $n \ge 6$. Thus
Lemma~\ref{lem:subsum} applies to $A = D$: taking $j = k$ and $z = \sg(G)$ shows that
$d_{\min}(C)=n-k$. Likewise, with $j=n-k$ and $z=\sg(D-G)$ we obtain
a subset $T\subseteq D$ of size $n-k$ and a section $h\in L(D-G)$
with $\dv(h)+D-G=T$. At $P\in D$, $\res_P(h\omega)$ is a nonzero
scalar times $h[D-G,P]$. Thus the dual word has weight $k$, and no
nonzero dual word can have more than $n-k$ zero coordinates. Hence
$d_{\min}(C^\perp)=k$.

It remains to rule out an $[n, k + 1, n - k]_q$ MDS supercode
$\Chat = C + \F u$. Shortening $\Chat$ and $\Chat^\perp$ to dimension $2$ produces
MDS codes of lengths $n - k + 1$ and $k + 3$, each at most $q + 1$, so
$3 \le k + 1 \le q - 1$ and $2 \le n - k - 1 \le q - 1$. Known results on the MDS
conjecture exclude $n \ge q + 3$ in characteristic two~\cite{CHMDS}, in
characteristic at least five~\cite{CHZ}, and for $q \le 27$ in characteristic
three~\cite[following Conj.~1.1]{BallQuadrics}. Thus $q=3^m\ge81$.
Write $B=\floor{(q+8)/3}=q/3+2$, $r=k+1$ and $a=n-q-2$.
Puncturing $\Chat$ at $a$ positions and, separately, shortening it at $a$
positions produce length-$(q+2)$ MDS codes of dimensions $r$ and $r-a$,
respectively, since $a<n-r$ and $r-a=q+2-(n-r)\ge3$.
By Fan's theorem~\cite[Theorem~1.1]{FanMDS}, both dimensions belong to
$[B+1,q+1-B]$. Hence $B+n-q-1\le k+1\le q+1-B$, so $n-k\ge B+3$.

Let $b_0 \in \{3, 4\}$, $H_0$, and $S_0 \subseteq D$ (size $s$) be given by
Lemma~\ref{lem:char3_sat}. Put $A = D \setminus S_0$ and
$j = k + b_0 - s$. By~\eqref{eq:smallS} and $k + 1 \ge B + n - q - 1$, we have
$j \ge b_0 - 1 \ge 2$, $|A| - j = n - k - b_0 \ge B - 1 \ge 2$, and
$2|A| - N \ge 7 \ge |\Gamma[2]| + 3$. By Lemma~\ref{lem:subsum}, $j$ points of
$A$ sum to $\sg(G) + \sg(H_0) - \sg(S_0)$; adjoining $S_0$ gives
$W \subseteq D$ of size $k + b_0$ with $W - G \sim H_0$. Fix a basis $h_1,\ldots,h_{n-k}$ of $L(D-G)$.
By Section~\ref{sec:prelim}, the matrix $M$ with entries
$M_{i,Q}=\res_Q(h_i\omega)$ for $Q\in D$ is a parity-check matrix of $C$
whose $Q$-th column represents $\phi_{D-G}(Q)$ in this basis.
For $u\in\F^n\setminus C$, let $P=[Mu^{\mathsf T}]\in\PG(n-k-1,q)$
be its projective syndrome. If
$P \in \langle D \setminus W \rangle$ then $d(u, C) \le n - k - b_0$; otherwise
projecting from $\langle D \setminus W \rangle$ yields the embedding
$\phi_{W-G}$ in $\PG(b_0-1,q)$. As $W-G\sim H_0$ over $\F$, the normalized
columns on $W$ are projectively equivalent to those of $\phi_{H_0}$.
Consequently Lemma~\ref{lem:char3_sat} places the projection in the span
of at most $b_0 - 1$ points of $S_0$, so~\eqref{eq:proj_lift} implies
$d(u, C) \le (n - k - b_0) + (b_0 - 1) = n - k - 1$. Thus $\rho(C) = n - k - 1$.
\end{proof}

\subsection{Codes of Redundancy Three}\label{subsec:redundancy-three}

Theorem~\ref{thm:superlong} includes $k=n-3$, whereas
Theorem~\ref{thm:cr_main} requires $k\le n-4$. The following result
explains this distinction. Recall that the \emph{$j$-invariant}
$j(E) \in \F$ vanishes if and only if $E$ admits an $\Fb$-automorphism of order
$3$ fixing $O$~\cite[Section~III.1, Theorem~III.10.1]{Silverman} (equivalently
$a_4 = 0$ in $y^2 = x^3 + a_4 x + a_6$ for $p \ge 5$, $a_1 = 0$ for $p = 2$,
and $a_1^2 + a_2 = 0$ for $p = 3$).

\begin{theorem}\label{thm:nm3}
Let $q$ be a prime power, let $E/\F$ be an elliptic curve with $N = |E(\F)|$
and $j$-invariant $j(E) \in \F$, let $D \subsetneq E(\F)$ have size $n$, and
let $G$ be an $\F$-rational divisor of degree $k = n - 3 > 0$ disjoint from $D$.
\begin{enumerate}
\item If $n > \frac{1}{3}N + \frac{1}{3}q + \frac{4}{3}\sqrt{q} + \frac{7}{3}$
(which holds whenever $n > \frac{2}{3}q + 2\sqrt{q} + 3$, and at full length
$n = N - 1$ for all $q \ge 81$) and either $j(E) \ne 0$, or
$q \equiv 1 \pmod{3}$, or $N \ne q + 1$, then
\[
 \rho(C_L(D, G)) = 2 = n - k - 1.
\]
\item Conversely, for every prime power $q \ge 5$ with
$q \not\equiv 1 \pmod{3}$, letting $O$ be the point at infinity on $E$ and
putting $k = n - 3$ and $G = k(O)$, the elliptic curve $E/\F$ in the
corresponding row below is smooth with $j(E) = 0$ and $N = q + 1$, and
$C = C_L(D, G)$ satisfies $\rho(C) = 3 = n - k$:
\begin{center}
\normalfont\footnotesize
\setlength{\tabcolsep}{3.2pt}
\renewcommand{\arraystretch}{1.35}
\arrayrulecolor{black!20}
\begin{tabular}{@{}llll@{}}
\textbf{Field $q$} & \textbf{Curve $E$} & \textbf{Evaluation set $D$} & \textbf{$n$} \\
\midrule[0.6pt]
Odd, $q \equiv 2\ (\mathrm{mod}\ 3)$ & $y^2 = x^3 + 1$ & $E(\F) \setminus \{O, (-1, 0)\}$ & $q - 1$ \\
\midrule[0.4pt]
Even, $q \equiv 2\ (\mathrm{mod}\ 3)$ & $y^2 + y = x^3$ & $E(\F) \setminus \{O\}$ & $q$ \\
\midrule[0.4pt]
Char.\ $3$ ($q = 3^m \ge 9$) & $y^2 = x^3 + ax$ & $E(\F) \setminus \{O, (0, 0)\}$ & $q - 1$ \\
\midrule[0.4pt]
\end{tabular}
\arrayrulecolor{black}
\end{center}
where in the last row $a \in \F^\times$ is any element such that $-a$ is a
nonsquare in $\F$.
\end{enumerate}
\end{theorem}

\begin{proof}[Proof of Theorem~\ref{thm:nm3}]
\step{Proof of Part~1)}
Assume $n > \frac{1}{3}N + \frac{1}{3}q + \frac{4}{3}\sqrt{q} + \frac{7}{3}$
(so $n \ge 6$ and $k = n - 3 \ge 3$) and suppose $\rho(C) = 3$. By residue
duality (Section~\ref{sec:prelim}), $\dim_{\F} C^\perp = 3$ and up to column
scalings a parity-check matrix $M$ of $C$ has columns $v_P \in \PG(2, q)$
($P \in D$) on the smooth plane cubic $E_{H_3}$, where $H_3 = D - G$
($\deg H_3 = 3$). Because $\operatorname{rank} M = 3$, $\rho(C) = 3$ means some
$b \in \PG(2, q)$ equals no column $v_P$ ($P \in D$) and lies on no secant
$\langle v_P, v_Q \rangle$ ($P, Q \in D$ distinct).

We show that $3n \le N + q + 4\sqrt{q} + 7$. If $b$ lies on the cubic, then
$b \in \Gamma \setminus D$. No two distinct points of $D$ sum to
$\sg(H_3) - b$, so Lemma~\ref{lem:pairs} implies $2n \le N + 4$. Hence
$3n \le 3N/2 + 6 \le N + q + 4\sqrt{q} + 7$ by Hasse's bound.

If $b$ lies off the cubic, each split rational fiber contains at least two
points of $\Gamma \setminus D$, and each rational double branch fiber
contains at least one. By Proposition~\ref{prop:cubic_fibers}
and~\eqref{eq:2t_b1}, since $c_1 \le 3$,
\[
 N - n \ge 2t + b_1
 \ge \frac{2}{3}\Bigl(N - \frac{q + 1}{2} - 2\sqrt{q} - 3\Bigr).
\]
This leads to the same bound on $3n$, contradicting the length hypothesis in
both cases. By Hasse's bound $N \le q + 1 + 2\sqrt{q}$, the length
hypothesis holds whenever $n > \frac{2}{3}q + 2\sqrt{q} + 3$; at full length
$n = N - 1$, it reads $N > \frac{1}{2}q + 2\sqrt{q} + 5$, which follows from
$N \ge q + 1 - 2\sqrt{q}$ for all $q \ge 81$.

\step{Proof of Part~2)}
Let $q \ge 5$ with $q \not\equiv 1 \pmod{3}$, so $n \ge q - 1 \ge 4$ and
$k = n - 3 \ge 1$ in all three rows:
\begin{itemize}[leftmargin=*,itemsep=2pt,topsep=2pt]
\item \emph{Odd or even $q \equiv 2 \pmod{3}$:} Since $\gcd(3, q - 1) = 1$
($p \ne 3$), both $y^2 = x^3 + 1$ (odd $q$) and $y^2 + y = x^3$ (even $q$) are
smooth with $j(E) = 0$~\cite[Section~III.1]{Silverman}, and $x \mapsto x^3$
permutes $\F$. Each $y \in \F$ determines a unique $x \in \F$ on $E$, so
$N = q + 1$. Removing $O$ (and the unique affine $2$-torsion point $(-1, 0)$
when $q$ is odd) leaves $D$ of size $q - 1$ (odd $q$) or $q$ (even $q$) paired
under negation without fixed points, so $\sg(D) = O$.
\item \emph{Characteristic $3$ ($q = 3^m \ge 9$):} Choose $a \in \F^\times$
with $-a$ nonsquare. Since $\partial_x(y^2 - x^3 - ax) = -a \ne 0$,
$E : y^2 = x^3 + ax$ is smooth with $j(E) = 0$. The $\mathbb{F}_3$-linear map
$x \mapsto x^3 + ax$ has trivial kernel on $\F$, hence permutes $\F$. Each
$y \in \F$ determines a unique $x \in \F$ on $E$, so $N = q + 1$, with $(0, 0)$ the
unique affine point with $y = 0$. Removing $O$ and $(0, 0)$ leaves $D$ of size
$q - 1$ paired under $(x, y) \mapsto (x, -y)$ without fixed points, so
$\sg(D) = O$.
\end{itemize}
In all three rows, $D - k(O)$ has degree $3$ and sum $O$, so
$D - k(O) \sim 3(O)$. Using the basis $\{1, x, y\}$ of $L(3(O))$, residue
duality shows that up to column scalings and basis change, a parity-check
matrix of $C$ has columns $[1 : x(P) : y(P)]^T$ ($P \in D$). Because distinct
points of $D$ have distinct $y$-coordinates, no single column and no linear
combination of two distinct columns equals $[0 : 1 : 0]^T$. Thus any word with
syndrome $[0 : 1 : 0]^T$ lies at distance $3 = n - k$ from $C$, whence
$\rho(C) = 3$.
\end{proof}

\section{Covering Radius in Low Dimension}\label{sec:low_cr}

We now prove Theorems~\ref{thm:cr_main} and~\ref{thm:threeq} without using
upper bounds on the length of MDS codes ($3 \le k \le n - 4$, arbitrary $E/\F$). In this
section we resolve the low-dimensional primal shortening ($3 \le k < k_*$),
working in the first row of Table~\ref{tab:shortening}:
$U_3 = \Sh_I C = C_L(Y, G_3)$ inside the $[v, 4, v - 3]_q$ MDS code
$U_4 = \Sh_I \Chat$, where $G_3 = G - I$, $g = \sg(G_3)$, and
\begin{gather*}
 v = |Y| = n - k + 3,\qquad M = \Gamma \setminus Y,\\
 m = |M| = N - v,\qquad t = q - v + 3.
\end{gather*}

\subsection{The Ball--Lavrauw Tangent Form and Factorization at Missing Points}\label{subsec:env}

Write hyperplanes of $U_4 = \Sh_I \Chat$ as nonzero pairs
$(f, z) \in L(G_3) \times \F$ up to scaling, evaluating to $f(P) + z u_P$ on
column $P \in Y$ (where $u$ denotes an additional generator row). In the pencil of
$q + 1$ planes through two distinct columns $\langle v_R, v_P \rangle$
($R, P \in Y$), a plane is a \emph{secant} if it contains a third column $v_Q$
($Q \in Y \setminus \{R, P\}$), and a \emph{tangent} otherwise. The plane
$\pi_{RP}(b)$ corresponds to $z = 0$, so $\pi_{RP}(Q) = \pi_{RP}(b)$ if and
only if $R + P + Q = g$. By~\eqref{eq:test1}, the $v - 2$ secants are distinct, leaving
$t=q-v+3$ tangents. If $v>(N+4)/2$, fix $T\in M$ and choose distinct
$R,P\in Y$ with $R+P=g-T$ by Lemma~\ref{lem:pairs}. Then a nonzero
$f\in L(G_3)$ satisfies
\[
 \dv(f)+G_3=(R)+(P)+(T).
\]
Only $R,P$ belong to $Y$, so $(f,0)$ is a tangent and $t\ge1$,
ruling out $v\ge q+3$. This uses $f[G_3,T]=0$ and does not require
$f$ to be regular at $T$.

Set $\epsilon = 1$ when $q$ is even and $\epsilon = 2$ when $q$ is odd.
Assuming $v \ge \epsilon t + 3$, the Ball--Lavrauw tangent-envelope
theorem~\cite[Theorem~7]{BL} (cf.~\cite{Fang}) produces a nonzero homogeneous
polynomial $\Phi(f, z)$ of degree $\epsilon t$ on $L(G_3) \times \F$ whose
restriction to every pencil through two columns of $Y$ equals a nonzero scalar
times the $\epsilon$-th power of the product of its $t$ tangent linear forms.
Indeed, $X\mapsto\det(v_R,v_P,X,\,\cdot\,)$ maps onto the two-dimensional
space underlying the pencil, with kernel $\operatorname{span}_{\F}\{v_R,v_P\}$ for vector representatives. Absorbing the fixed cofactor signs into the choice of
dual coordinates, Theorem~7 of~\cite{BL} gives this restriction as a
polynomial identity.
Put $A(f)=\Phi(f,0)$ and $\ell_T=\ev_{G_3,T}$ for $T\in E(\Fb)$.
These linear forms are pairwise nonproportional since $|G_3|$ embeds $E$.
Call $f\in L(G_3)\setminus\{0\}$ a \emph{split section} on $Y$ if
$\dv(f)+G_3$ consists of three distinct points of $Y$. Every such section
satisfies $A(f)\ne0$ by the pencil identity.

\begin{lemma}\label{lem:missing}
Assume $v > (N + 4)/2$ and $v \ge \epsilon t + 3$. Suppose that either:
\begin{enumerate}
\item $q$ is odd ($\epsilon = 2$) and $v - \frac{N + 4}{2} > 2t$; or
\item $q$ is even ($\epsilon = 1$) and either
$\theta = 2t + N + 2 - 2v = 2q + N + 4k - 4 - 4n < 0$, or $k \ge 5$ and
$m_0^2 / N > \theta$ where $m_0 = N - v - 2 > 0$.
\end{enumerate}
Then for a suitable choice of the $k - 3$ shortening positions $I \subseteq D$
(and for \emph{every} choice of $I$ in Case~1), or in Case~2) when
$\theta < 0$), the restricted tangent form factors as
\begin{equation}\label{eq:missing}
 A = \Bigl(\prod_{T \in M} \ell_T\Bigr)\Psi,\qquad
 d = \deg \Psi = \epsilon t - m \ge 0,
\end{equation}
where $\Psi$ is a nonzero homogeneous polynomial on $L(G_3)$ (if
$m > \epsilon t$, an immediate contradiction occurs).
\end{lemma}
\begin{proof}
First fix $P\in Y$. By Lemma~\ref{lem:pairs} on $Y\setminus\{P\}$, there exists
a distinct pair of sum $g-P$ since $v-1-(N+|\Gamma[2]|)/2>0$.
Indeed, in Case~1) the difference exceeds $2t-1$, and in Case~2)
we have $|\Gamma[2]|\le2$ and $v>(N+4)/2$. This produces a split section,
so $A\not\equiv0$.

For each $T\in M$, every unordered distinct pair $\{Q,R\}\subset Y$ with
$Q+R=g-T$ defines a point on $\ell_T=0$ representing a tangent $(f,0)$
with $\dv(f)+G_3=(Q)+(R)+(T)$. Distinct pairs yield distinct points.
At each of them $A$ vanishes and $\ell_{T'}(f)\ne0$ for every
$T'\in M\setminus\{T\}$, so the zero persists after dividing out any
of these other factors.

In Case~1) ($\epsilon = 2$), Lemma~\ref{lem:pairs} ensures at least
$v - (N + 4)/2 > 2t$ distinct zeros on $\ell_T = 0$ for every $T \in M$,
forcing $\ell_T \mid A$ for all $T \in M$ regardless of $I$.

In Case~2) ($\epsilon = 1$, $|\Gamma[2]| \le 2$), Lemma~\ref{lem:pairs} ensures
at least $\frac{1}{2}(2v - N - 2 + b_{g - T}(M))$ tangent zeros on $\ell_T = 0$.
After $i$ linear factors $\ell_T$ ($T \in M$) have been divided out, the next factor
$\ell_T$ is forced whenever
\begin{equation}\label{eq:peel}
\begin{aligned}
 b_{g - T}(M) &> \theta - 2i,\\
 \theta &= 2t + N + 2 - 2v = 2q + N + 4k - 4 - 4n.
\end{aligned}
\end{equation}
If $\theta < 0$, then~\eqref{eq:peel} holds for every $T \in M$ and all
$i \ge 0$ for any $I$. When $k \ge 5$, $\theta \ge 0$, and $m_0^2/N > \theta$,
shorten on any $k - 5$ positions first, leaving $Y_0 \subset D$ of size $v + 2$,
and set $M_0 = \Gamma \setminus Y_0$ ($|M_0| = m_0 = N - v - 2$). Since
$|Y_0| > (N + 2)/2$, Lemma~\ref{lem:pairs} allows realizing any target sum
$g \in \Gamma$ by shortening on two further distinct points of $Y_0$. Since
$\sum_{g \in \Gamma} \sum_{T \in M_0} b_{g - T}(M_0) = m_0^3$, choose $g$ with
$\sum_{T \in M_0} b_{g - T}(M_0) \ge m_0^3/N > m_0 \theta$. Realizing this $g$
forces $M_0 \subset M$. After dividing out $i < m_0$ factors from $M_0$,
the sum over the remaining $T \in M_0$ has decreased by at most $i m_0$,
since each summand is at most $m_0$. If $i \le \theta$, the remaining sum
is therefore greater than $m_0(\theta - i) \ge (m_0 - i)(\theta - i)$.
Thus some remaining $T$ satisfies
\[
 b_{g - T}(M) \ge b_{g - T}(M_0) > \theta - i \ge \theta - 2i,
\]
so $\ell_T$ can be divided out by~\eqref{eq:peel}. For $i > \theta$,
\eqref{eq:peel} holds for every remaining $T \in M$. Since
$\theta < m_0^2/N \le m_0$, this also covers the last two factors from
$M \setminus M_0$. If $m > \epsilon t$, step $i = \epsilon t$ forces a
nonzero constant to vanish, a contradiction.
\end{proof}

\subsection{First-Order Derivative Identity and Even Characteristic}\label{subsec:even}

\begin{lemma}\label{lem:first}
Let $f \in L(G_3)$ be a split section on $Y$ with distinct zeros
$S = \{P, Q, R\} \subset Y$. Then for every $h \in L(G_3)$,
\[
 \frac{\dd A(f)[h]}{A(f)} = -\epsilon \sum_{T \in Y \setminus S} \frac{h(T)}{f(T)}.
\]
\end{lemma}
\begin{proof}
For each $P_0 \in S$, Riemann--Roch provides $g_{P_0} \in L(G_3)$ interpolating
$-u$ on $S \setminus \{P_0\}$, with $g_{P_0}(P_0) \ne -u_{P_0}$, since otherwise $(f, 0)$
and $(g_{P_0}, 1)$ would both contain the three arc columns of $S$. In the
pencil $(f + z g_{P_0}, z)$ through $S \setminus \{P_0\}$, the secant $z = 0$
passes through $P_0$, and the other $v - 3$ secants have distinct slopes
$a_T = (u_T + g_{P_0}(T))/f(T) \in \F$ ($T \in Y \setminus S$). The
$t = q - (v - 3)$ unused slopes $a \in \F$ contribute the tangent factors
$(1 + az)^\epsilon$ of $\Phi(f + zg_{P_0}, z)$. Since $\sum_{a \in \F} a = 0$
(for $q > 2$), comparing $z$-coefficients gives
\[
 \frac{\partial_z \Phi(f, 0) + \dd A(f)[g_{P_0}]}{A(f)}
 = -\epsilon \sum_{T \in Y \setminus S} \frac{u_T + g_{P_0}(T)}{f(T)}.
\]
Subtracting for distinct $P_0, P_1 \in S$ cancels $\partial_z \Phi$ and $u$,
proving the identity for $h = g_{P_0} - g_{P_1}$. For $h = f$, Euler's
formula implies $\dd A(f)[f] = \epsilon t\, A(f)$ and
$\epsilon(t + v - 3) = \epsilon q = 0$ in $\F$. Fixing $P_1 \in S$, the two
differences $g_{P_0} - g_{P_1}$ ($P_0 \in S \setminus \{P_1\}$) are independent
modulo $f$ (evaluating at $S \setminus \{P_1\}$ yields a nonsingular diagonal
matrix), so together with $f$ they span $L(G_3)$.
\end{proof}

\begin{proposition}\label{prop:even}
Assume $q$ is even, $3 \le k \le n - 4$, and $v = n - k + 3 > (N + 4)/2$.
Put $d = q + 3 - N$. If $v < q + 3$, assume further that
$v > N/2 + 9 + 3d$ and that either $\theta < 0$ or $k \ge 5$ and
$m_0^2/N > \theta$, with $\theta, m_0$ as in Lemma~\ref{lem:missing}(2).
Then $C_L(D, G)$ admits no $(k + 1)$-dimensional MDS supercode.
\end{proposition}
\begin{proof}
Suppose $\Chat$ exists. If $v \ge q + 3$, then $t \le 0$ contradicts $t \ge 1$.
Otherwise $2v \ge q + 6$ follows from $2v > N + 4$ if $d < 0$ and from
$2v > N + 18 + 6d = q + 21 + 5d$ if $d \ge 0$. Thus $v \ge t + 3$, and
Lemma~\ref{lem:missing} implies $A = (\prod_{T \in M} \ell_T)\Psi$ for some
shortening $I$, with $\deg\Psi = d \ge 0$. Since $N > v > N/2 + 9 + 3d$,
we have $3d < N/2 - 9$, whence $v > 9 + 6d$ and $v > N/2 + d + 4$.

The \emph{Gauss (tangent) map} $\gamma : E \to \PP(L(G_3))$ of $E_{G_3}$ sends
each $P \in E(\Fb)$ to the tangent line at $P$, with image the \emph{dual
curve} $\Delta = 0$. Since no line is bitangent to a smooth cubic, $\gamma$ is
injective on geometric points and pulls back a line to degree $6$. In local
affine coordinates $y = y(x)$ on $E$, the tangent slope $y'$ and intercept
$y-xy'$ have derivatives $y''=0$ and $-xy''=0$ in characteristic two.
Thus $\gamma$ has inseparable degree greater than one. Injectivity on
geometric points implies separable degree one, so $\deg\gamma$ is a power
of two dividing $6$. Hence $\deg\gamma=2$ and the reduced image
$\Delta=0$ is an irreducible plane cubic.

Write $\Psi = \Delta^\mu H$ with $\Delta \nmid H$ ($\mu \ge 0$), and put
$S_H = \{Q_0 \in E(\Fb) : H(\gamma(Q_0)) = 0\}$, so $|S_H| \le 3\deg H \le 3d$
by B\'ezout's theorem. A \emph{flex} $P$ of $E_{G_3}$ satisfies $3P = g$ (at most
$9$ points). We choose a nonflex $P \in Y$ avoiding $S_H \cup (g - 2S_H)$
and put $s = g - P$. If $|\Gamma[2]| = 2$, we first exclude the $N/2$
points of $g - 2\Gamma$ to ensure $s \notin 2\Gamma$. Each $Q_0 \in S_H$
then excludes at most one further point of $Y$. Indeed, if $Q_0 \in \Gamma$,
then $g - 2Q_0$ is already excluded, and otherwise $Q_0 \notin Y$.
Thus at most $N/2 + 9 + 3d < v$ points are excluded. If $|\Gamma[2]| = 1$,
at most $9 + 6d < v$ points are excluded. Hence such a $P$ exists.

The pencil $L(G_3-(P))$ defines a degree-two map $x:E\to\PP^1$
with fibers $(Q)+(s-Q)$, separable by the nontrivial involution $Q\mapsto s-Q$.
Since $|x(\Gamma)|\le(N+2)/2$ and
$q + 1 = N + d - 2 > (N + 2)/2 + 4$ by $N > 18$, we can choose
$\infty \in \PP^1(\F)$ outside $x(\Gamma)$ and the at most $4$ branch values.
Take $h$ with $\dv h+G_3=(P)+x^{-1}(\infty)$ and put $f_X=h(X-x)$.
Thus $\dv f_c+G_3=(P)+x^{-1}(c)$ for every finite $c$.
By Lemma~\ref{lem:pairs}, at least
$v - 1 - (N + 2)/2 > d + 2$ values $c \in \F$ have fiber
$x^{-1}(c) = \{Q, R\} \subset Y \setminus \{P\}$ of two distinct points. At
every such $c$, for $T\in\Gamma\setminus\{P,Q,R\}$ we have
$\ell_T(h)/\ell_T(f_c)=1/(c-x(T))$ by normalized evaluation, including
when $T\in\supp G_3$. Lemma~\ref{lem:first} applied to $h$ and
\eqref{eq:missing} therefore yield, in characteristic two,
\begin{align*}
 \frac{(\Psi(f_X))'(c)}{\Psi(f_X)(c)}
 &= \sum_{T \in \Gamma \setminus \{P, Q, R\}} \frac{1}{c - x(T)}\\
 &= \frac{1}{c - x(P)}
  + \sum_{\substack{Q_0 \in \Gamma \\ 2Q_0 = s}} \frac{1}{c - x(Q_0)},
\end{align*}
since complementary pairs $\{T, s - T\}$ cancel modulo $2$, leaving $s - P$
(with $x(s - P) = x(P)$ and $s - P \ne P$) and the rational halves of $s$. Thus
the nonzero polynomial
$\Psi(f_X)\,(X - x(P)) \prod_{Q_0 \in \Gamma,\, 2Q_0 = s} (X - x(Q_0))$ has
derivative of degree at most $d + 2$ vanishing at more than $d + 2$ points, so
it is a nonzero square over $\Fb$.

On the pencil $f_X$, all intersections with $\Delta = 0$ occur at finite $X$
(so $\deg \Delta(f_X) = 3$) and lie precisely at $x(P)$ and $x(Q_0)$ for
geometric halves $2Q_0 = s$, with $x(P)$ distinct from the halves and
$H(f_X)\ne0$ at every intersection. Indeed, tangency at $P$ corresponds to
$X=x(P)$, and tangency elsewhere requires a double fiber. Our choice
of $P$ excludes $S_H$ at each tangency point. In characteristic two,
$E[2](\Fb)$ has at most one nonzero point, necessarily rational if present.
Thus the geometric and rational $2$-torsion groups have the same size.
\begin{itemize}[leftmargin=*,itemsep=1pt,topsep=2pt]
\item If $|\Gamma[2]| = 2$, then $s \notin 2\Gamma$ ensures both geometric
halves are nonrational and distinct, so $\Delta(f_X)$ has three simple roots.
The square condition forces the orders of $\Psi(f_X)$ at $x(P)$ and the two
halves to have parities odd, even, even, whereas all three equal $\mu$, a
contradiction.
\item If $|\Gamma[2]| = 1$, $E$ is supersingular, so $s$ has a unique geometric
half $Q_0$ (which is rational). The intersection multiplicities of
$\Delta(f_X)$ at $x(P)$ and $x(Q_0)$ sum to $3$, so their multiples by $\mu$
cannot both be odd, again a contradiction. \qedhere
\end{itemize}
\end{proof}

\subsection{Odd Characteristic: Auxiliary Functions and Differentiation Along a Fiber}\label{subsec:odd_aux}

Now assume $q$ is odd ($\epsilon = 2$), $v < q + 3$ and
$v - (N + 4)/2 > 2t$. Then $v \ge 2t + 3$, so Lemma~\ref{lem:missing}
applies to \emph{every} shortening $I$. We may therefore assume
$d = \deg\Psi = 2t - m = 2q - v - N + 6 \ge 0$.
Choose the group origin $O$ inside
$A_0 = \Gamma \setminus D$ (so $O \in M$ for every $I$), updating $g$
accordingly. Since $q$ is odd, $E$ admits a Weierstrass model $y^2 = F(x)$,
where $F(x) = x^3 + a_2 x^2 + a_4 x + a_6$ is a monic separable cubic, with
point at infinity $O$ and invariant differential $\omega = \dd x/(2y)$.

For each $T \in E(\Fb)$, define the rational function $\zeta_T \in \Fb(E)$ by
\[
 \zeta_T(X) = \frac{y(X) + y(T)}{x(X) - x(T)} \quad (T \ne O),\qquad
 \zeta_O = 0.
\]
Writing $\zeta_T(X) = (F(x(X)) - F(x(T)))/((x(X) - x(T))(y(X) - y(T)))$ shows
$\zeta_T$ is regular at $-T$ whenever $y(T) \ne 0$, with
$\zeta_T(-T) = -F'(x(T))/(2y(T))$; clearly $\zeta_T(X) = -\zeta_X(T)$ for
distinct finite $X, T$. For $P, Q \in E(\Fb)$, put $R = g - P - Q$ and let
$f_{P,Q}\in\PP(L(G_3)\otimes_{\F}\Fb)$ be the unique projective section
with $\dv(f_{P,Q})+G_3=(P)+(Q)+(R)$. This defines a morphism on
$E\times E$. Off the diagonal it is the secant line of the two images.
Near the diagonal, for a local lift $v$ of the embedding and a uniformizer
$z$, the coordinates of $v(P)\times v(Q)$ are divisible by $z(Q)-z(P)$.
The quotient restricts to $v\times(\dd v/\dd z)\ne0$ on the diagonal
because the embedding is immersive, giving the tangent line there.
For $h(P,Q)$ on $E\times E$, denote by
$\partial h$ its derivative along $P\mapsto(P,g-R-P)$ (holding $R$
fixed):
\[
 (\partial h)(P, Q)
 = \frac{\dd_P\bigl(h(P, g - R - P)\bigr)}{\omega_P}\Big|_{R = g - P - Q},
\]
and write $\partial \log h = (\partial h)/h$. Fix $T \in E(\Fb) \setminus \{O\}$.
For generic $U \in E$, the points $T + U, -T, -U$ are collinear on the
Weierstrass model. Comparing slopes shows that $\zeta_T(T + U) = -\zeta_{-T}(U)$.
In the local uniformizer $z = -x(U)/y(U)$ at $O$, we have $1/x(U) = O(z^2)$
and $\omega = (1 + O(z^2))\dd z$. Thus
\[
 \zeta_{\pm T}(U)
 = \frac{-1/z \,\pm\, y(T)/x(U)}{1 - x(T)/x(U)} = -1/z + O(z).
\]
It follows that $\zeta_T\omega$ has simple poles only at $O$ and $T$, of
residues $-1$ and $+1$, respectively. Translating $z$ to $T$ and using the
translation invariance of $\omega$, we obtain, even when $2T = O$,
\begin{equation}\label{eq:zeta_exp}
 \zeta_T \omega = \Bigl(\frac{1}{z} + O(z)\Bigr)\dd z.
\end{equation}

\begin{lemma}\label{lem:kernel}
For every $T \in E(\Fb)$, as rational functions on $E \times E$,
\[
 \partial \log \frac{\ell_T(f_{P, Q})}{\ell_O(f_{P, Q})}
 = \zeta_T(P) - \zeta_T(Q).
\]
\end{lemma}
\begin{proof}
For $T = O$ both sides vanish. Suppose $T \ne O$.
Fix a generic $R \in E(\Fb)$ and view both sides as functions of $P$ with
$Q=g-R-P$. The map $P\mapsto f_{P,Q}$ to the pencil $\ell_R=0$ is
the degree-two map of $|G_3-(R)|$. The fibers cut out by $\ell_T$ and
$\ell_O$ are $(T)+(g-R-T)$ and $(O)+(g-R)$, respectively, with four
distinct points for generic $R$. Thus
$\dd_P\log(\ell_T(f_{P,Q})/\ell_O(f_{P,Q}))$ has simple poles of
residue $+1$ at $T,g-R-T$ and $-1$ at $O,g-R$, and no other poles.
Since $\omega_Q=-\omega_P$,
$(\zeta_T(P) - \zeta_T(Q))\omega_P = \zeta_T(P)\omega_P + \zeta_T(Q)\omega_Q$
has the exact same poles and residues. Their difference is a holomorphic
differential $c\,\omega_P$ ($c \in \Fb$); swapping $P$ and $Q$ negates both
sides of the claimed identity, forcing $c = 0$ as $q$ is odd.
\end{proof}

\subsection{Agreement of the Functions \texorpdfstring{$W_P$}{W\_P} and Contradiction}\label{subsec:odd_W}

For $P \in Y$ and variable $Q \in E(\Fb)$ (with $R = g - P - Q$), define
\begin{align}
 a(P) &= -2\sum_{T \in Y \setminus \{P\}} \zeta_T(P)
          - \sum_{T \in M} \zeta_T(P),\notag\\
 J(P, Q) &= 2\bigl(2\zeta_Q(P) + \zeta_R(P) - \zeta_R(Q)\bigr),\notag\\
 W_P(Q) &= a(P)
          - \partial \log\!\left(\frac{\Psi(f_{P, Q})}{\ell_O(f_{P, Q})^d}\right)
          + J(P, Q),\label{eq:Wdef}
\end{align}
where $\partial$ is computed first on $E\times E$ and then evaluated at
$P\in Y$. Expressions with moving subscripts are interpreted as rational
functions by continuation from the open set where the formulas are defined.
In particular $\zeta_Q(P)=-\zeta_P(Q)$ as a function of $Q$, whereas
$\zeta_O=0$ refers to the fixed subscript $O$. Call $Q\in Y$
\emph{good for $P$} if $P,Q,R$ are pairwise
distinct and all three lie in $Y$.

\begin{lemma}\label{lem:WP}
Fix any $P \in Y$.
\begin{enumerate}
\item For every $Q \in Y$ that is good for $P$, $W_P$ is regular at $Q$ and
satisfies $W_P(Q) = a(Q)$.
\item Viewing $W_P$ as a rational function of $Q \in E(\Fb)$, there exists an
integer $0 \le m_O(P) \le 2d$ such that $(W_P)_\infty$ has order at most
$\max(m_O(P), 1)$ at $O$ and degree at most $2d + 7 - m_O(P)$ on
$E(\Fb) \setminus \{O\}$. In particular, $\deg(W_P)_\infty \le 2d + 8$, and for
any $P, P' \in Y$, $\deg(W_P - W_{P'})_\infty \le 4d + 15$.
\end{enumerate}
\end{lemma}
\begin{proof}
1) Let $Q \in Y$ be good for $P$, so $S = \{P, Q, R\} \subset Y$ avoids
$O\in M$. Near this pair take the local lift $\widetilde f=f_{P,Q}/\ell_O(f_{P,Q})$,
so $\ell_O(\widetilde f)=1$ and $\ell_O(\partial\widetilde f)=0$. Apply Lemma~\ref{lem:first}
with $h=\partial\widetilde f$ at the given pair. Using
$A/\ell_O^{2t}=\bigl(\prod_{T\in M}(\ell_T/\ell_O)\bigr)(\Psi/\ell_O^d)$
and Lemma~\ref{lem:kernel} yields
\begin{align*}
 \partial \log\!\left(\frac{\Psi(f_{P, Q})}{\ell_O(f_{P, Q})^d}\right)
 &= -2\sum_{T \in Y \setminus S}\bigl(\zeta_T(P) - \zeta_T(Q)\bigr)\\
 &\quad - \sum_{T \in M}\bigl(\zeta_T(P) - \zeta_T(Q)\bigr).
\end{align*}
Comparing with $a(P) - a(Q)$ directly from~\eqref{eq:Wdef} leaves precisely
$-2\zeta_Q(P) - 2\zeta_R(P) + 2\zeta_P(Q) + 2\zeta_R(Q) = -J(P, Q)$ (as
$\zeta_P(Q) = -\zeta_Q(P)$), whence $W_P(Q) = a(Q)$.

2) By Lemma~\ref{lem:pairs}, $Y \setminus \{P\}$ contains at least
$v - 1 - (N + 4)/2 > 2t - 1$ unordered pairs of distinct points of sum $g - P$.
Each produces a split section, so $\Psi(f_{P, \cdot}) \not\equiv 0$.
Let $D_P$ be the zero divisor of the pullback of $\Psi$ under
$Q \mapsto f_{P, Q}$. This map has degree $2$ onto $\ell_P = 0$, so $\deg D_P = 2d$.

At $Q_0 \in E(\Fb)$ pick $B \in E(\Fb)$ outside the line $f_{P, Q_0}$.
Since $(P', Q') \mapsto f_{P', Q'}$ is regular on $E \times E$, the function
$h = \Psi(f_{P', Q'})/\ell_B(f_{P', Q'})^d$ is regular near $(P, Q_0)$.
Thus $(\partial h/h)|_{P' = P}$ has pole order at most the coefficient of
$D_P$ at $Q_0$. Replacing $\ell_B^d$ by $\ell_O^d$ adds
$d(\zeta_B(P) - \zeta_B(Q))$ by Lemma~\ref{lem:kernel}, which is regular
at $Q_0$ unless $Q_0 = O$, where it has at most a simple pole.

The possible poles of $J(P, Q)$ are simple and lie in
\[
 \{O, P, g - 2P, g - P\} \cup \{Q : 2Q = g - P\}.
\]
For the first two terms in $J(P, Q)$ this follows from
$\zeta_Q(P) = -\zeta_P(Q)$ and $\zeta_R(P) = -\zeta_P(R)$. If $g \ne P$,
then $Q \ne -R$, so $\zeta_R(Q)$ can have poles only at $Q = O$, $R = O$
or $Q = R$. In the first two cases the numerator and denominator have pole
orders $3$ and $2$. At $Q = R$ the denominator has a simple zero since
$\dd(x(Q) - x(R)) = 2(y(Q) + y(R))\omega_Q$ and $y(Q) \ne 0$ there.
If $g = P$, then $\zeta_{-Q}(Q) = F'(x(Q))/(2y(Q))$, with at most simple
poles at $O$ and the three finite $2$-torsion points.

Taking $m_O(P)$ to be the coefficient of $D_P$ at $O$ establishes the asserted
bounds at and away from $O$. For $W_P - W_{P'}$ we may use $D_P + D_{P'}$
and the union of the two sets of possible simple poles above. Both sets
contain $O$, so $\deg(W_P - W_{P'})_\infty \le 4d + 2 \cdot 8 - 1 = 4d + 15$.
\end{proof}

For $s = g - P$, set $Z_s = (s - M) \setminus M$ ($|Z_s| = m - b_s(M)$). A
point $Q \in Y$ fails to be good for $P$ only if $Q \in Z_s$ or
$Q \in C_P = \{P,\, g - 2P\} \cup \{Q \in E(\Fb) : 2Q = g - P\}$
($|C_P| \le 6$). Choosing $I$ to maximize $b_s(M)$ for a single sum $s$ reduces $|Z_s|$ at a chosen point
$P_0 = g - s \in Y$.

\begin{proposition}\label{prop:commonW}
Assume $q$ is odd, $3 \le k \le n - 4$, $v = n - k + 3 < q + 3$, and
$v - (N + 4)/2 > 2t$. Put $p_1 = |A_0| = N - n$, $B_1 = p_1^2/N$, and
$d = 2q - v - N + 6 \ge 0$. Suppose that:
\begin{enumerate}
\item if $k \in \{3, 4\}$, then $v - 2m - 12 > 4d + 15$;
\item if $k \ge 5$, then, with $i = k - 5$,
\begin{equation}\label{eq:one_sum}
 v - m - \max(1,\, p_1 - B_1 - i) - 14 > 4d + 15.
\end{equation}
\end{enumerate}
Then there exists a shortening $I \subseteq D$ of size $k - 3$ for which all
$W_P$ ($P \in Y$) equal a single function $W \in \F(E)$.
\end{proposition}
\begin{proof}
If $k \in \{3, 4\}$, any $I \subseteq D$ of size $k - 3$ works: any $W_P, W_{P'}$
agree on at least $v - 2m - 12 > 4d + 15$ common good points, forcing
$W_P = W_{P'}$ by Lemma~\ref{lem:WP}(2).

Now assume $k \ge 5$ and put $i = k - 5 \ge 0$. Since
$\sum_{s \in \Gamma} b_s(A_0) = p_1^2$, pick $s \in \Gamma$ maximizing
$B = b_s(A_0) \ge B_1$, and set $Z = (s - A_0) \setminus A_0 \subseteq D$
($|Z| = p_1 - B$). List the points of $Z$ first. Since
$D \setminus Z = \Gamma \setminus (A_0 \cup (s - A_0))$ is stable under
$X \mapsto s - X$, list its fixed points next, followed by the remaining
pairs $\{X, s - X\}$, keeping the two members of each pair consecutive.
Let $I_1$ consist of the first $i$ points of this list and put
$A_1 = A_0 \cup I_1$. Each point of $Z$ added to $A_0$ completes one pair.
Once all of $Z$ has been included, at most one pair has exactly one member
in $A_1$. Thus
\[
 |(s - A_1) \setminus A_1| \le \max(1,\, |Z| - i) = \max(1,\, p_1 - B - i).
\]
Put $Y_1 = D \setminus I_1$ (size $v + 2$), pick any $P_0 \in Y_1$, and set
$g = P_0 + s$. Since $2|Y_1 \setminus \{P_0\}| - N = 2(v + 1) - N > 4 \ge |\Gamma[2]|$,
by Lemma~\ref{lem:pairs} there exists a distinct pair
$\{P', Q'\} \subseteq Y_1 \setminus \{P_0\}$ of sum
$\sg(G) - \sg(I_1) - g$. Set $I = I_1 \cup \{P', Q'\}$, so $P_0 = g - s \in Y$
and $M = A_1 \cup \{P', Q'\}$, so that
$|Z_s| \le \max(1,\, p_1 - B - i) + 2$. Hence for every $P \in Y$, $W_{P_0}$
and $W_P$ agree on at least
$v - |Z_s| - m - 12 \ge v - m - \max(1,\, p_1 - B_1 - i) - 14 > 4d + 15$ common
good points by~\eqref{eq:one_sum}, forcing $W_P = W_{P_0}$.
\end{proof}

\begin{proposition}\label{prop:odd}
Assume $q$ is odd and $3 \le k \le n - 4$ with $v = n - k + 3 > (N + 4)/2$.
Put $d = 2t - m$. If $v < q + 3$, assume further that $v - (N + 4)/2 > 2t$
and, when $d \ge 0$, that the corresponding condition (1) or (2) of
Proposition~\ref{prop:commonW} holds. Then $C_L(D, G)$ admits no
$(k + 1)$-dimensional MDS supercode.
\end{proposition}
\begin{proof}
Suppose $\Chat$ exists. If $v \ge q + 3$, then $t \le 0$ contradicts $t \ge 1$.
Otherwise $v - (N + 4)/2 > 2t$ implies $v \ge 2t + 3$. If $d < 0$, then
$m > 2t$, contradicting Lemma~\ref{lem:missing}. Thus $d \ge 0$ and
Proposition~\ref{prop:commonW} provides a common function $W \in \F(E)$,
regular on $Y$ with $W(Q) = a(Q)$ since every $Q \in Y$ is good for some
$P \in Y$ by Lemma~\ref{lem:pairs}. As $N = v + m$ and $2t = m + d$,
\[
 v - (N + 4)/2 > 2t \quad\Longleftrightarrow\quad v > 3m + 2d + 4.
\]
In particular, $v > 2d + 7$ and $d < N$ since $m \ge 1$.

We first bound the poles of $W$. Fix $T \in E(\Fb) \setminus \{O\}$ and write $\Psi = \ell_T^j H$ with
$\ell_T \nmid H$ ($j \ge 0$). Choose $P \in Y$ such that $P, T, g - P - T$ are
pairwise distinct and finite and $H(f_{P, T}) \ne 0$: this excludes at most
$3 + 4 + 2d < v$ points of $Y$ (since $P \mapsto f_{P, T}$ has degree $2$ onto
$\ell_T = 0$). For this $P$, $J(P, Q)$ is regular at $Q = T$, and
$\partial \log(\Psi/\ell_O^d) = j(\zeta_T(P) - \zeta_T(Q)) + \partial \log(H/\ell_O^{d - j})$
has regular second term at $T$. Hence $W = W_P$ has a pole at $T$ only if
$\ell_T \mid \Psi$ ($j \ge 1$), and any such pole is simple; thus $W$ has at
most $d$ poles outside $O$, all simple. Similarly, at $T = O$, writing
$\Psi = \ell_O^j H$ ($\ell_O \nmid H$), picking $P \in Y$ avoiding $P = g$,
$2P = g$, and $H(f_{P, O}) = 0$ (at most $2d + 5 < v$ exclusions), and choosing
$B \in E(\Fb)$ outside $f_{P, O}$ shows via
$\Psi/\ell_O^d = (\ell_O/\ell_B)^{j - d}(H/\ell_B^{d - j})$ and
Lemma~\ref{lem:kernel} that $W = W_P$ has at most a simple pole at $O$.

Now define the rational differential
$\kappa = (W + 2\sum_{T \in Y} \zeta_T + \sum_{T \in M} \zeta_T)\omega$. At
every $Q \in Y$, separating $2\zeta_Q \omega$ and using~\eqref{eq:zeta_exp}
with $W(Q) = a(Q)$ implies $\kappa = (2/z + O(z))\dd z$. Outside $Y$, all poles
of $\kappa$ are simple and number at most $m + d$. For any $Q_0 \in \Gamma$
with translation $\tau(X)=X+Q_0$, use the translates of the same
uniformizer at $O$. The expansions above show that $\tau^*\kappa-\kappa$
is regular and vanishes at every $Q\in Y\cap\tau^{-1}(Y)$. Its rational
poles lie in $M\cup\tau^{-1}(M)$ and it has at most $2d$ nonrational poles,
all poles being at most simple. Since
$|Y \cap \tau^{-1}(Y)| - (2m + 2d) \ge (2v - N) - (2m + 2d) = v - 3m - 2d > 0$,
we get $\tau^* \kappa = \kappa$ for all $Q_0 \in \Gamma$. Thus
$f = \kappa / \omega \in \F(E)$ is $\Gamma$-invariant with simple poles on
$\Gamma$ and no poles outside $\Gamma$ (a nonrational pole would generate a
$\Gamma$-orbit of $N$ poles outside $M$, contradicting $d < N$). Hence
$\deg f=N$. Each nonempty geometric fiber contains a full translation
orbit of size $N$, so every finite fiber consists of $N$ simple points,
even when the characteristic divides $N$. Hence $\dd f$ is nonzero
with $N$ double poles and no zeros, contradicting
$\deg(\dv(\dd f))=0$~\cite[Corollary~1.5.16]{Stich}.
\end{proof}

\section{Covering Radius in High Dimension}\label{sec:cover}

We now resolve the high-dimensional dual shortening ($k_* \le k \le n - 4$) for
Theorems~\ref{thm:cr_main} and~\ref{thm:threeq}. Working in the second row of
Table~\ref{tab:shortening}, $U_4 = \Sh_J C^\perp$ lies on the elliptic normal
quartic $E_{X - G} \subset \PG(3, q)$ and $U_3 = \Sh_J \Chat^\perp$ is MDS. By
\eqref{eq:test2} of Proposition~\ref{prop:pencil}, to obtain a contradiction it
suffices to find one subset $X \subseteq D$ of size $k + 4$ such that
\emph{every} center $b \in \PG(3, q)$ lies in a plane spanned by three distinct
columns of $X$ on $E_{X - G}$.

\subsection{Osculating Planes and the Auxiliary Graph}

Fix an arbitrary $\F$-rational divisor $H$ of degree $4$ on $E$, identifying
$\Gamma$ with its image on the elliptic normal quartic $E_H \subset \PG(3, q)$.
Four distinct points $R, P, Q, Q'$ are coplanar if and only if
$R + P + Q + Q' = \sg(H)$.
Say that $b \in \PG(3, q)$ is \emph{covered} by $S \subseteq \Gamma$ if
$b\in\langle R,P,Q\rangle$ for three distinct $R,P,Q\in S$. Projection
from $R\in\Gamma\setminus\{b\}$ extends on $E$ to the embedding
by $|H-(R)|$ after removing the fixed point $R$. It sends $b$ to
$c\in\PG(2,q)$ and planes through $\langle R,b\rangle$ to lines through $c$.

\begin{lemma}\label{lem:triple}
Let $H$ be an $\F$-rational divisor of degree $4$ on $E$ and let
$b \in \PG(3, q)$. For each $T \in E(\Fb)$, let $\pi_T$ denote the unique plane
cutting out the divisor $3(T) + (R_T) \sim H$ (where $R_T = \sg(H) - 3T$). In every
characteristic, at most $12$ geometric points $T \in E(\Fb)$ satisfy
$b \in \pi_T$.
\end{lemma}
\begin{proof}
Let $s_1, s_2, s_3 \in L(H)$ be a basis of the $3$-dimensional space cutting
out planes through $b$, and fix a separating variable $t \in \Fb(E)$ (so
$\deg(\dv(\dd t)) = 0$). Using the \emph{Hasse--Schmidt derivatives}
$D_u^{(i)} : \Fb(E) \to \Fb(E)$ ($f(u + h) = \sum_{i \ge 0} (D_u^{(i)} f)(u) h^i$,
satisfying the Leibniz rule and $D_u^{(1)} D_u^{(i)} = (i + 1) D_u^{(i + 1)}$
in every characteristic), define the Wronskian
$W_b = \det(D_t^{(i)} s_j)_{0 \le i \le 2,\, 1 \le j \le 3} \in \Fb(E)$. At
any $T \in E(\Fb)$ with local uniformizer $z$, writing $s_j = z^{-H_T} \tilde{s}_j$
with $\tilde{s}_j$ regular at $T$, the lower-triangular change-of-variable and
Leibniz relations imply
$\det(D_z^{(i)}\tilde s_j)=z^{3H_T}(\dd t/\dd z)^3 W_b$.
At $T$ the left-hand matrix records the first three coefficients of
the normalized sections. Its determinant vanishes precisely when a
nonzero section through $b$ belongs to $L(H-3(T))$, a space of dimension
one. This is equivalent to $b\in\pi_T$. Once
$W_b \not\equiv 0$, $\dv(W_b) + 3H + 3\dv(\dd t)$ is effective of degree $12$,
leaving at most $12$ points $T$ with $b \in \pi_T$.

To prove $W_b\not\equiv0$ in \emph{odd characteristic}, work over $\Fb$.
Since multiplication by $4$ on $E(\Fb)$ is surjective, choose $O'$ with
$[4]O'=\sg(H)$ in the original group law. Then $H\sim4(O')$ over $\Fb$.
For this argument take $O'$ as origin and apply the induced projective
change of coordinates to both $E_H$ and $b$. In a Weierstrass model
$y^2=F(x)$, a basis of $L(4(O'))$ is $\{1,x,y,x^2\}$.
The planes $\pi_T$ at $O'$ and the finite $2$-torsion points $(a,0)$
are cut out by $1$ and $(x-a)^2$. Together these span the space of
polynomials in $x$ of degree at most two.
At an unramified point of $x$, no nonzero quadratic in $x$ vanishes to
order $3$, so the section defining $\pi_T$ involves $y$. Thus no point
lies on every $\pi_T$.

In \emph{characteristic two}, write
$D_t^{(i)} = (D_t^{(i)} s_1, D_t^{(i)} s_2, D_t^{(i)} s_3)$. The first two
rows have rank $2$, since otherwise every tangent to $E$ would pass through $b$, whereas
two general tangents are skew as $2(P) + 2(Q) \not\sim H$. If
$W_b = \det(D_t^{(0)}, D_t^{(1)}, D_t^{(2)}) \equiv 0$, applying $D_t^{(1)}$
row by row ($D_t^{(1)} D_t^{(1)} = 0$, $D_t^{(1)} D_t^{(2)} = D_t^{(3)}$) shows that
$\det(D_t^{(0)}, D_t^{(1)}, D_t^{(3)}) = 0$, so
$(D_t^{(0)}, D_t^{(1)}, D_t^{(2)}, D_t^{(3)})^T$ has rank at most $2$;
specializing at a general $T$ produces a nonzero linear combination $s$
of $s_1,s_2,s_3$ with $\dv(s)+H\ge4(T)$. This forces $4(T)\sim H$,
impossible for general $T$ since $[4]$ is finite even in characteristic two.
\end{proof}

\begin{lemma}\label{lem:graph}
Let $D_0 \subseteq \Gamma$ have size $w > (N + 4)/2$, and let $S \subseteq D_0$
contain, for each $s \in \Gamma$ with $2s = \sg(H)$, a distinct pair of sum $s$.
Set
\[
 L_0 = w - \frac{1}{3}N - \frac{1}{3}q - \frac{4}{3}\sqrt{q} - \frac{10}{3}.
\]
For any center $b \in \PG(3, q)$ not covered by $S$, define
$F_b = \{P \in D_0 \setminus S : \text{adding } P \text{ to } S \text{ covers } b\}$
and $f=|F_b|$. Assume $L_0>0$ and $w-N/2-6\ge L_0$. In each of the
following cases there is a simple graph $\mathcal G_b$ on
$D_0\setminus(S\cup F_b)$ with the indicated bounds
such that for every edge $\{P,Q\}$, adding
$P$ to $S$ puts $Q$ in the updated $F_b$, and conversely.
\begin{enumerate}
\item If $|S|=12+j$ ($j\ge0$), the graph has at least $j(L_0-f)$
edges and maximum degree at most $2j$.
\item If $N\ne q+1$, $L_0'=L_0-2>0$ and $|S|=8+j$ ($j\ge0$), the graph
has at least $(8+j)(L_0'-f)$ edges and maximum degree at most $2(8+j)$.
\end{enumerate}
\end{lemma}
\begin{proof}
In either case $|S|\ge8$, so $b\notin S$ and $b$ lies on no chord
joining two points of $S$. If $b\notin E_H$, at most two chords
$\langle P,Q\rangle$ ($P,Q\in\Gamma$ distinct) pass through $b$.
No two such chords share an endpoint (no
three points of $E_H$ are collinear), and if three disjoint pairs
$\{P_i, Q_i\}$ had chords through $b$, pairwise coplanarity would force
$P_i + Q_i = s$ with $2s = \sg(H)$ for $i = 1, 2, 3$. Since $b$ is uncovered,
the reserved pair $\{A_s,B_s\}\subset S$ has a chord avoiding $b$.
It is disjoint from the first two pairs since pairs of a given sum
sharing an endpoint are identical. Its chord is coplanar with each of
the first two chords and hence meets each, at distinct points since
it avoids $b$. Thus it lies in the plane of the first two chords,
putting six points of $E_H$ in one plane, a contradiction.

In Part~1), select $j$ points $R \in S$ avoiding the at most $12$ exceptional
points $R_T$ of Lemma~\ref{lem:triple}; in Part~2) ($N \ne q + 1$), select all
$8 + j$ points of $S$ (note $R \ne b$ since $|S| \ge 8$ and $b$ is uncovered).
Projecting $E_H$ from a selected point $R$ maps $E$ to $E_{H - (R)}$ and $b$ to
$c \in \PG(2, q)$. Collect unordered pairs $\{P, Q\}$ in
$D_0 \setminus (F_b \cup \{R\})$ on lines through $c$, omitting pairs with
$b \in \langle P, Q \rangle$ (and pairs containing $c$ if $c \in E_{H - (R)}$).
Each retained pair satisfies $b \in \langle R, P, Q \rangle$, and each point
appears in at most two pairs for fixed $R$:
\begin{itemize}[leftmargin=*,itemsep=1pt,topsep=2pt]
\item If $c \in E_{H - (R)}$, Lemma~\ref{lem:pairs} on
$D_0 \setminus (F_b \cup \{R\})$ provides at least $w - f - N/2 - 3$ disjoint
pairs of sum $\sg(H)-R-c$. We omit at most one pair containing $c$.
If $b\in E_H$, every chord through $b$ has $b$ as an endpoint and
has already been excluded by this rule. Otherwise we discard at most
two more chords through $b$. This leaves at least
$w-f-N/2-6\ge L_0-f$ pairs, sufficient in either case.
\item If $c \notin E_{H - (R)}$, projection from $c$ defines $x : E \to \PP^1$.
In Part~1), $x$ has no triple geometric fibers because $R$ avoids every $R_T$, so
$c_1 = 0$ and condition~4) of Proposition~\ref{prop:cubic_fibers}
implies~\eqref{eq:2t_b1} with $c_1 = 0$. In Part~2), since $N \ne q + 1$,
condition~3) of Proposition~\ref{prop:cubic_fibers} yields~\eqref{eq:2t_b1} with
$c_1 \le 3$, reducing the right-hand side by at most $2$. A split fiber retaining $h$ points of
$D_0 \setminus (F_b \cup \{R\})$ (missing $e = 3 - h$ points) contributes
$\binom{h}{2} \ge 2 - e$ pairs, and a double branch fiber retaining $h$ points
(missing $e = 2 - h$) contributes $\binom{h}{2} \ge 1 - e$ pairs. Summing over
all fibers and subtracting the at most $N - w + f + 1$ excluded points and at
most $2$ chords through $b$ leaves at least $(2t + b_1) - (N - w + f + 1) - 2$
pairs, which is at least $L_0 - f$ in Part~1) and $L_0' - f$ in Part~2).
\end{itemize}
Both endpoints of every retained pair $\{P, Q\}$ lie outside $S$, since otherwise
$b \in \langle R, P, Q \rangle$ either covers $b$ or puts the other point in
$F_b$. Moreover, no pair is retained for two distinct $R, R' \in S$: otherwise the unique
plane $\langle b, P, Q \rangle$ would contain $R, R'$, putting $P \in F_b$.
Taking the union for the selected $R$ in the chosen case establishes the
required bounds. Since $P,Q\notin F_b$ but $R,P,Q$ cover $b$, adding
one endpoint puts the other in the updated $F_b$.
\end{proof}

\subsection{Weighted Covering of \texorpdfstring{$\PG(3, q)$}{PG(3, q)}}

Set $\delta = N - q = 1 - a_q$, so $1 - 2\sqrt{q} \le \delta \le 1 + 2\sqrt{q}$.
Table~\ref{tab:cutoffs} lists the explicit values of $k_*$ and subset
sizes $w$ for every case of Theorems~\ref{thm:cr_main} and~\ref{thm:threeq}.

\begin{table*}[t]
\centering
\caption{Covering parameters for Proposition~\ref{prop:cover}}
\label{tab:cutoffs}
\footnotesize
\setlength{\tabcolsep}{3pt}
\renewcommand{\arraystretch}{1.35}
\arrayrulecolor{black!20}
\begin{tabularx}{\linewidth}{@{}r>{\raggedright\arraybackslash}Xrllrrrl@{}}
\textbf{Row} & \textbf{Case} & \textbf{$q_0$} & \textbf{Size $w$} & \textbf{$k_*$} & \textbf{$B$} & \textbf{$a$} & \textbf{$b$} & \textbf{Check at $q_0$} \\
\midrule[0.6pt]
1 & Theorem~\ref{thm:cr_main}(1), $N \le q$ & $1\,500$ & $N - 2$ & $2.1\sqrt{q} + 46$ & $0.2759$ & $0.875$ & $45.7$ & $21.958 > 21.947$ \\
\midrule[0.4pt]
2 & Remark~\ref{rem:refinements}, $N \ge q + 1$ & $750$ & $N - 2$ & $2.3\sqrt{q} + 56$ & $0.2833$ & $1.075$ & $43.775$ & $20.741 > 19.867$ \\
\midrule[0.4pt]
3 & Theorem~\ref{thm:cr_main}(2), $n \ge \frac{7}{8}q$ & $14\,000$ & $\ceil{\frac{7}{8}q} - 1$ & $1.9\sqrt{q} + 60 + 0.05\delta$ & $0.2315$ & $0.654$ & $49.05$ & $29.269 > 28.650$ \\
  & & & & & $0.2186$ & $0.854$ & $49.05$ & $32.811 > 28.650$ \\
\midrule[0.4pt]
4 & Theorem~\ref{thm:threeq}(1), $n = N - 1$, even $q$ & $1\,024$ & $N - 2$ & $2.3\sqrt{q} + 60$ & $0.2653$ & $1.075$ & $47.775$ & $21.801 > 20.802$ \\
\midrule[0.4pt]
5 & Theorem~\ref{thm:threeq}(1), $n \ge \frac{7}{8}q$, even $q$ & $2\,048$ & $\ceil{\frac{7}{8}q} - 1$ & $2.2\sqrt{q} + 110$ & $0.1863$ & $1.054$ & $99$ & $27.329 > 22.882$ \\
\midrule[0.4pt]
6 & Theorem~\ref{thm:threeq}(1), $n \ge \frac{3}{4}q$, even $q$ & $32\,768$ & $\ceil{\frac{3}{4}q} - 1$ & $\frac{11}{4}\sqrt{q} + 32$ & $0.0962$ & $1.689$ & $21$ & $31.432 > 31.203$ \\
\midrule[0.4pt]
7 & Theorem~\ref{thm:threeq}(2), $n \ge \frac{3}{4}q$, all char. & $10^4$ & $\ceil{\frac{3}{4}q} - 1$ & $\min\{5\sqrt{q},\, 15(q\ln q)^{1/3}\}$ & $0.083$ & $3.939$ & $-11$ & $31.780 > 27.641$ \\
\midrule[0.4pt]
\end{tabularx}
\arrayrulecolor{black}
\par\vspace{3pt}\noindent\parbox{\linewidth}{\scriptsize\raggedright
Note: The bounds are $L_*/w_0 \ge B$ and $T - u_0 \ge a\sqrt{q} + b$. In row~3, the two lines correspond to $\delta = 1 - 2\sqrt{q}$ and $\delta = 1 + 2\sqrt{q}$, respectively. In row~7, only $B$ is needed when $k_* < 5\sqrt{q}$. The last column compares $B(a\sqrt{q_0} + b)$ with $3.001\ln q_0$.}
\end{table*}

\begin{proposition}\label{prop:cover}
In each row of Table~\ref{tab:cutoffs}, assume the stated conditions and $q\ge q_0$.
For every subset $D_0\subseteq\Gamma$
of size $w$ and every $\F$-rational divisor $H$ of degree $4$, there exists a
subset $W \subseteq D_0$ of size at most $\ceil{k_*} + 2$ covering every center
in $\PG(3, q)$.
\end{proposition}
\begin{proof}
In every row of Table~\ref{tab:cutoffs}, $w > (N + 4)/2$ and
$w - N/2 - 6 \ge L_0 > 2$, so by Lemma~\ref{lem:pairs} there exists a distinct pair in
$D_0$ for each $s \in \Gamma$ with $2s = \sg(H)$ (at most $8$ points). In
rows~2--7 (via Lemma~\ref{lem:graph}(1)), start with a subset $S \subseteq D_0$ of size
$12$ containing these pairs and set $w_0 = w - 12$, $L_* = L_0$, $m_j = j$,
$T = \ceil{k_*} - 10$; in row~1 ($N \le q$, hence $N \ne q + 1$, via
Lemma~\ref{lem:graph}(2)), start with $|S| = 8$ and set $w_0 = w - 8$,
$L_* = L_0 - 2$, $m_j = 8 + j$, $T = \ceil{k_*} - 6$. After $T$ steps,
$|S| = \ceil{k_*} + 2$ and $|D_0 \setminus S| = w_0 - j \le w_0$ at each step
$j \in \{0, \ldots, T - 1\}$.

Define backwards from $u_T = 0$:
\begin{equation}\label{eq:weight}
 a_j = 1 - \exp\!\left(-\frac{2 m_j u_{j + 1}}{w_0}\right),\qquad
 u_j = u_{j + 1} + 1 - a_j
\end{equation}
for $j = T - 1, \ldots, 0$, so $a_j \in [0, 1]$, $u_j \ge 0$, and
$\sum_{j = 0}^{T - 1} a_j = T - u_0$. At step $j$, assign each uncovered center
$b \in \PG(3, q)$ weight $\exp(-u_j f / w_0)$ (where $f = |F_b|$) and each
covered center weight $0$, and pick $P \in D_0 \setminus S$ minimizing total
weight at step $j + 1$.

For an uncovered center $b$ at step $j$ with reference weight
$e^{-u_{j + 1} f / w_0}$, adding any of the $f$ points in $F_b$ removes $1$
times the reference weight. Whenever $m_j > 0$, adding a vertex $P$ of
$\mathcal{G}_b$ of degree $d'(P) \le 2m_j$ removes a fraction at least
$1 - \exp(-u_{j + 1} d'(P)/w_0) \ge a_j d'(P)/(2m_j)$ by concavity on
$[0, 2m_j u_{j + 1}/w_0]$. Summing over $\mathcal{G}_b$ via
Lemma~\ref{lem:graph} shows that the total reduction is at least
$e^{-u_{j + 1} f / w_0}(f + a_j(L_* - f))$, which holds for $f > L_*$ as well. Dividing
by $|D_0 \setminus S| \le w_0$ bounds the average next weight of $b$ by
$e^{-u_{j + 1} f / w_0}(1 - (f + a_j(L_* - f))/w_0) \le e^{-u_j f / w_0} e^{-a_j L_* / w_0}$,
which also holds when $m_j = 0$. Summing over all $q^3 + q^2 + q + 1$ centers shows that the
final total weight is at most $(q^3 + q^2 + q + 1)\exp(-(T - u_0)L_* / w_0)$.
Since $u_T = 0$ and $\ln(q^3 + q^2 + q + 1) < 3.001 \ln q$ for $q \ge 750$,
every center is covered once
\begin{equation}\label{eq:cover_target}
 \frac{(T - u_0)L_*}{w_0} > 3.001 \ln q.
\end{equation}

To bound $u_0$, put $A = \sqrt{3w_0/2}$ and $F(t) = A(1 + 2t/A)^{-1/2}$ for $t \ge 0$.
With $y = \sqrt{1 + 2t/A}$, we have
\[
 -F'(t) = y^{-3} \ge \exp\!\left(-\frac{3}{2}(y - y^{-1})\right)
 = \exp\!\left(-\frac{2tF(t)}{w_0}\right),
\]
since $y - y^{-1} - 2\ln y$ vanishes at $1$ and has derivative $(1 - 1/y)^2$.
By convexity of $F$, for every integer $m \ge 1$,
\[
 F(m - 1) \ge F(m) - F'(m)
 \ge F(m) + \exp\!\left(-\frac{2mF(m)}{w_0}\right).
\]
In every row, $2m_j \le 2(5\sqrt{q} + 110) \le 0.74q \le w_0$, so
$v \mapsto v + \exp(-2m_j v/w_0)$ is increasing on $[0,\infty)$.
Starting with $u_T = 0$ and using $m_{j + 1} = m_j + 1$, backward induction
from~\eqref{eq:weight} and the preceding inequality implies $u_j \le F(m_j - 1)$
whenever $m_j \ge 1$. If $m_0 = 0$, then $u_0 = u_1 + 1$. Thus
\begin{equation}\label{eq:u0_reclaimed}
 u_0 \le
 \begin{cases}
 F(7) \le A - 5.7 & \text{in row~1},\\
 A + 1 & \text{in rows~2--7}.
 \end{cases}
\end{equation}
Indeed, in row~1, $w_0 = N - 10 \ge q - 2\sqrt{q} - 9 > 1\,413$, and
$A - F(7) = \int_0^7 (1 + 2t/A)^{-3/2}\dd t$ increases with $A$ and exceeds
$5.72$ at $A = \sqrt{3\cdot 1\,413/2}$.

We now verify~\eqref{eq:cover_target} across Table~\ref{tab:cutoffs}. Write $x = \sqrt{q}$, $x_0 = \sqrt{q_0}$, and $\beta = L_*/w_0$.
We first verify the bounds $\beta \ge B$ and $T - u_0 \ge ax + b$ in
Table~\ref{tab:cutoffs}, taking $k_* = 5x$ in row~7 for the latter bound.

At full length, $\beta$ increases with $N$. Using $N \ge (x - 1)^2$ in
rows~1 and~4 and $N \ge q + 1$ in row~2, we obtain the following lower
bounds for $\beta$ in rows~1, 2, and~4, respectively.
\[
 \frac{x^2 - 8x - 20}{3(x^2 - 2x - 9)},\qquad
 \frac{x^2 - 4x - 14}{3(x^2 - 13)},\qquad
 \frac{x^2 - 8x - 14}{3(x^2 - 2x - 13)}.
\]
In the other rows write $w = \ceil{\alpha q} - 1$ and $\delta = 1 + 2sx$,
$|s| \le 1$. Since $\beta$ increases with $w$, taking $w = \alpha q - 1$
yields
\[
 \beta \ge \frac{(3\alpha - 2)x^2 - (4 + 2s)x - 14}{3(\alpha x^2 - 13)}.
\]
Use $s = 1$ in rows~5--7. In row~3, the last bound decreases affinely in $s$,
whereas~\eqref{eq:u0_reclaimed} implies $T - u_0 \ge (0.754 + 0.1s)x + 49.05$.
The product of the two lower bounds is concave in $s$, so it suffices to check $s = \pm 1$.
In each case, subtracting $B$ from the corresponding fraction and clearing
the positive denominator produces a quadratic with positive leading coefficient,
negative constant term, and positive value at $x_0$. Thus $\beta \ge B$
for $x \ge x_0$ at the indicated endpoints.

The columns $a,b$ follow from~\eqref{eq:u0_reclaimed} using
$\sqrt{w_0} \le x$ in row~1, $\sqrt{w_0} \le x + 1$ in rows~2 and~4, and
$\sqrt{w_0} \le \sqrt{\alpha}\,x$ otherwise. For instance, in row~1,
$T - u_0 \ge (2.1 - \sqrt{3/2})x + 45.7 \ge 0.875x + 45.7$.
The last column shows that $B(ax_0 + b) > 6.002\ln x_0$. Since $Bax_0 > 8$ in
every case, $B(ax + b) - 6.002\ln x$ is increasing for $x \ge x_0$,
proving~\eqref{eq:cover_target}.

It remains to consider row~7 with $k_* = 15(q\ln q)^{1/3} < 5x$. Here
$\sqrt q>27\ln q$ and $q\ge10^4$, so
$14.7(q\ln q)^{1/3}\le T\le 5x$ and $T\ge600$. We claim that
$T - u_0 \ge 0.36T^3/(31q)$. This holds if $u_0 \le 2T/3$ since $T^2 \le 25q$.
Otherwise $u_{j + 1} \ge u_0 - j - 1$ by~\eqref{eq:weight}. For
$T/8 \le j \le T/2$, checking both endpoints shows that
$2ju_{j + 1} \ge 2j(2T/3 - j - 1) \ge T^2/8$. There are at least $0.36T$
such integers. Using $1 - e^{-z} \ge z/(1 + z)$ for $z \ge 0$, we obtain
\[
 T - u_0 = \sum_{j = 0}^{T - 1} a_j
 \ge \frac{0.36T^3}{8w_0 + T^2} \ge \frac{0.36T^3}{31q}.
\]
Thus $\beta(T - u_0) \ge (0.083 \cdot 0.36 \cdot 14.7^3/31)\ln q
> 3.06\ln q$, completing the proof.
\end{proof}

\subsection{Proof of Theorem~\ref{thm:cr_main} and Further Bounds}\label{subsec:refine-b}

We split the proof of Theorem~\ref{thm:cr_main} at the value
$k_*$ in Table~\ref{tab:cutoffs}. The high-dimensional argument
works down to $n\ge 3q/4$ in every characteristic. In low dimension,
the pole-degree comparison in odd characteristic requires a larger
evaluation set. The next theorem states the resulting refinements
in even characteristic and in high dimension.

\begin{theorem}\label{thm:threeq}
Let $E/\F$ be an elliptic curve with $N = |E(\F)|$, let $D \subsetneq E(\F)$
have size $n$, and let $G$ be an $\F$-rational divisor of degree $k$ disjoint
from $D$ with $3 \le k \le n - 4$. Then $\rho(C_L(D, G)) = n - k - 1$ in each
of the following cases:
\begin{enumerate}
\item \emph{Even characteristic ($3 \le k \le n - 4$):}
\begin{itemize}[leftmargin=*,itemsep=1pt,topsep=2pt]
\item $n = N - 1$ and $q \ge 2^{10} = 1\,024$;
\item $n \ge \frac{7}{8}q$ and $q \ge 2^{11} = 2\,048$;
\item $n \ge \frac{3}{4}q$ and $q \ge 2^{15} = 32\,768$, provided $k \ge 5$, or
$k \in \{3, 4\}$ and $n \ge \frac{3}{4}q + \frac{1}{2}\sqrt{q} + 4$.
\end{itemize}
\item \emph{Arbitrary characteristic, high dimension:} $n \ge \frac{3}{4}q$,
$q \ge 10^4$, and
$k \ge \min\bigl\{5\sqrt{q},\, 15(q \ln q)^{1/3}\bigr\}$.
\end{enumerate}
\end{theorem}

\begin{remark}\label{rem:refinements}
Our proof establishes two slightly sharper bounds inside
Theorems~\ref{thm:cr_main} and~\ref{thm:threeq}: on curves with $N \ge q + 1$,
Theorem~\ref{thm:cr_main}(1) already holds for all $q \ge 750$; and in the
$n \ge \frac{3}{4}q$, $k \in \{3, 4\}$ case of Theorem~\ref{thm:threeq}(1), the
condition $n \ge \frac{3}{4}q + \frac{1}{2}\sqrt{q} + 4$ can be relaxed to
$n > \frac{1}{2}q + \frac{1}{4}N + k - 1$. Equivalently, in every case of
Theorems~\ref{thm:superlong}, \ref{thm:cr_main}, \ref{thm:threeq}, and
Theorem~\ref{thm:nm3}(1), $C_L(D, G)$ admits no $(k + 1)$-dimensional MDS
supercode.
\end{remark}

\begin{proof}[Proof of Theorems~\ref{thm:cr_main} and~\ref{thm:threeq} and Remark~\ref{rem:refinements}]
Suppose $C = C_L(D, G)$ admits an $[n, k + 1, n - k]_q$ MDS supercode $\Chat$.
Let $k_*$ and $w$ be given by the corresponding row of Table~\ref{tab:cutoffs}.

\step{Case 1: $3 \le k < k_*$}
In Theorem~\ref{thm:threeq}(2) this case is vacuous. Otherwise
$v = n - k + 3 > (N + 4)/2$, and if $v \ge q + 3$ we conclude immediately by
Propositions~\ref{prop:even} and~\ref{prop:odd}; assume $v \le q + 2$.
\begin{itemize}[leftmargin=*,itemsep=2pt,topsep=2pt]
\item \emph{Even characteristic:}
Rows~4--6 also suffice for the even cases of Theorem~\ref{thm:cr_main}
and Remark~\ref{rem:refinements}. Indeed, an even prime power $q\ge750$
is at least $1\,024$. The values of $k_*$ in rows~1 and~2 do not exceed that
in row~4, and that in row~3 is at most $2\sqrt q+60.05$, below the
value of $k_*$ in row~5.
For $n = N - 1$ ($q \ge 1\,024$) and $n \ge \frac{7}{8}q$ ($q \ge 2\,048$),
$\theta = 2q + N + 4k - 4 - 4n < 0$ directly. For $n \ge \frac{3}{4}q$
($q \ge 32\,768$): when $k \in \{3, 4\}$, $\theta < 0$ holds by hypothesis
(as $n \ge \frac{3}{4}q + \frac{1}{2}\sqrt{q} + 4$ implies
$n > \frac{1}{2}q + \frac{1}{4}N + k - 1$); when
$5 \le k < k_* = \frac{11}{4}\sqrt{q} + 32$, since
$\partial_n(m_0^2/N - \theta) = 4 - 2m_0/N > 0$ and
$\partial_k(m_0^2/N - \theta) = 2m_0/N - 4 < 0$, it suffices to evaluate at
$n = \frac{3}{4}q$ and $k = k_*$. Setting
$c = \frac{3}{4}q - k + 5 = \frac{3}{4}q - \frac{11}{4}\sqrt{q} - 27 > 0$, we
have $m_0^2/N - \theta = c^2/N - 2c + q - 4k + 4$, strictly decreasing in $N$;
at $N = q + 1 + 2\sqrt{q}$,
\[
 N\Bigl(\frac{m_0^2}{N} - \theta\Bigr)
 = \frac{q}{16}\bigl(q - 170\sqrt{q} - 1\,831\bigr) + 3\sqrt{q} + 659 > 0
\]
for all $q\ge32\,768$. For either sign of $d=q+3-N$, the difference
\[
 v-N/2-9-3d = n-k+\tfrac52 N-3q-15
\]
is bounded below in rows~4--6, respectively, by
\begin{gather*}
 \tfrac{1}{2}q - 9.3\sqrt{q} - 72.5,\qquad
 \tfrac{3}{8}q - 7.2\sqrt{q} - 122.5,\\
 \tfrac{1}{4}q - 7.75\sqrt{q} - 44.5.
\end{gather*}
These bounds follow by substituting $N\ge q+1-2\sqrt q$ and $k<k_*$.
All are positive at the respective values of $q_0$ and increasing thereafter.
Thus Proposition~\ref{prop:even} rules out $\Chat$.
\item \emph{Odd characteristic (Theorem~\ref{thm:cr_main} and Remark~\ref{rem:refinements}):}
The hypothesis $v - (N + 4)/2 > 2t$ (equivalently $6v > 4q + N + 16$) holds directly. For $k \in \{3, 4\}$,
$v - 2m - 12 - (4d + 15) = 7v + 2N - 8q - 51 > 0$ holds throughout. For
$5 \le k < k_*$, putting $i = k - 5$, $p_1 = N - n$, and
$Z_* = \max(1,\, p_1 - p_1^2/N - i)$, we verify~\eqref{eq:one_sum} directly:
\begin{itemize}[leftmargin=*,itemsep=1pt,topsep=1pt]
\item For $n = N - 1$ ($p_1 = 1$, $Z_* = 1$):
$(v - m - 15) - (4d + 15) = 9N - 8q - 6k - 42$, which is at least
$q - 30.6\sqrt{q} - 309 > 5.8 > 0$ for $N \le q$, $q \ge 1\,500$,
$k < 2.1\sqrt{q} + 46$, and at least $q - 13.8\sqrt{q} - 369 > 3 > 0$ for
$N \ge q + 1$, $q \ge 750$, $k < 2.3\sqrt{q} + 56$.
\item For $n \ge \frac{7}{8}q$ ($q \ge 14\,000$,
$k<1.9\sqrt q+60+0.05\delta$): replace $k$ by this upper bound
and consider the two expressions inside the maximum separately.
Both resulting differences increase with $n$ and $N$. Indeed,
$\partial_n(p_1^2/N)=-2p_1/N$ and
$\partial_N(p_1^2/N)=1-n^2/N^2$ for $p_1=N-n$.
We can first decrease $n$ to $7q/8$, then decrease $N$ to
$q+1-2\sqrt q$, where $p_1^2/N>(q/8-2\sqrt q)^2/q$.
For the term $p_1-p_1^2/N-i$,
the difference is at least
$7n + 2N - 8q - 5k + p_1^2/N - 40 \ge \frac{9}{64}q - \frac{27}{2}\sqrt{q} - 334.25 > 37 > 0$;
for the term $1$, it is at least
$6n + 3N - 8q - 6k - 36 \ge \frac{1}{4}q - 16.8\sqrt{q} - 393.3 > 1\,118 > 0$.
\end{itemize}
Thus Proposition~\ref{prop:odd} rules out $\Chat$.
\end{itemize}

\step{Case 2: $k_* \le k \le n - 4$}
In every row of Table~\ref{tab:cutoffs}, $w \le n - 1$. If
$n - k \in \{4, 5\}$, choose any $X \subseteq D$ of size $k + 4 \ge n - 1 \ge w$,
pick $D_0 \subseteq X$ of size $w$, and apply Proposition~\ref{prop:cover} with
$H = X - G$; the resulting $W \subseteq D_0 \subseteq X$ covers $\PG(3, q)$.
If $n - k \ge 6$, fix an $\F$-rational divisor $H$ of degree $4$, pick
$D_0 \subseteq D$ of size $w$, and let $W \subseteq D_0$
($|W| \le \ceil{k_*} + 2$) cover $\PG(3, q)$ on $E_H$ by
Proposition~\ref{prop:cover}. Set $V = D \setminus W$ ($w' = n - |W|$);
in every row of Table~\ref{tab:cutoffs}, $w' \ge 6$,
$2w' - N \ge 7 \ge |\Gamma[2]| + 3$, and $j = k + 4 - |W|$ satisfies
$2 \le j \le w' - 2$. By Lemma~\ref{lem:subsum}, $j$ points of $V$ sum to
$\sg(G) + \sg(H) - \sg(W)$, yielding $X \subseteq D$ of size $k + 4$ with
$X-G\sim H$. The two complete linear series differ by an $\F$-projective
change of coordinates, so $\phi_{X-G}(W)$ also covers $\PG(3,q)$.
Thus in both cases some triple of columns indexed by $X$ spans a plane
through the projection center, contradicting~\eqref{eq:test2}. Hence
$\rho(C)=n-k-1$.
\end{proof}

\section{Character Sums on Divisor Class Groups}\label{sec:elim}

We now turn to the deep-hole classification in Theorem~\ref{thm:deepholes}
and Corollary~\ref{cor:full}. For $v\in\F(E)^\times$, define its
\emph{excess pole divisor} relative to $G$ as the negative part of $\dv(v)+G$,
\[
 B_v=(\dv(v)+G)_-
     =\sum_{P\in E(\Fb)}\max\{0,-\ord_P(v)-g_P\}(P).
\]
Set $B_0=0$. Thus $B_v$ is the least effective divisor $B$ for which
$v\in L(G+B)$. Write $e=\deg B_v$ for the \emph{excess pole degree}
and define the \emph{regular agreement set} on $D$ by
\[
 S(v, u) = \{P \in D : v \text{ is regular at } P \text{ and } v(P) = u_P\}.
\]
On any subset $Y \subseteq D$, set $S_Y = S(v, u) \cap Y$ and
$Z_Y = Y \setminus S_Y$. For the approximations to $u\in\Far$ constructed
in Sections~\ref{sec:high} and~\ref{sec:low}, the bounds on $e$ and the
number of agreements will allow us either to deduce that $e=1$ and
$S(v,u)=D$, or to obtain $f\in L(G)$ agreeing with $u$ at $k+2$ points,
contradicting~\eqref{eq:far}.

To combine the local pole and interpolation conditions in a single
finite abelian group, let $\fz=\sum_x\fz_x(x)$ be an effective $\F$-rational divisor of
degree $\nu=\sum_x\fz_x[\kappa(x):\F]\ge2$, now written in closed points.
Define the finite
$\nu$-dimensional commutative $\F$-algebra
\[
 R_{\fz} = \prod_{x \in \supp\fz} \mathcal{O}_{E, x} / \mathfrak{p}_x^{\fz_x},
\]
where $x$ runs over the closed points in $\supp\fz$. Put
$U=\Gamma\setminus\supp\fz$. Whenever $U\ne\varnothing$, fix a base point
$P_0\in U$. Define the finite abelian group
\[
 \J_{\fz} =
 \frac{\operatorname{Div}^0_{\F}(E \setminus \supp\fz)}
      {\{\dv(g) : g \in \F(E)^\times,\; g|_{\fz} = 1 \text{ in } R_{\fz}\}},
\]
where $g|_{\fz} = 1$ means that $g$ is regular on $\supp\fz$ and
$\ord_P(g - 1) \ge \fz_P$ for all $P \in \supp\fz$.

\subsection{A Congruence Criterion in \texorpdfstring{$\J_{\fz}$}{J\_m}}

\begin{lemma}\label{lem:agree}
Let $v \in \F(E)$ have excess pole divisor $B_v$ ($e = \deg B_v \ge 1$) and
agreement set $S \subseteq S(v, u)$ on $D$, and let $Z \subseteq D \setminus S(v, u)$
have size $\ell=|Z|<k$. Put $\fz=B_v+Z$, assume $\nu=e+\ell\ge2$,
and fix $P_0\in\Gamma\setminus\supp\fz$. Choose $\gamma\in L(G)$ satisfying
$\gamma(P)=u_P$ for all $P\in Z$ (taking $\gamma=0$ if $Z=\varnothing$)
and define
$\Theta = \dv(v - \gamma) + G + B_v$. Then $\Theta$ is an effective
$\F$-rational divisor of degree $k + e$ disjoint from $\supp\fz$. Moreover, if
there exists an effective $\F$-rational divisor $Y$ of degree $k + e$ avoiding
$\supp\fz$ such that
\begin{equation}\label{eq:Jtarget}
 \bigl[Y - (k + e)(P_0)\bigr] = \bigl[\Theta - (k + e)(P_0)\bigr]
 \qquad\text{in } \J_{\fz},
\end{equation}
then there exists $f \in L(G)$ agreeing with $u$ on $Z \cup (S \cap \supp Y)$,
which provides $\ell + |S \cap \supp Y|$ distinct agreements.
\end{lemma}
\begin{proof}
Since $Z \subseteq D$ avoids $\supp G$ and $\ell < k$, Riemann--Roch implies
$\dim L(G - Z) = k - \ell$, so evaluation of $L(G)$ on $Z$ is surjective and
$\gamma\in L(G)$ exists. Since $e\ge1$, we have $v\notin L(G)$ and hence
$v-\gamma\ne0$. Both $v$ and $\gamma$ lie in $L(G+B_v)$, so $\Theta$
is effective of degree $k+e$. At $P\in\supp B_v$, the definition of $B_v$ yields
\[
 \ord_P(v)=-g_P-(B_v)_P<-g_P\le\ord_P(\gamma),
\]
where $\ord_P(0)=+\infty$. Thus $\ord_P(v-\gamma)=\ord_P(v)$ and $\Theta_P=0$.
At $P\in Z\setminus\supp B_v$, we have $v(P)\ne u_P=\gamma(P)$, so again
$\Theta_P=0$. Thus $\Theta$ avoids $\supp\fz$.

If~\eqref{eq:Jtarget} holds, then by the definition of $\J_{\fz}$ there exists $g \in \F(E)^\times$
with $\dv(g) = Y - \Theta$ and $g|_{\fz} = 1$. Set
$f = v - g(v - \gamma) = \gamma + (1 - g)(v - \gamma)$, so
$\dv(g(v - \gamma)) = Y - G - B_v$. At every $P \notin \supp\fz$,
$(B_v)_P = 0$ implies $\ord_P(f - \gamma) \ge -g_P$; at every $P \in \supp\fz$,
$\ord_P(1 - g) \ge \fz_P = (B_v)_P + Z_P$ and
$\ord_P(v - \gamma) = -g_P - (B_v)_P$, whence $\ord_P(f - \gamma) \ge -g_P + Z_P$.
In particular, at a point of $Z\cap\supp B_v$ the sum $\fz=B_v+Z$
imposes one additional order of vanishing on $1-g$.
Hence $f - \gamma \in L(G - Z)$, so $f \in L(G)$, $f(P) = \gamma(P) = u_P$ on
$Z$, and $f(P) = v(P) = u_P$ on $S \cap \supp Y$, yielding
$\ell + |S \cap \supp Y|$ distinct agreements on $D$.
\end{proof}

\subsection{Group Order and Complete Character Sums via the Polynomial Weil Bound}

Write $\widehat{\J_{\fz}} = \operatorname{Hom}(\J_{\fz}, \mathbb{C}^\times)$
for the character group of $\J_{\fz}$. For each character
$\psi \in \widehat{\J_{\fz}}$, put $w_{\psi}(P) = \psi([(P) - (P_0)])$ for
$P \in U$. We will use the polynomial Weil
bound~\cite[Theorem~3.1]{GK}, \cite[Eq.~(3.33)]{KR}: for any nonzero
polynomial $F \in \F[T]$ of degree $d \ge 1$ and any nonprincipal Dirichlet
character $\xi$ modulo $F$ (extended by $0$ to polynomials not coprime to $F$),
\begin{equation}\label{eq:weil}
 \left|\sum_{a \in \F} \xi(T - a)\right| \le (d - 1)\sqrt{q}.
\end{equation}

\begin{proposition}\label{prop:Jsum}
Let $\fz$ be an effective $\F$-rational divisor of degree $\nu \ge 2$ on $E$,
and assume $N > 2\nu$ and $q > \nu + 4$.
\begin{enumerate}
\item We have the exact group order
$|\J_{\fz}| = N \cdot |R_{\fz}^\times / \F^\times|$, and in particular
\[
 |\J_{\fz}| \le N\,\frac{q^\nu - 1}{q - 1} \le N\,\frac{q^\nu}{q - 1}.
\]
\item For every nontrivial character $\psi \in \widehat{\J_{\fz}}$,
\begin{equation}\label{eq:Jsum}
\begin{aligned}
 &\bigl|\E_{P \in U} w_{\psi}(P)\bigr|
 \le \max\biggl\{\frac{\nu}{N - \nu},\\
 &\qquad \frac{\sqrt{N}}{N - \nu}
   \sqrt{(2\nu + 2)\sqrt{q} + 2 + \tfrac{1}{2}\nu(\nu + 1)}\biggr\}.
\end{aligned}
\end{equation}
In particular, for all sufficiently large $q$ and all $2 \le \nu \le 2\ln q$,
\begin{equation}\label{eq:lam}
 \max_{\psi \ne 1} \bigl|\E_{P \in U} w_{\psi}(P)\bigr|
 \le \lambda_{\nu} = \sqrt{2\nu + 3}\,q^{-1/4}.
\end{equation}
\end{enumerate}
\end{proposition}
\begin{proof}
1) Sending a degree-zero divisor to its group sum defines a surjective
homomorphism $\J_{\fz} \to \Gamma$ (since $|U| \ge N - \nu > N/2$ implies
$U - U = \Gamma$). Its kernel injects into $R_{\fz}^\times / \F^\times$ via
$\dv(g) \mapsto g|_{\fz} \bmod \F^\times$. By Riemann--Roch,
$L((\nu + 1)(P_0)) \to R_{\fz}$ has domain dimension $\nu + 1$ and kernel
$L((\nu + 1)(P_0) - \fz)$ of dimension $1$, hence is surjective onto
$R_{\fz}$; lifting any unit produces a divisor avoiding $\supp\fz$, so
$\ker(\J_{\fz} \to \Gamma) \cong R_{\fz}^\times / \F^\times$, and the stated upper bound on $|\J_{\fz}|$ follows.

2) If $\psi$ is trivial on $\ker(\J_{\fz} \to \Gamma)$, it factors through a
nontrivial character of $\Gamma$, whence $|\E_U w_{\psi}| \le \nu/(N - \nu)$.
Otherwise $\chi = \psi|_{R_{\fz}^\times / \F^\times}$ is nontrivial. Grouping
by pair sums $s \in \Gamma$, we have
\[
 \Bigl(\sum_{P \in U} w_{\psi}(P)\Bigr)^2
 = \sum_{s \in \Gamma}
   \sum_{\substack{P \in U \\ s - P \in U}} w_{\psi}(P)\,w_{\psi}(s - P).
\]
Call $s \in \Gamma$ \emph{exceptional} if $s = Q_1 + Q_2$ for some
$Q_1, Q_2 \in \supp_{\Fb}(\fz)$: at most $\nu(\nu + 1)/2$ exceptional sums
occur, each contributing at most $N$.

Fix a non-exceptional $s\in\Gamma$. The system $|(O)+(s)|$ defines a
degree-two map $x:E\to\PP^1$ with fibers $(P)+(s-P)$. The involution
$P\mapsto s-P$ is nontrivial, so the map is separable also in
characteristic two. Since $s$ is non-exceptional, $x$ separates the
geometric points of $\supp\fz$ and is unramified there. Choose $\infty\in\PP^1(\F)$
avoiding $x(\supp\fz)$ and the at most $4$ branch values ($q + 1 > \nu + 4$).
Separation of Frobenius conjugates shows that the minimal polynomials
$M_P$ of $x(P)$ for closed points $P\in\supp\fz$ are distinct and
have degrees $[\kappa(P):\F]$. Since $\ord_P M_P(x)=1$, the map
$T\mapsto x$ to $\mathcal O_{E,P}/\mathfrak p_P^{\fz_P}$ has kernel
$(M_P^{\fz_P})$. The source modulo this kernel and the target have the
same dimension. The Chinese remainder theorem thus yields
$\F[T]/(M_0)\simeq R_{\fz}$ with $M_0=\prod_P M_P^{\fz_P}$ of degree $\nu$. Put
$D_{\infty} = x^{-1}(\infty)$ (at most $2$ rational points, avoiding
$\supp\fz$), and let $n_a \in \{0, 1, 2\}$ count distinct points of $\Gamma$ in
$x^{-1}(a)$. If $x^{-1}(a)$ avoids $\supp\fz$, then
$x^{-1}(a) - D_{\infty} = \dv(x - a)$ implies
$w_{\psi}(P) w_{\psi}(s - P) = \psi([D_{\infty} - 2(P_0)])\,\chi(T - a)$ for
each $P \in x^{-1}(a) \cap \Gamma$ (including the ramified case $P = s - P$,
where $n_a = 1$); if $x^{-1}(a)$ meets $\supp\fz$, then $\gcd(T - a, M_0) \ne 1$,
so $\chi(T - a) = 0$ while no pair in $x^{-1}(a)$ lies in $U \times U$. Thus
the inner sum over $P \in U$ with $s - P \in U$ (over finite fibers) equals
$\psi([D_{\infty} - 2(P_0)]) \sum_{a \in \F} n_a \chi(T - a)$.

Complete $1,x,x^2$ to a basis of $L(2D_\infty)$ by $y$, and put
$\iota(P)=s-P$. The functions $\mathcal B=-(y+y\circ\iota)$ and
$\mathcal C=y(y\circ\iota)$ lie in $\F(x)$ and have poles only over
$\infty$, of orders at most $2$ and $4$, respectively. Thus
$y^2+\mathcal B(x)y+\mathcal C(x)=0$ with $\deg\mathcal B\le2$,
$\deg\mathcal C\le4$. The embedding by $|2D_\infty|$ separates the two
points of every unramified fiber, so $y$ distinguishes them on finite
fibers and $y/x^2$ does so over $\infty$. We write
$n_a = 1 + \zeta\eta(T - a)$ with $|\zeta| = 1$ and $\eta$ a Dirichlet
character modulo a polynomial $D_0 \in \F[T]$ of degree at most $4$ coprime to
$M_0$:
\begin{itemize}[leftmargin=*,itemsep=1pt,topsep=2pt]
\item \emph{Odd characteristic:} Write $\mathcal{B}^2-4\mathcal{C}=\kappa D_0$ with
$\kappa\in\F^\times$ and $D_0$ monic of degree $d_0$ and coprime to $M_0$.
Let $\chi_2$ be the quadratic character of $\F^\times$, extended by zero at $0$.
Let $m_b$ denote multiplication by $b$ on $\F[T]/(D_0)$ and put $\eta(b)=\chi_2(\det m_b)$.
Since $m_T$ has characteristic polynomial $D_0$, we have
$\det m_{T-a}=(-1)^{d_0}D_0(a)$. Thus
$n_a=1+\zeta\eta(T-a)$ with $\zeta=\chi_2((-1)^{d_0}\kappa)$.
\item \emph{Characteristic two:} Separation of $D_{\infty}$ forces $\deg \mathcal{B} = 2$.
Take $D_0$ monic associate to $\mathcal{B}^2$ (coprime to $M_0$), write
$\mathcal{C} / \mathcal{B}^2 = c + F_0 / D_0$ ($c \in \F$, $\deg F_0 < 4$), let $\ell_3$
extract the $T^3$-coefficient modulo $D_0$, and set
$\eta(b) = (-1)^{\Tr(\ell_3(F_0 b'/b))}$ for units $b$ modulo $D_0$,
extending it by zero on nonunits. Put $\zeta=(-1)^{\Tr(c)}$ with
$\Tr=\Tr_{\F/\mathbb F_2}$. Since $D_0'=0$, the logarithmic derivative
is well defined on units modulo $D_0$ and $\eta$ is multiplicative.
If $D_0(a)\ne0$ and $R$ is the degree-$<4$ representative of
$F_0/(T-a)$ modulo $D_0$, then $(T-a)R=F_0+\ell_3(R)D_0$.
Evaluating at $a$ yields $\ell_3(R)=F_0(a)/D_0(a)$ in characteristic two.
The Artin--Schreier criterion implies $n_a=1+\zeta\eta(T-a)$, also valid
when $D_0(a)=0$ since then $n_a=1$.
\end{itemize}
Since $\chi \ne 1$ modulo $M_0$ and $\gcd(D_0, M_0) = 1$, both $\chi$ and
$\chi\eta$ are nonprincipal modulo $M_0$ and $M_0 D_0$. Applying~\eqref{eq:weil} bounds the sum for each non-exceptional $s$ (plus at
most $2$ points in $D_{\infty}$) by
$(\nu-1)\sqrt q+(\nu+3)\sqrt q+2=(2\nu+2)\sqrt q+2$.
Summing the absolute bounds over $s\in\Gamma$, taking the square root
and dividing by $|U|\ge N-\nu$ yields~\eqref{eq:Jsum}.
For $2\le\nu\le2\ln q$, Hasse's bound implies
\begin{align*}
 \frac{\sqrt q\,N}{(N-\nu)^2}
 &\left((2\nu+2)\sqrt q+2+\tfrac12\nu(\nu+1)\right)\\
 &=2\nu+2+O\!\left(\frac{(\ln q)^2}{\sqrt q}\right)
\end{align*}
uniformly in $\nu$. Since $\nu/(N-\nu)=O((\ln q)/q)$, this proves
\eqref{eq:lam} for all sufficiently large $q$.
\end{proof}

\subsection{Moment Bounds and Subset Averaging}

For any nonempty subset $V \subseteq U$ of size $v = |V|$, set
$z_V(\psi) = \E_{P \in V} w_{\psi}(P)$,
$M_j(V) = \sum_{\psi \in \widehat{\J_{\fz}}} |z_V(\psi)|^j$, and
$\widetilde{M}_j(V) = M_j(V) - 1$.

\begin{lemma}\label{lem:Jmoments}
Assume the hypotheses of Proposition~\ref{prop:Jsum}.
\begin{enumerate}
\item For every nonempty $V \subseteq U$ of size $v = |V|$,
\begin{align}
 M_{2\nu}(V) &\le \nu!\,\frac{|\J_{\fz}|}{v^\nu}\left(1 + \frac{q}{v}\right),
 \label{eq:M2nu}\\
 M_{2\nu - 2}(V) &\le (\nu - 1)!\,\frac{|\J_{\fz}|}{v^{\nu - 1}}.
 \label{eq:M2nu2}
\end{align}
Moreover, when $\nu = 2$ we have the sharper bound
$M_4(V) \le 3|\J_{\fz}|/v^2$.
\item Suppose $\nu=2$ and $\max_{\psi\ne1}|z_U(\psi)|\le\lambda_2\le1$
with $\lambda_2$ as in~\eqref{eq:lam}. Let
$S \subseteq U$ have size $s = |S| \ge 6$. Then
\begin{equation}\label{eq:M6boot}
 M_6(S) \le \frac{|U|}{s}\bigl(1 + \lambda_2 \widetilde{M}_4(S)\bigr),
\end{equation}
and for every integer $v_1$ with $6 \le v_1 \le s$, there exists a $v_1$-subset
$V \subseteq S$ satisfying
\begin{equation}\label{eq:M6pool}
 M_6(V) \le M_6(S) + \frac{100|\J_{\fz}|}{v_1^3}.
\end{equation}
\end{enumerate}
\end{lemma}
\begin{proof}
1) By character orthogonality on $\J_{\fz}$,
$M_{2m}(V) = (|\J_{\fz}|/v^{2m})\,\mathcal{N}_m(V)$, where $\mathcal{N}_m(V)$
counts tuples $(P_1, \dots, P_m)$ and $(Q_1, \dots, Q_m)$ in $V^m$ such that
$T_1 = \sum_{i = 1}^m (P_i)$ and $T_2 = \sum_{i = 1}^m (Q_i)$ satisfy
$T_2 - T_1 = \dv(g)$ with $g|_{\fz} = 1$. Diagonal tuples ($T_1 = T_2$) number
at most $m!\,v^m$. If $T_1 \ne T_2$, then $0 \ne g - 1 \in L(T_1 - \fz)$. When
$m = \nu - 1$, $\deg(T_1 - \fz) = -1$ rules out off-diagonal tuples,
proving~\eqref{eq:M2nu2}. When $m = \nu$, $\deg(T_1 - \fz) = 0$ forces
$T_1 \sim \fz$ (at most $v^{\nu - 1}$ ordered choices for $(P_1, \dots, P_\nu)$)
and $\dim L(T_1 - \fz) = 1$, leaving at most $q - 1$ choices for $g$ and at
most $\nu!\,q$ ordered choices for $(Q_1, \dots, Q_\nu)$, proving~\eqref{eq:M2nu}.
(When $\nu = 2$, $T_2 \sim \fz$ in $V^2$ contributes at most $v^2$ off-diagonal
quadruples, yielding $M_4(V) \le 3|\J_{\fz}|/v^2$.)

2) Assume $\nu = 2$. Put
$F(P) = \sum_{\psi} \overline{z_S(\psi)}\,|z_S(\psi)|^4 w_{\psi}(P)$, so
$M_6(S) = \E_S F$. Separating $\psi = \phi$ from $\psi \ne \phi$ in
$\E_U |F|^2$ via Cauchy--Schwarz gives
\begin{align*}
 M_6(S)^2 &= |\E_S F|^2 \le \frac{|U|}{s}\,\E_U |F|^2\\
 &\le \frac{|U|}{s}\bigl((1 - \lambda_2) M_{10}(S) + \lambda_2 M_5(S)^2\bigr)\\
 &\le \frac{|U|}{s}\bigl(1 + \lambda_2 \widetilde{M}_4(S)\bigr) M_6(S),
\end{align*}
using $M_{10} \le M_6$ and $M_5^2 \le M_4 M_6$, proving~\eqref{eq:M6boot}.

To prove~\eqref{eq:M6pool}, let $W \subseteq S$ have size $m + 1$ with
$m \ge 6$, and put $W' = W \setminus \{P\}$ for a uniformly random $P \in W$.
For each $\psi$, write
\[
 z = z_W(\psi),\qquad \xi = z_{W'}(\psi) - z = \frac{z - w_\psi(P)}{m}.
\]
Then $\E_P \xi = 0$, $|\xi| \le 2/m$, and $\E_P |\xi|^2 = (1 - |z|^2)/m^2$.
In the expansion of $(z + \xi)^3(\bar z + \bar \xi)^3$, the terms linear in
$\xi,\bar \xi$ have mean zero. The remaining nonconstant terms have coefficient sum
$2^6 - 1 - 6 = 57$. Each monomial of total degree $j \ge 2$ in $\xi,\bar \xi$
has modulus
\[
 |z|^{6 - j}|\xi|^j \le |\xi|^2 \max\{|z|, |\xi|\}^4
 \le |\xi|^2\left(|z|^4 + \frac{16}{m^4}\right).
\]
Taking expectations, summing over $\psi$, and using Part~1) yield
\begin{align*}
 \E_P M_6(W') - M_6(W)
 &\le \frac{57}{m^2}\left(M_4(W) + \frac{16|\J_{\fz}|}{m^4}\right)\\
 &\le \frac{200|\J_{\fz}|}{m^4},
\end{align*}
since $57(3 + 16/6^2) < 200$. Starting from $S$, at each step choose $P$
so that $M_6(W')$ is at most its average. Summing this bound until
$v_1$ points remain proves~\eqref{eq:M6pool}, since
$\sum_{m = v_1}^{\infty} m^{-4} \le v_1^{-4} + 1/(3v_1^3) \le 1/(2v_1^3)$.
\end{proof}

\subsection{Representation of Elements in \texorpdfstring{$\J_{\fz}$}{J\_m}}

\begin{proposition}\label{prop:elim}
Fix $\delta_0 \in (0, 1/2]$. For all sufficiently large $q \ge q_1(\delta_0)$,
let $\fz$ be an effective $\F$-rational divisor of degree $\nu \ge 2$, let
$S \subseteq U = \Gamma \setminus \supp\fz$ have size
$s \ge (\frac{1}{2} + \delta_0)q$, let $1 \le t \le s - 1$, and put
$a = \min(t, s - t)$ and $m_2 = \nu - 2 \ge 0$. Every element
$\xi \in \J_{\fz}$ is represented as
$\bigl[T + (y_1) + \dots + (y_{m_2}) - (t + m_2)(P_0)\bigr]$ for some
$t$-subset $T \subseteq S$ and (not necessarily distinct)
$y_1, \dots, y_{m_2} \in U$ whenever any one of the following holds:
\begin{enumerate}
\item $\nu = 2$ and $a \ge 6$;
\item $3 \le \nu \le 2\ln q$ and $a \ge 2\nu$;
\item $3 \le \nu \le 6$ and $a = 9$.
\end{enumerate}
\end{proposition}
\begin{proof}
In each case pick $2 \le h \le a$ and $V \subseteq S$ of size
$v_1 = s - a + h \ge s/2 \ge q/4$. If $a = t$, include $S \setminus V$ in
$T$ and seek $h$ distinct points in $V$ (with $m_2$ points in $U$) representing
the shifted class in $\J_{\fz}$; if $a = s - t$, exclude $S \setminus V$ from
$T$ and seek $h$ distinct points in $V$ (negated in $\J_{\fz}$) and
$m_2$ points in $U$ representing the complementary class. Putting
$E_{j, m_2}(V) = \sum_{\psi \ne 1} |z_V(\psi)|^j\, |z_U(\psi)|^{m_2}$,
character orthogonality counts tuples in $V^h \times U^{m_2}$ realizing the
prescribed class as at least $(v_1^h |U|^{m_2}/|\J_{\fz}|)(1 - E_{h, m_2}(V))$, while
repeated draws in $V$ contribute at most
$(v_1^h |U|^{m_2}/|\J_{\fz}|)\binom{h}{2}(1 + E_{h - 2, m_2}(V))/v_1$. Hence a
valid $T \subseteq S$ exists once
\begin{equation}\label{eq:hitcrit}
 E_{h, m_2}(V) + \binom{h}{2}\frac{1 + E_{h - 2, m_2}(V)}{v_1} < 1.
\end{equation}
We check~\eqref{eq:hitcrit} via Proposition~\ref{prop:Jsum} and
Lemma~\ref{lem:Jmoments} (noting $N/(q - 1) \le 2$ and $q/v_1 \le 4$ for large
$q$):
\begin{enumerate}
\item \emph{$\nu = 2$, $a \ge 6$:} Take $h = 6$ ($m_2 = 0$) and choose
$V \subseteq S$ of size $v_1 = s - a + 6 \ge q/4$ satisfying~\eqref{eq:M6pool}.
Then $E_{4, 0}(V) = \widetilde{M}_4(V) \le 3|\J_{\fz}|/v_1^2 \le 96$, so
$\binom{6}{2}(1 + E_{4, 0}(V))/v_1 = O(q^{-1})$, while~\eqref{eq:M6boot}
and~\eqref{eq:M6pool} yield
\begin{align*}
 E_{6, 0}(V) &= \widetilde{M}_6(V)
  \le \frac{|U| - s}{s} + \frac{|U|}{s}\lambda_2 \widetilde{M}_4(S) + O(q^{-1})\\
 &\le 1 - \frac{2\delta_0}{\frac{1}{2} + \delta_0} + O_{\delta_0}(q^{-1/4})
 \le 1 - \delta_0,
\end{align*}
verifying~\eqref{eq:hitcrit} for large $q$.
\item \emph{$3 \le \nu \le 2\ln q$, $a \ge 2\nu$:} Take $h = 2\nu$ and any
$V \subseteq S$ of size $v_1 = s - a + 2\nu \ge q/4$. Bounding each of the
$m_2 = \nu - 2 \ge 1$ factors $|z_U(\psi)|$ by $\lambda_{\nu}$ and using
\eqref{eq:M2nu}--\eqref{eq:M2nu2} with $|\J_{\fz}| \le 2q^\nu$, we obtain
\begin{align*}
 E_{2\nu, \nu - 2}(V)
 &\le \lambda_{\nu}^{\nu - 2} M_{2\nu}(V)
  \le 10\,\nu!\,4^\nu \lambda_{\nu}^{\nu - 2},\\
 \binom{2\nu}{2}\frac{E_{2\nu - 2, \nu - 2}(V)}{v_1}
 &\le 2\nu^2\,\lambda_{\nu}^{\nu - 2}\frac{M_{2\nu - 2}(V)}{v_1}\\
 &\le 4\nu^2(\nu - 1)!\,4^\nu \lambda_{\nu}^{\nu - 2},
\end{align*}
and $\binom{2\nu}{2}/v_1 = O((\ln q)^2/q)$. Both bounds are $O(q^{-1/4})$ for
$\nu = 3$, and for $4 \le \nu \le 2\ln q$ their logarithms are at most
$-\frac{\nu - 2}{4}\ln q + O(\nu\ln\nu) \le -\frac{1}{2}\ln q + O(\ln\ln q)$,
so~\eqref{eq:hitcrit} holds uniformly for large $q$.
\item \emph{$3 \le \nu \le 6$, $a = 9$:} Take $h = 9$ and $V = S$ ($v_1 = s$).
Bounding one factor $|z_U(\psi)|$ by $\lambda_\nu$ in each of
$E_{9, \nu - 2}(S)$ and $E_{7, \nu - 2}(S)$ leaves $\nu + 6$ and $\nu + 4$
factors, respectively. Estimating $6 - \nu$ of these factors by $1$ in
each case and applying H\"older with~\eqref{eq:M2nu}--\eqref{eq:M2nu2}, we obtain
\begin{align*}
 E_{9, \nu - 2}(S) &\le \lambda_\nu \max\{M_{2\nu}(S),\, M_{2\nu}(U)\}
   = O(q^{-1/4}),\\
 E_{7, \nu - 2}(S) &\le \lambda_\nu \max\{M_{2\nu - 2}(S),\, M_{2\nu - 2}(U)\}\\
   &= O(q^{3/4}).
\end{align*}
Since $s \ge q/2$, the left-hand side of~\eqref{eq:hitcrit} is
$E_{9, \nu - 2}(S) + 36(1 + E_{7, \nu - 2}(S))/s = O(q^{-1/4})$. \qedhere
\end{enumerate}
\end{proof}

\section{Deep Holes in High Dimension}\label{sec:high}

We begin with an elementary divisor bound connecting rational interpolations
$(A, f)$ to the excess pole degree $e = \deg B_v$ and the set of disagreements
$Z_Y = Y \setminus S(v, u)$.

\begin{lemma}\label{lem:cost}
Let $M$ be an $\F$-rational divisor and suppose
$(A, f) \in L(M) \times L(G + M)$ satisfies
$f[G + M, P] = u_P A[M, P]$ for all $P \in Y \subseteq D$, with $A \ne 0$.
Put $v = f/A$. Then
\[
 B_v + Z_Y \le \dv(A) + M.
\]
In particular, $e + |Z_Y| \le \deg M$.
\end{lemma}
\begin{proof}
If $f=0$, then $v=0$ and $B_v=0$. For each $P\in Z_Y$, we have
$u_P\ne0$, so the interpolation equation forces $A[M,P]=0$. Thus
$Z_Y\le\dv(A)+M$, as required.

Suppose $f\ne0$. Since $f=vA\in L(G+M)$, we have
$(\dv(v)+G)+(\dv(A)+M)=\dv(f)+G+M\ge0$.
As $\dv(A)+M$ is effective, it dominates the negative part $B_v$ of
$\dv(v)+G$. Fix $P\in Z_Y\subseteq D$ (so $g_P=0$). If $v$ is
regular at $P$, then $v(P) \ne u_P$ forces $A[M, P] = 0$, i.e.,
$(\dv(A) + M)_P \ge 1 = (B_v)_P + 1$. If $v$ has a pole of order
$j = (B_v)_P \ge 1$ at $P$, then $(\dv(A) + M)_P \ge j \ge 1$ forces
$A[M, P] = 0$, hence $f[G + M, P] = 0$, so $(\dv(f) + G + M)_P \ge 1$ and
$(\dv(A) + M)_P = (\dv(f) + G + M)_P + j \ge j + 1 = (B_v)_P + 1$. Comparing
coefficients at every point proves the lemma.
\end{proof}

When $11 \le n - k < \frac{\varepsilon}{2}q$, the dimension $k$ is already above
half length, so rational interpolation on $(k + 11)$-subsets suffices
without the Fourier argument of Section~\ref{sec:low}.

\begin{proposition}\label{prop:highdim}
Fix $\varepsilon \in (0, 1/2]$. For all sufficiently large $q \ge q_2(\varepsilon)$,
if $n \ge (\frac{1}{2} + \varepsilon)q$ and $11 \le n - k < \frac{\varepsilon}{2}q$,
then $\Far \subseteq \Std(D, G)$.
\end{proposition}
\begin{proof}
Let $u \in \Far$, and fix any omitted point $Q_0 \in \Gamma \setminus D$. Note
that $k > (\frac{1}{2} + \frac{\varepsilon}{2})q$.

Fix any subset $W \subseteq D$ of size $|W| = k + 11$, and consider the
homogeneous linear system $F(P) = u_P A(P)$ ($P \in W$) for
$(A, F) \in L(6(Q_0)) \times L(G + 6(Q_0))$. There are $k + 12$ unknowns and
$k + 11$ equations, so a nonzero solution $(A, F)$ exists. If
$A = 0$, then $F \in L(G + 6(Q_0))$ vanishes on $k + 11 > k + 6$ points, impossible; if
$F = 0$, then $A$ vanishes at most $6$ times on $W$, so $0 \in L(G)$ agrees
with $u$ on at least $k + 5 > k + 1$ points, contradicting~\eqref{eq:far}.
Thus $A \ne 0$, and $v_W = F/A$ satisfies $e_W + \ell_W \le 6$ by
Lemma~\ref{lem:cost} (where $e_W = \deg B_{v_W}$ and
$\ell_W = |Z_W| = |W \setminus S_W|$). Hence
$|S_W| = k + 11 - \ell_W \ge k + 5 > (\frac{1}{2} + \frac{\varepsilon}{2})q$,
which also forces $e_W \ge 1$ by~\eqref{eq:far}.

Suppose $2\le\nu=e_W+\ell_W\le6$. Apply Lemma~\ref{lem:agree} with
$S=S_W$, $Z=Z_W$, and $\fz=B_{v_W}+Z_W$. Here $\ell_W\le5<k$ and
$S_W\subseteq\Gamma\setminus\supp\fz$ since $G$ avoids $D$ and $v_W$
is regular on $S_W$. Put $t=k+2-\ell_W$. Then
\[
 |S_W|-t=9<t,\qquad t+(\nu-2)=k+e_W.
\]
With $\delta_0=\varepsilon/2$, use Proposition~\ref{prop:elim}(1) if
$\nu=2$ and Proposition~\ref{prop:elim}(3) if $3\le\nu\le6$.
In either case there exists an effective divisor $Y$ as in~\eqref{eq:Jtarget}
containing $t$ distinct points of $S_W$. Lemma~\ref{lem:agree} produces
at least $t+\ell_W=k+2$ agreements on $W$, contradicting~\eqref{eq:far}.
Thus $e_W=1$ and $S_W=W$ for every $W$, and
$B_{v_W}=(Q_W)$ for a rational point $Q_W\notin W$.

Fix $W$. For each $P\in D\setminus W$, replace one point of $W$ by $P$
to obtain $W'$. Put $h=v_W-v_{W'}$. If $h\ne0$, then
\[
 \dv(h)+G+(Q_W)+(Q_{W'})\ge W\cap W'.
\]
Indeed, the left side is effective, and at each point of $W\cap W'$
both functions are regular and agree, while all three auxiliary
divisors $G,(Q_W),(Q_{W'})$ have coefficient zero there.
This is impossible since $k+2<k+10=|W\cap W'|$. Thus $v_W=v_{W'}$
and $v_W$ agrees regularly with $u$ at $P$. Consequently $S(v_W,u)=D$
(which already holds when $W=D$). Hence $Q_W\notin D$ and
$v_W\in L(G+(Q_W))\setminus L(G)$, whence $u\in\Std_{Q_W}$ by injectivity
of evaluation on $L(G+(Q_W))$.
\end{proof}

\section{Deep Holes in Low and Middle Dimensions}\label{sec:low}

Under the hypotheses of Theorem~\ref{thm:deepholes}, when
$n-k\ge\frac{\varepsilon}{2}q$ and $u\in\Far$, we obtain a global rational
approximation with excess pole degree $O(\ln q)$ via local syndromes,
Fourier analysis in codimension two, and rank counting
(adapting~\cite{Fan,Fang} to elliptic curves).

\subsection{Local Syndromes}

For each $s\ge1$ and each linear equivalence class of $\F$-rational
divisors of degree $s$, fix a representative $H$ over $\F$ and a basis
of $L(H)$. Recall the fixed invariant differential $\omega$ and evaluation
functionals $\ev_{H, P}(h) = h[H, P]$ from Section~\ref{sec:prelim}.

\begin{definition}\label{def:syn}
Let $X \subseteq D$ have size $|X| = k + s$ ($s \ge 1$), let $H_X$ be the
chosen representative of the degree-$s$ class of $X - G$, and choose
$\theta_X \in \F(E)^\times$ with $\dv(\theta_X) = X - G - H_X$.
\begin{enumerate}
\item The \emph{local syndrome map} $\Psi_X : \F^X \to L(H_X)^\vee$ is defined
for $w \in \F^X$ and $h \in L(H_X)$ by
\[
 \Psi_X(w)(h) = \sum_{P \in X} w_P \res_P\!\Bigl(\frac{h\omega}{\theta_X}\Bigr).
\]
\item For $u \in \F^n$, its \emph{local syndrome} on $X$ is
$L_X = \Psi_X(u|_X) \in L(H_X)^\vee$. Whenever $L_X \ne 0$, we set
$R(X) = ([H_X], [L_X])$, where $[L_X] \in \PP(L(H_X)^\vee)$.
\end{enumerate}
\end{definition}

Rescaling $\theta_X$ scales $\Psi_X$ and $L_X$ by a nonzero scalar and leaves
$R(X)$ unchanged. At each $P \in X$, $\theta_X$ has order $1 - (H_X)_P$, so
there is a fixed $c_P \in \F^\times$ with
$\res_P(h\omega/\theta_X) = c_P\,\ev_{H_X, P}(h)$ for all $h \in L(H_X)$.

\begin{proposition}\label{prop:local}
Let $X \subseteq D$ have size $|X| = k + s$ ($s \ge 2$), with dual divisor
$H_X \sim X - G$ and local syndrome $L_X = \Psi_X(u|_X) \in L(H_X)^\vee$.
\begin{enumerate}
\item $\ker \Psi_X = C_L(X, G)$.
\item For any $z \in X$, set
$X' = X \setminus \{z\}$ and choose $\beta \in \F(E)^\times$ with
$\dv(\beta) = (z) + H_{X'} - H_X$ (identifying $L(H_{X'})$ with
$L(H_X - (z)) \subseteq L(H_X)$). Taking $\theta_{X'} = \theta_X/\beta$ yields
\begin{equation}\label{eq:delete}
 L_{X'}(h) = L_X(\beta h) \qquad \bigl(h \in L(H_{X'})\bigr).
\end{equation}
\item If $u \in \Far$, then
$L_X \ne 0$, and whenever $s \ge 3$, $L_X$ lies in no span of $s - 2$ or fewer
evaluation functionals $\ev_{H_X, P}$ ($P \in X$).
\item Let $M$ be an $\F$-rational divisor of
degree $1 \le b < s$, and let $A \in L(M)$. Then
\begin{align}
 &L_X(Ah) = 0 \quad\text{for all } h \in L(H_X - M) \notag\\
 &\quad\Longleftrightarrow\quad
 \exists f \in L(G + M) \text{ such that}\notag\\
 &\hspace{4.5em} f[G + M, P] = u_P A[M, P] \quad (P \in X).
 \label{eq:interp}
\end{align}
\end{enumerate}
\end{proposition}
\begin{proof}
1) For $f \in L(G)$ and $h \in L(H_X)$, $fh\omega/\theta_X$ has at most simple
poles on $X$ and none elsewhere, so the residue theorem implies
$C_L(X,G)\subseteq\ker\Psi_X$. The transpose of $\Psi_X$ sends
$h\in L(H_X)$ to $(c_P h[H_X,P])_{P\in X}$. Its kernel is
$L(H_X-X)\simeq L(-G)=\{0\}$, since $H_X-X\sim-G$ and $k>0$.
Consequently $\operatorname{rank}\Psi_X=s$ and
$\dim\ker\Psi_X=|X|-s=k$, proving equality.

2) We have $\dv(\theta_X/\beta) = X' - G - H_{X'}$, and for
$h \in L(H_{X'})$ the differential $\beta h\omega/\theta_X$ has no pole at $z$,
proving~\eqref{eq:delete}.

3) Since $|X| \ge k + 2$, $L_X = 0$ would contradict~\eqref{eq:far}. If
$s \ge 3$ and $L_X = \sum_{P \in T} \alpha_P \ev_{H_X, P}$ with $|T| \le s - 2$,
subtracting $c_P^{-1}\alpha_P$ from $u_P$ on $T$ yields a vector in
$\ker \Psi_X = C_L(X, G)$ agreeing with $u$ on at least $k + 2$ points of $X$,
contradicting~\eqref{eq:far}.

4) For $h \in L(H_X - M)$ and $f \in L(G + M)$, the residue theorem and
multiplicativity of $h[J, P]$ imply
$\sum_{P \in X} c_P f[G + M, P]\, h[H_X - M, P] = 0$, whereas
$L_X(Ah) = \sum_{P \in X} c_P u_P A[M, P]\, h[H_X - M, P]$. Since
$\deg(G + M) = k + b < |X|$ and $\deg(H_X - M) = s - b < |X|$, the two
evaluation images in $\F^X$ have dimensions summing to $|X|$ and are exact
orthogonal complements under the weighted inner product with weights $c_P$,
proving~\eqref{eq:interp}.
\end{proof}

\subsection{Fourier Bounds in Codimension Two}

For a subset $W \subset D$ and each of the $N$ divisor classes $H$ of degree
$i + 2$ ($i \ge 1$), let $u_H^{(2)}(W)$ be the fraction of functionals
$\Lambda \in L(H)^\vee$ lying outside all spans of at most $i$ evaluation
functionals $\ev_{H, P}$ ($P \in W$), and set
$\beta_i^{(2)}(W) = \E_H[u_H^{(2)}(W)]$. The fraction $u_H^{(2)}(W)$ is independent
of the representative. If $H'=H+\dv(r)$ with $r\in\F(E)^\times$,
multiplication by $r$ identifies $L(H')$ with $L(H)$ and
$(rh)[H,P]=(t_P^{-\ord_P(r)}r)(P)\,h[H',P]$ for $h\in L(H')$.
The factor is nonzero, so the corresponding evaluation spans agree
under this identification.

\begin{lemma}\label{lem:seed}
Let $W \subset D$ have size $w \ge d \ge 2$. For any collection of $m$ distinct
degree-$(d + 2)$ divisor classes on $E$, the average of $u_H^{(2)}(W)$ over
those $m$ classes is at most
\[
 P_m^{(2)} =
 \frac{q^2 + q d(w - d) + \frac{q}{m}\binom{d}{2}\binom{w - d}{2}}
      {\binom{w}{d} + q^2 + q d(w - d) + \frac{q}{m}\binom{d}{2}\binom{w - d}{2}}.
\]
\end{lemma}
\begin{proof}
Fix a degree-$(d + 2)$ class $H$, and for uniform $\Lambda \in L(H)^\vee$ let
$Y_H(\Lambda)$ count the $d$-subsets $T \subseteq W$ whose spans
$V_T = L(H - T)^\perp$ contain $\Lambda$. Each $V_T$ has codimension $2$ by
Riemann--Roch, so $\mu = \E_{\Lambda}[Y_H] = \binom{w}{d} q^{-2}$. For an
ordered pair $(T_1, T_2)$ of $d$-subsets with $b_0 = |T_1 \setminus T_2|$,
setting $m_0 = \dim(V_{T_1} + V_{T_2}) = (d + 2) - \dim L(H - (T_1 \cup T_2))$
yields $\Pr(\Lambda \in V_{T_1} \cap V_{T_2}) = q^{d - 2 - m_0}$: $q^{-2}$ for
$b_0 = 0$; $q^{-3}$ for $b_0 = 1$; $q^{-3}$ for $b_0 = 2$ on the unique class
$H \sim T_1 \cup T_2$ and $q^{-4}$ on all other classes; and $q^{-4}$ for
$b_0 \ge 3$ (canceling in the variance). Averaging over $m$ distinct classes
$H$ produces an average variance
$\overline{V} \le \mu(1 + \frac{d(w - d)}{q} + \frac{1}{mq}\binom{d}{2}\binom{w - d}{2})$.
Applying Paley--Zygmund
$u_H^{(2)}(W) \le \Var_{\Lambda}(Y_H)/(\mu^2 + \Var_{\Lambda}(Y_H))$ and
Jensen's inequality (concavity of $v \mapsto v/(\mu^2 + v)$) establishes the claimed bound.
\end{proof}

\begin{lemma}\label{lem:shrink}
Let $W \subset D$, put $\beta = \beta_i^{(2)}(W)$ and
$m = |D \setminus W| \ge 4$. For each degree-$(i + 3)$ class $J$, let $a_J$ be
the average of $u_{J - (P)}^{(2)}(W)$ over $P \in D \setminus W$. Then
$\E_J[a_J] = \beta$ and $a_J \le N\beta/m$ for every $J$. Moreover, there
exists a $2$-subset $U_0 \subseteq D \setminus W$ such that
$W' = W \cup U_0$ satisfies
\[
 \beta_{i + 1}^{(2)}(W') \le \frac{N\beta^2 + (i + 2)\beta}{m - 1}.
\]
\end{lemma}
\begin{proof}
Fix a degree-$(i + 3)$ class $J$. For $P \in D \setminus W$, let
$\pi_P : L(J)^\vee \to L(J - (P))^\vee$ be restriction (matching~\eqref{eq:delete}),
let $f_P(\Lambda) \in \{0, 1\}$ indicate that $\pi_P(\Lambda)$ is uncovered at
level $i$ by $W$, and set $T(\Lambda) = \frac{1}{m}\sum_{P \in D \setminus W} f_P(\Lambda)$,
so $a_J = \E_{\Lambda}[T]$. Averaging over $J$ gives $\E_J[a_J] = \beta$,
and $a_J \le N\beta/m$ since the $m$ classes $J - (P)$ are distinct.

Fix a nontrivial additive character $\psi_0$ of $\F$; the characters
$\Lambda \mapsto \psi_0(\Lambda(h))$ ($h \in L(J)$) form an orthonormal basis
of $L^2(L(J)^\vee)$. Since $f_P$ is constant on cosets of
$\ker \pi_P = \F\,\ev_{J, P}$, its Fourier coefficient $\widehat{f_P}(h)$
vanishes unless $h\in L(J-(P))$. For $0\ne h\in L(J)$ this condition
means $(\dv(h)+J)_P\ge1$. Since $\dv(h)+J$ is effective of degree $i+3$,
at most $i+3$ terms $\widehat{f_P}(h)$ are nonzero. By Cauchy--Schwarz and Parseval,
\begin{align*}
 \Var_{\Lambda}(T)
 &= \sum_{h \in L(J) \setminus \{0\}}
   \left|\frac{1}{m}\sum_{P \in D \setminus W} \widehat{f_P}(h)\right|^2\\
 &\le \frac{i + 3}{m^2} \sum_{P \in D \setminus W} \Var_{\Lambda}(f_P)
 \le \frac{i + 3}{m}\,a_J.
\end{align*}
If $f_P(\Lambda) = 0$, lifting the span through $\pi_P$ shows that
$\Lambda$ is covered at level $i + 1$ by $W \cup \{P\}$, since
$\ker \pi_P = \F\,\ev_{J, P}$. Thus, for a uniformly random pair
$U_0 \subseteq D \setminus W$, the conditional probability that $\Lambda$
remains uncovered by $W \cup U_0$ at level $i + 1$ is at most
$\binom{mT}{2}/\binom{m}{2} = (mT^2 - T)/(m - 1)$. Hence
\[
 \E_{\Lambda}\!\left[\frac{mT^2 - T}{m - 1}\right]
 \le \frac{m a_J^2 + (i + 2)a_J}{m - 1}
 \le \frac{(N\beta + i + 2)a_J}{m - 1}.
\]
Averaging over $J$ and choosing $U_0$ attaining at most the average
proves the lemma.
\end{proof}

\subsection{Rational Approximation and Proof of Theorem~\ref{thm:deepholes}}

Starting from a $w$-subset $W_d$ of $D$, each application of
Lemma~\ref{lem:shrink} adds two points to $W_i$ to form $W_{i + 1}$.
Put $b = d + g$ and $L = w + d$. Under the hypothesis $2b + 2 < n - k$
of Proposition~\ref{prop:rank}, we can reach level $2b$ in $a_0 = 2b - d$
steps and enlarge $W_{2b}$ to a set $W$ of size $k + b + 1$ precisely when
\begin{equation}\label{eq:budget}
 w + 2a_0 \le k + b + 1
 \quad\Longleftrightarrow\quad
 L + 3g - 1 \le k.
\end{equation}

\begin{proposition}\label{prop:rank}
Assume $u \in \Far$, let $W \subset D$ have size $|W| = k + b + 1$ with
$b \ge 1$ and $2b + 2 < n - k$, and put $M = W - G$ (degree $b + 1$). Let
$H_0 > 0$ and $\eta > 0$ satisfy $H_0 q \le n - k - (2b + 2) - \eta q$. If
\begin{equation}\label{eq:Rtest}
 \mathcal{R}^{(2)} =
 \frac{N}{q - 1}\,(b + 1)!\, H_0^{-(b + 1)} q^{b + 1} \beta_{2b}^{(2)}(W) < 1,
\end{equation}
then there exists $v \in \F(E)$ whose excess pole degree $e$ and regular
agreement set $S = S(v, u)$ satisfy
\begin{equation}\label{eq:many}
 1 \le e \le b + 1,\qquad |S| > n - H_0 q - (2b + 1) > k + \eta q.
\end{equation}
\end{proposition}
\begin{proof}
Draw a uniformly random $(b + 1)$-subset $U_1 \subseteq D \setminus W$, put
$X = W \cup U_1$ (size $k + 2b + 2$), and consider the square
$(k + 2b + 2) \times (k + 2b + 2)$ homogeneous linear system on the right-hand
side of~\eqref{eq:interp} on $X$ for $(A, f) \in L(M) \times L(G + M)$. Let $p$
be the probability that this system is nonsingular, and let $m_0$ be the
minimum number of unsatisfied equations on $D$ over all nonzero pairs $(A, f)$.
We prove
\begin{equation}\label{eq:rank}
 \left(\frac{m_0}{n - k - b - 1}\right)^{b + 1}
 \le p
 \le \frac{N q^{2b + 2} \beta_{2b}^{(2)}(W)}{(q - 1)\binom{n - k - b - 1}{b + 1}}.
\end{equation}

\step{Lower bound}
Since $G + M = W$, on the $k + b + 1$ equations indexed by $W$ the $f$-columns
represent the evaluation $f \mapsto (f[W, P])_{P \in W}$ on $L(W)$, whose kernel is
$L(0)$ (dimension $1$); the unique linear relation (up to scaling) is
$\sum_{P\in W}\res_P(f\omega)=0$. Since $\dv(\theta_W)=M-H_W$,
multiplication by $\theta_W$ identifies $L(M)$ with $L(H_W)$. Set
\begin{align*}
 \widetilde L_W(A) &= L_W(\theta_W A)\\
 &= \sum_{P\in W}u_P\res_P(A\omega)\qquad(A\in L(M)).
\end{align*}
This functional is nonzero by Proposition~\ref{prop:local}(3), since
$|W|\ge k+2$. The relation on the $f$-columns produces
$-\widetilde L_W$ on the $A$-columns, so the $k+b+1$ equations on $W$
are linearly independent.
Selecting the $b + 1$ points of $U_1$ sequentially, at each step any nonzero
pair $(A, f)$ satisfying all previously selected equations fails to satisfy at
least $m_0$ remaining equations on $D \setminus W$, each raising the rank by
$1$. Multiplying these conditional probabilities yields the lower bound
in~\eqref{eq:rank}.

\step{Upper bound}
We show that distinct $(b + 1)$-subsets $U_1, U_1' \subseteq D \setminus W$
yielding nonsingular systems produce distinct pairs $R(X) \ne R(X')$
($X = W \cup U_1$, $X' = W \cup U_1'$). Suppose to the contrary that
$H_X = H_{X'} = H$ (degree $2b + 2$) and $L_X = c' L_{X'}$ ($c' \in \F^\times$).
By Definition~\ref{def:syn}, $\dv(\theta_X) = M + U_1 - H$, so
$\theta_X\in L(H-M)$ satisfies $\dv(\theta_X)+H-M=U_1$ and
similarly $\dv(\theta_{X'})+H-M=U_1'$. For $A\in L(M)$ and $P\in U_1$, $A\omega$ has no
pole at $P$, so
$L_X(A\theta_X)=\sum_{P\in X}u_P\res_P(A\omega)=\widetilde L_W(A)$,
and likewise $L_{X'}(A\theta_{X'})=\widetilde L_W(A)$. Hence
$L_X(A(\theta_{X'} - c'\theta_X)) = 0$ for all $A \in L(M)$. Since
$U_1 \ne U_1'$, $\theta_{X'} - c'\theta_X$ is a nonzero right-kernel vector of
the square $(b + 1) \times (b + 1)$ pairing $(A, h) \mapsto L_X(Ah)$ on
$L(M) \times L(H - M)$, so a nonzero left-kernel vector $A \in L(M)$ exists,
contradicting nonsingularity on $X$ by Proposition~\ref{prop:local}(4). By
Proposition~\ref{prop:local}(3), every pair $R(X)$ is uncovered on $W$ at
level $2b$; counting modulo $\F^\times$ establishes the upper bound in~\eqref{eq:rank}.

\step{Deduction of~\eqref{eq:many}}
Combining~\eqref{eq:Rtest} and~\eqref{eq:rank} with
$\binom{n - k - b - 1}{b + 1} \ge (n - k - 2b - 1)^{b + 1}/(b + 1)!$ implies
$m_0 < H_0 q\,(n - k - b - 1)/(n - k - 2b - 1) < H_0 q + b$. For a minimizing nonzero
pair $(A, f)$, we must have $A \ne 0$, since otherwise $f \in L(G + M) \setminus \{0\}$ fails to satisfy
at least $n - k - b - 1 > m_0$ equations. Putting $v = f/A$, Lemma~\ref{lem:cost}
on the $n - m_0$ satisfied equations gives $e \le b + 1$ and
$|S|\ge n-m_0-(b+1)>n-H_0q-(2b+1)\ge k+1+\eta q$.
If $e=0$, then $v\in L(G)$, contradicting~\eqref{eq:far}. Hence $e\ge1$.
\end{proof}

\begin{lemma}\label{lem:fib}
Let $L \ge 6$ be an integer, and let $d$ maximize $\binom{L - j}{j}$ over
$0 \le j \le \floor{L/2}$. Then $2 \le d \le \ceil{L/3}$ and
\begin{equation}\label{eq:fib}
 \binom{L - d}{d} \ge \frac{\varphi^{L - 1}}{L + 1}.
\end{equation}
\end{lemma}
\begin{proof}
By Pascal's identity, $F_L = \sum_{j = 0}^{\floor{L/2}} \binom{L - j}{j}$
satisfies $F_L = F_{L - 1} + F_{L - 2}$ with $F_0 = F_1 = 1$. Thus
$F_L \ge \varphi^{L - 1}$ by induction, proving~\eqref{eq:fib}.
Since $\binom{L - 2}{2} > L - 1$, we have $d \ge 2$. For
$L/3 \le j < \floor{L/2}$,
\[
 \frac{\binom{L - j - 1}{j + 1}}{\binom{L - j}{j}}
 = \frac{(L - 2j)(L - 2j - 1)}{(j + 1)(L - j)} < 1,
\]
whence $d \le \ceil{L/3}$.
\end{proof}

\begin{proposition}\label{prop:log}
Fix $\varepsilon \in (0, 1/2]$ and $c > c_* = 2/\ln\varphi$. For all
sufficiently large $q \ge q_3(\varepsilon, c)$, if $u \in \Far$,
$n \ge (\frac{1}{2} + \varepsilon)q$, and
$\ceil{c\ln q} \le k \le n - \frac{\varepsilon}{2}q$, then there exist
an integer $b \ge 1$ and $v \in \F(E)$ satisfying
\begin{equation}\label{eq:log_approx}
\begin{aligned}
 &1 \le e \le b + 1 \le \min\!\left(\frac{k}{2},\; 2\ln q\right),\\
 &|S(v, u)| \ge \left(\frac{1}{2} + \frac{\varepsilon}{2}\right)q,\qquad
 |S(v, u)| - k \ge \frac{\varepsilon}{5}q.
\end{aligned}
\end{equation}
\end{proposition}
\begin{proof}
Write $\ell = \ln q$ and fix $c_* < c_0 < \min\{c, 9/2\}$ depending only on
$c$. Put $L = \ceil{c_0\ell}$, take $d$ as in Lemma~\ref{lem:fib}, and set
\begin{gather*}
 w = L - d,\qquad g = \ceil{\sqrt{L}},\\
 b = d + g,\qquad a_0 = 2b - d = b + g.
\end{gather*}
For large $q$, $L + 3g - 1 = c_0\ell + O(\sqrt{\ell}) \le k$,
so~\eqref{eq:budget} holds, and
$b + 1 \le (c_0/3)\ell + O(\sqrt{\ell}) < \min\{k/2, 2\ell\}$.
Since $n - k \ge \varepsilon q/2$, throughout these $a_0$ steps
$m = |D \setminus W_i| \ge n - k - b - 1 \ge \varepsilon q/3$.

For any initial $w$-subset $W_d \subset D$, write
$\beta_i = \beta_i^{(2)}(W_i)$. Applying Lemma~\ref{lem:seed} to all $N$
classes and using~\eqref{eq:fib}, we obtain, with
$\delta_1 = (c_0\ln\varphi - 2)/2 > 0$,
\[
 \beta_d \le P_N^{(2)} \le \frac{2q^2}{\binom{w}{d}}
 \le 2\varphi(L + 1)q^{-2\delta_1} \le q^{-\delta_1}
\]
for large $q$, since $w,d = O(\ell)$. By Lemma~\ref{lem:shrink}, we can
add two points at each step so that
\[
 \beta_{i + 1} \le C_\varepsilon\beta_i(\beta_i + \ell/q)
 \qquad (d \le i < 2b).
\]
Put $J = \ceil{2/\delta_1}$. Since $a_0 \ge g \to \infty$, we may assume
$a_0 \ge J$. As long as $\ell/q \le \beta_i \le q^{-\delta_1}$, we have
$\beta_{i + 1} \le 2C_\varepsilon\beta_i^2 \le q^{-\delta_1/2}\beta_i$.
Thus $\beta_i$ falls below $\ell/q$ within $J$ steps, since
$q^{-J\delta_1/2} \le q^{-1}$. Thereafter each step multiplies $\beta_i$
by at most $2C_\varepsilon\ell/q < 1$. Enlarging $W_{2b}$ to $W$ of size $k + b + 1$ cannot increase
the uncovered fraction, so
\[
 \beta_{2b}^{(2)}(W) \le (2C_\varepsilon\ell/q)^{a_0 - J}.
\]

Take $H_0 = \varepsilon/4$ and $\eta = \varepsilon/5$. Then
$(H_0 + \eta)q + 2b + 2 < n - k$ for large $q$. Since $b + 1 - a_0 = 1 - g$
and $(b + 1)! \le (b + 1)^{b + 1}$, the quantity in~\eqref{eq:Rtest} satisfies
\[
 \mathcal{R}^{(2)}
 \le \exp\!\left((1 + J - g)\ell + O_{\varepsilon,c}(\ell\ln\ell)\right) < 1,
\]
where the last inequality follows from $g \ge \sqrt{c_0\ell}$.
Proposition~\ref{prop:rank} now establishes~\eqref{eq:log_approx}, since
$n - H_0 q - (2b + 1) > (\frac{1}{2} + \frac{\varepsilon}{2})q$.
\end{proof}

\begin{proof}[Proof of Theorem~\ref{thm:deepholes} and Corollary~\ref{cor:full}]
Let $q \ge q_0(\varepsilon, c) = \max\{q_1(\varepsilon/2),\, q_2(\varepsilon),\, q_3(\varepsilon, c),\, q_4(\varepsilon)\}$,
where $q_4(\varepsilon)$ is chosen large enough that
$2\varepsilon q-2\sqrt q-1\ge7$, $c_*\ln q\ge6$, and
$\varepsilon q/5-2\ge\max\{6,4\ln q\}$. Thus $2n-N\ge|\Gamma[2]|+3$ by Hasse's bound. By
Lemma~\ref{lem:radius}, it suffices to prove $\Far \subseteq \Std(D, G)$.

If $11 \le n - k < \frac{\varepsilon}{2}q$, this is Proposition~\ref{prop:highdim}.
Otherwise $\ceil{c\ln q} \le k \le n - \frac{\varepsilon}{2}q$; let
$u \in \Far$ and let $v \in \F(E)$ with $S = S(v, u)$ be obtained from
Proposition~\ref{prop:log}.
\begin{itemize}[leftmargin=*,itemsep=2pt,topsep=2pt]
\item \emph{Case $e \ge 3$:} Apply Lemma~\ref{lem:agree} with $Z = \varnothing$
($\fz = B_v$, $\nu = e \le 2\ln q$), $t = k + 2$, and $m_2 = e - 2$. By
\eqref{eq:log_approx}, both $t > 2e$ and
$|S| - t \ge \frac{\varepsilon}{5}q - 2 \ge 2e$, so $a \ge 2e$.
Proposition~\ref{prop:elim}(2) (with $\delta_0 = \varepsilon/2$) solves
\eqref{eq:Jtarget}, producing $k + 2$ agreements on $D$ and contradicting~\eqref{eq:far}.
\item \emph{Case $e = 2$, or $e = 1$ with $S \subsetneq D$:} Take
$Z = \varnothing$ if $e = 2$, and $Z = \{Q_*\}$ for any $Q_* \in D \setminus S$
if $e = 1$. Then $\nu = 2$, $t = k + 2 - |Z| \ge 6$, and
$|S| - t \ge \frac{\varepsilon}{5}q - 2 \ge 6$, so $a \ge 6$.
Applying Lemma~\ref{lem:agree} with $\fz=B_v+Z$ and using
Proposition~\ref{prop:elim}(1) (with $\delta_0 = \varepsilon/2$) again produces
$k + 2$ agreements on $D$, contradicting~\eqref{eq:far}.
\item \emph{Case $e = 1$ and $S = D$:} Then $B_v = (Q)$ for a single
$Q \in \Gamma \setminus D$, so $v \in L(G + (Q)) \setminus L(G)$ and
$u \in \Std_Q \subseteq \Std(D, G)$.
\end{itemize}
This proves Theorem~\ref{thm:deepholes}. Corollary~\ref{cor:full} follows by
taking $D = \Gamma \setminus \{O\}$, $G = k(O)$, and $\varepsilon = 2/5$.
\end{proof}

\section{Concluding Remarks}\label{sec:concl}

In this paper, we have determined the covering radius of elliptic curve codes
for several families of lengths and dimensions. For fixed
$0 < \varepsilon \le 1/2$ and $c > c_*$, we have also classified all deep holes
when $n \ge (\frac{1}{2} + \varepsilon)q$ and $\ceil{c\ln q} \le k \le n - 11$,
provided that $q$ is sufficiently large in terms of $\varepsilon$ and $c$. In
particular, Corollary~\ref{cor:full} establishes the deep-hole classification
predicted by Zhang and Wan in this dimension range for full-length one-point
codes.

Several gaps remain open at full length. For the covering radius, it remains to
determine how far the field-size bound $q \ge 1\,500$ in
Theorem~\ref{thm:cr_main}(1) can be lowered; some restriction on $q$ is
necessary, since on $E/\mathbb{F}_7 : y^2 = x^3 + 3x$ with
$D = \Gamma \setminus \{O\}$ and $G = 3(O)$, direct computation shows that
$\rho(C) = 4 = n - k$ even though $n = N - 1$ and $k = n - 4 = 3$. For the
deep-hole classification in Conjecture~\ref{conj:zw_corr}, the ranges left
uncovered by Theorem~\ref{thm:deepholes} for each fixed $c > c_*$ are
$3 \le k < \ceil{c\ln q}$ and $7 \le n - k \le 10$. Since the lower bound on
$q$ depends on $c$, the theorem does not cover the endpoint
$k = \ceil{c_*\ln q}$.

\ifdefined\TwoColumn\IEEEtriggeratref{15}\fi

\end{document}